\documentclass[final]{jcmlatex}
\def\JCMreceived{}
\def\JCMrevised{}
\def\JCMaccepted{}
\def\JCMonline{}
\usepackage[T1]{fontenc}
\usepackage[utf8]{inputenc}
\usepackage{lmodern}
\newcommand{\acknow}[1]{\section*{Acknowledgments}\noindent#1\par}
\usepackage{amsmath,amssymb,amsthm,bm,mathtools}
\usepackage{microtype,graphicx,xcolor,booktabs,tabularx,multirow,enumitem}
\usepackage{tikz}
\usetikzlibrary{arrows.meta,calc,positioning,decorations.pathreplacing,fit,shapes.geometric}
\usepackage{placeins,needspace,longtable,capt-of,mathrsfs}
\newif\ifmarkchanges
\markchangesfalse 
\colorlet{editblue}{black}
\colorlet{revised}{black}
\colorlet{changes}{black}
\colorlet{currentrev}{black}
\colorlet{endpointcolor}{black}
\ifmarkchanges
  \definecolor{depthcolor}{RGB}{0,65,197}
\else
  \colorlet{depthcolor}{black}
\fi

\newcommand{\newtext}[1]{{\color{currentrev}#1}}
\newcommand{\chg}[1]{{\color{changes}#1}}

\newcommand{\rev}[1]{{\color{revised}#1}}
\newcommand{\ket}[1]{\lvert #1\rangle}
\usepackage[hidelinks,
  pdftitle={Explicit Circuits for a Quantum BPX Preconditioner and Benchmarks on Solving Poisson Equations},
  pdfauthor={Chuwen Ma and Zihao Tang},bookmarksnumbered=true]{hyperref}

\renewenvironment{proof}[1][\proofname]
  {\par{\itshape #1.} \ignorespaces}{\par\medskip}
\makeatletter
\renewcommand{\ps@firstpage}{%
  \def\@oddhead{\small\hfil\thepage}%
  \let\@evenhead\@oddhead}
\makeatother

\setlist{itemsep=2pt,topsep=4pt}
\newcommand{\cA}{\mathcal{A}}

\newcommand{\cC}{\mathcal{C}}
\newcommand{\cE}{\mathcal{E}}
\newcommand{\cG}{\mathcal{G}}

\newcommand{\cS}{\mathcal{S}}

\newcommand{\proj}{P}
\newcommand{\edgeproj}{R}
\newcommand{\diff}{\mathsf{D}}

\newcommand{\shiftop}{\mathsf{\Xi}}

\newcommand{\trans}{\mathsf{T}}
\newcommand{\gblock}{\mathsf{G}}

\tikzset{
  wire/.style={line width=0.55pt},
  cbox/.style={draw=black,fill=white,rounded corners=2pt,minimum height=8mm,
    minimum width=15mm,align=center,font=\small},
  gbox/.style={draw=black,fill=white,rounded corners=2pt,minimum height=8mm,
    minimum width=15mm,align=center,font=\small},
  obox/.style={draw=black,fill=white,rounded corners=2pt,minimum height=8mm,
    minimum width=15mm,align=center,font=\small},
  measure/.style={draw=black,fill=black!5,minimum height=8mm,
    minimum width=12mm,align=center,font=\small},
  dot/.style={circle,fill=black,inner sep=1.5pt},
  open/.style={circle,draw=black,fill=white,inner sep=1.4pt,line width=0.7pt},
  flow/.style={-Latex,line width=0.8pt,draw=black}
}

\newcommand{\ma}{\mathsf{MAJ}}\newcommand{\um}{\mathsf{UMA}}
\newcommand{\gate}[3]{\node[gt] at (#1,#2) {$#3$};}
\newcommand{\rwire}[3]{\draw[revised] (0,#1)--(#2,#1);\node[anchor=east] at (-.12,#1) {$#3$};}
\newcommand{\dotq}[2]{\fill[revised] (#1,#2) circle[radius=1.8pt];}
\newcommand{\target}[2]{\draw[revised,fill=white] (#1,#2) circle[radius=4.5pt];
\draw[revised] (#1,#2) ++(-4.5pt,0)--++(9pt,0) (#1,#2) ++(0,-4.5pt)--++(0,9pt);}
\newcommand{\cx}[3]{\draw[revised] (#1,#2)--(#1,#3);\dotq{#1}{#2}\target{#1}{#3}}
\newcommand{\cc}[4]{\draw[revised] (#1,#2)--(#1,#3)--(#1,#4);\dotq{#1}{#2}\dotq{#1}{#3}\target{#1}{#4}}
\newcommand{\opbox}[5]{\draw[revised,fill=white,rounded corners=2pt] (#1,#2) rectangle (#3,#4);
\node[revised] at ({(#1+#3)/2},{(#2+#4)/2}) {$#5$};}
\tikzset{gt/.style={draw=revised,rounded corners=1.5pt,fill=white,text=revised,inner sep=3pt,minimum size=16pt},
circ/.style={x=1cm,y=-.72cm,line width=.55pt,font=\small,text=revised}}

\newcommand{\sub}{\mathrm{SUB}}

\begin{document}
\markboth{C.~MA AND Z.~TANG}{Explicit Circuits for a Quantum BPX Preconditioner}
\title{\MakeUppercase{Explicit Circuits for a Quantum BPX Preconditioner
and Benchmarks on Solving Poisson Equations}}
\author{Chuwen Ma\textsuperscript{a,b,c,1} and Zihao Tang\textsuperscript{d}%
  \affiliation{\footnotesize
    \textsuperscript{a}School of Mathematical Sciences, East China Normal University, Shanghai 200241, China\\
    \textsuperscript{b}Key Laboratory of MEA, Ministry of Education, East China Normal University, Shanghai 200241, China\\
    \textsuperscript{c}Shanghai Key Laboratory of PMMP, East China Normal University, Shanghai 200241, China\\
    \textsuperscript{d}School of Mathematical Sciences, Shanghai Jiao Tong University, Shanghai 200240, China\\[2pt]
    Email: \href{mailto:cwma@math.ecnu.edu.cn}{\textnormal{\ttfamily cwma@math.ecnu.edu.cn}} (C.~Ma),
    \quad\href{mailto:momo_0@sjtu.edu.cn}{\textnormal{\ttfamily momo\_0@sjtu.edu.cn}} (Z.~Tang)}}
\maketitle
\begingroup
\renewcommand{\thefootnote}{\arabic{footnote}}
\footnotetext[1]{Corresponding author.}
\endgroup

\begin{abstract}
We construct explicit quantum circuits and derive exact gate counts to
assess how Bramble--Pasciak--Xu (BPX) preconditioning affects the cost of
solving the $d$-dimensional Poisson equation by finite differences.
We prove that the condition number of the preconditioned matrix on its
positive spectrum is $O(d)$ uniformly in the mesh size $h=2^{-L}$.
This bound is sharp when $dh^2\le 1$.
Applying quantum singular value transformation (QSVT) to the
preconditioned gradient and its adjoint, we prepare the normalized
multilevel coefficient state to accuracy $\epsilon$ with constant
success probability. Including amplitude amplification, the algorithm
uses $O(d)$ calls to the preparation oracle for the preconditioned
right-hand side or its adjoint and
$O(d^{5/2}\sqrt{L}\,(L+\log d)\log(d/\epsilon))$ additional elementary gates.
We compare the oracle requirements and query costs of representative
quantum linear solvers. Circuit simulations show second-order spatial
convergence. In our benchmarks, BPX--QSVT makes substantially fewer
matrix queries than direct QSVT, reducing their total gate count despite
the higher cost per query.
\end{abstract}


\tableofcontents
\clearpage

\section{Introduction}
\label{sec:1}

The Poisson equation arises in many applications, such as
electrostatics and steady-state heat conduction~\cite{r1,r2}.
In this paper, we consider the Poisson equation with Dirichlet
boundary conditions on the unit cube $\Omega=(0,1)^d$,
\[
    -\Delta u=f \quad\text{in }\Omega,
    \qquad u=g \quad\text{on }\partial\Omega.
\]
We use $L$ nested uniform Cartesian grids with finest mesh size
$h=2^{-L}$. The standard second-order finite difference scheme gives
a sparse linear system $\mathcal A\bm u_h=\bm b$, where $\bm b$
includes the boundary data. The system has $(2^L-1)^d$ interior
unknowns and condition number
$\kappa=\kappa(\mathcal A)=\cot^2(\pi h/2)=\Theta(h^{-2})=\Theta(4^L)$~\cite{r2}.
As $d$ increases and $h$ decreases, the computational cost grows
rapidly, making efficient solvers essential.

When only certain observables are of interest, a quantum algorithm
can estimate them from a state on $dL$ qubits without reading out
all $(2^L-1)^d$ entries of the solution. For $\bm b\ne0$, a quantum
linear system solver prepares a state proportional to $\mathcal A^{-1}\bm b$.
The Harrow--Hassidim--Lloyd
(HHL) algorithm uses phase estimation~\cite{r9}, while quantum singular
value transformation (QSVT) approximates the reciprocal by a
polynomial~\cite{r10}. For a block-encoding with normalization
of order $\|\mathcal A\|_2$, direct QSVT inversion followed by amplitude
amplification~\cite{r16} uses $O(\kappa^2\log(\kappa/\epsilon))$
matrix queries and $O(\kappa)$ right-hand-side (RHS) queries to
achieve state error $\epsilon$ with constant success probability.
Variable-time amplitude amplification~\cite{r17,CMP2023}
reduces the matrix query bound to
$O(\kappa\log\kappa\log(\kappa/\epsilon))$ with
$O(\kappa\log\kappa)$ RHS queries. The discrete adiabatic
solver of Costa et al.~\cite{r12} uses $O(\kappa\log(1/\epsilon))$ queries
to each oracle. In our case, even a linear dependence on $\kappa$
leads to an exponential dependence on $L$.

To reduce the condition number, one can apply a preconditioner
to the linear system~\cite{r18,r19,r20}. In the quantum setting, the
cost also depends on the normalization of the block-encoding~\cite{r21,r24}.
For a nonzero positive semidefinite matrix $M$ with block-encoding
normalization $\alpha_M$, let $\kappa_+(M)$ denote its condition number
on the positive spectrum and $\bar\alpha_M=\alpha_M/\|M\|_2$ the
relative normalization.
For a nonzero RHS in the range of $M$, direct QSVT inversion requires
$O\bigl(\bar\alpha_M\kappa_+(M)\log(2\bar\alpha_M\kappa_+(M)/\epsilon)\bigr)$
matrix queries per execution. Thus, a large relative normalization
can offset the reduction in the condition number.

The Bramble--Pasciak--Xu (BPX) preconditioner combines corrections
on nested grids~\cite{r22,r23}. Its application to finite difference
schemes for the Poisson equation was studied in~\cite{kuo1990,griebel1999}.
Following Jin et al.~\cite{jin2026bpx}, we collect the scaled multilinear
prolongation matrices from all levels to the finest grid in $\mathcal S$.
Then the BPX preconditioner is given by $B=\mathcal S\mathcal S^{\mathsf T}$.
Substituting $\bm u_h=\mathcal S\bm y$ into the discrete system
and multiplying by $\mathcal S^{\mathsf T}$ from the left, we obtain
\[
 \mathcal A_{\mathrm B}\bm y=\bm b_{\mathrm B},\qquad
 \mathcal A_{\mathrm B}=\mathcal S^{\mathsf T}\mathcal A\mathcal S,\qquad
 \bm b_{\mathrm B}=\mathcal S^{\mathsf T}\bm b .
\]
Although $\mathcal A_{\mathrm B}$ is singular for $L\ge2$,
all solutions yield the same fine-grid solution $\bm u_h$.
For fixed $d$, $\kappa_+(\mathcal A_{\mathrm B})$ is bounded
independently of $h$.

A direct implementation would apply the block-encodings of
$\mathcal S$, $\mathcal A$ and $\mathcal S^{\mathsf T}$ successively,
giving the normalization
$\alpha_{\mathrm{prod}}=\alpha_{\mathcal S}^2\alpha_{\mathrm A}$~\cite{jin2026bpx}.
Even if each factor is normalized by its spectral norm, the
spectral equivalence of $B$ and $\mathcal A^{-1}$ gives
$\alpha_{\mathrm{prod}}=\|B\|_2\|\mathcal A\|_2
=\Theta_d(\kappa(\mathcal A))=\Theta_d(h^{-2})$.
To avoid this cost, we encode the preconditioned gradient
$\mathcal G=\mathcal C_L\mathcal S$ directly~\cite{r24,jin2026bpx},
where $\mathcal C_L$
is the scaled discrete gradient satisfying
$\mathcal A=\mathcal C_L^{\mathsf T}\mathcal C_L$.
We are interested in the dependence of the condition number on
$d$ and the gate count for this construction.

Deiml and Peterseim use nodal BPX in their quantum finite element
method for tensor-product $Q_1$ elements~\cite{r24}.
Their estimate $\kappa_+\le C(d)$ is uniform in $L$, but the
constant $C(d)$ may grow exponentially with $d$.
Jiang, Park and Xu~\cite{r28} proved polynomial bounds in $d$ for
simplicial $P_1$ elements. On uniform Freudenthal triangulations the
stiffness matrix agrees with $\mathcal A$ up to scaling, but the
simplicial and multilinear prolongations differ for $d\ge2$.

\needspace{5\baselineskip}
For the finite difference discretization, the analysis of Schr\"odingerization
in~\cite{jin2026bpx} suggests that $\kappa_+$ may grow
polynomially with $d$.
As shown in Table~\ref{tab:intro-bpx}, the two finite difference
constructions have the same Gram matrix
$\mathcal A_{\mathrm B}=\mathcal G^\dagger\mathcal G$ and hence the
same condition number. The normalization factors $\alpha_{\mathcal G}$
and $\alpha_{\mathrm B}$, however, depend on the circuit.

\begin{table}[!htbp]
\centering
\caption{Quantum BPX constructions for the Poisson equation.}
\label{tab:intro-bpx}
\small
\setlength{\tabcolsep}{3pt}
\renewcommand{\arraystretch}{1.35}
\begin{tabular*}{\linewidth}{@{\extracolsep{\fill}}lccc@{}}
\toprule
Discretization & $Q_1$ elements & \multicolumn{2}{c@{}}{Finite differences}\\
\cmidrule(lr){2-2}\cmidrule(l){3-4}
Earlier bound on $\kappa_+$ & $O_d(1)$~\cite{r24}
& \multicolumn{2}{c@{}}{$O_d(1)$~\cite{jin2026bpx}}\\
Sharp bound (this work) & ---
& \multicolumn{2}{c@{}}{$\Theta(\min\{d,4^L\})$}\\
\midrule
BPX construction & $Q_1$-FEM~\cite{r24} & FD~\cite{jin2026bpx} & FD (this work)\\
\cmidrule(lr){2-2}\cmidrule(lr){3-3}\cmidrule(l){4-4}
Upper bound on $\alpha_{\mathcal G}$ & $2\sqrt{dL}$ & $2d\sqrt{L}$ & $2\sqrt{dL}$\\
Upper bound on $\alpha_{\mathrm B}$ & $4dL$ & $4d^2L$ & $4dL$\\
\bottomrule
\end{tabular*}
\par\smallskip
\begin{minipage}{\linewidth}\footnotesize
FD and FEM denote finite differences and the finite element method, respectively.
The bounds $O_d(1)$ are uniform in $L$ for fixed $d$.
All normalization bounds use $L$ nonempty levels.
We obtain the bounds for~\cite{jin2026bpx} by omitting the empty level $\ell=0$.
\end{minipage}
\end{table}

\FloatBarrier

\noindent The main contributions of this paper are summarized below.

\medskip\noindent\textbf{1. A sharp bound for the BPX condition number.}
For the finite difference Laplacian with multilinear prolongation, we prove
that $\kappa_+(\mathcal A_{\mathrm B})=\Theta(\min\{d,4^L\})$, with
constants independent of $d$ and $L$. Thus the $O(d)$ bound holds
uniformly in $L$, and the linear dependence on $d$ is sharp whenever
$d\le 4^L$.

\medskip\noindent\textbf{2. Explicit quantum circuits and exact gate counts.}
We construct circuits for the block-encodings of $\mathcal G$ and
$\mathcal A_{\mathrm B}$ and derive the exact numbers of CNOT and
single-qubit gates. Each circuit requires $O(d(L+\log d))$ gates
per call. We take differences on the coarse grids using the commuting
identity in~\cite{jin2026bpx} and share arithmetic operations across
levels as in~\cite{r24}. Reusing the direction register for interlevel
transfer reduces the normalization bound for $\mathcal A_{\mathrm B}$
from $4d^2L$ to $4dL$, the same bound as for $Q_1$ elements.

\medskip\noindent\textbf{3. Complexity comparisons and numerical benchmarks.}
To prepare the normalized multilevel coefficient state to accuracy
$\epsilon$ with constant success probability, we apply QSVT to
$\mathcal G$ and its adjoint. Including amplitude amplification,
this factor-based method uses
$O(d^{3/2}\sqrt L\log(d/\epsilon))$ matrix queries, $O(d)$ RHS queries and
$O(d^{5/2}\sqrt L\,(L+\log d)\log(d/\epsilon))$ elementary gates outside
the RHS oracles. The matrix query and gate bounds improve by
a factor of $\sqrt{dL}$ over Gram-based inversion and avoid the
factor $16^L$ in the bounds for direct QSVT. Simulations of the full
BPX--QSVT circuit show second-order convergence in space. We also compare Gram-based
BPX--QSVT with direct QSVT, discrete adiabatic computation with
filtering and Schr\"odingerization.

The rest of this paper is organized as follows.
In Section~\ref{sec:2}, we review the quantum preliminaries.
Sections~\ref{sec:3} and~\ref{sec:4} present the BPX preconditioner,
its spectral estimates and the corresponding quantum circuits.
In Section~\ref{sec:5}, we analyze the qubit, gate and query
complexities of BPX--QSVT. We compare quantum linear system solvers
in Section~\ref{sec:6}, present the numerical experiments in
Section~\ref{sec:7} and conclude in Section~\ref{sec:8}.

\section{Review of quantum preliminaries}
\label{sec:2}

The difference and prolongation matrices are rectangular. \chg{We first
describe their block-encodings and then introduce QSVT, which we apply
to the BPX Gram matrix or its rectangular gradient factor.}

\subsection{Generalized block-encoding}
\label{sec:2.1}

For a rectangular matrix, we allow the input and output signal spaces
to have different dimensions~\cite{r10,r24}.

\begin{definition}[Generalized block-encoding]
\label{thm:2.1}
Let $M:\mathbb C^{n_{\mathrm{in}}}\to\mathbb C^{n_{\mathrm{out}}}$ be a linear map,
and let
\[
    E_{\mathrm{in}}:\mathbb C^{n_{\mathrm{in}}}\to\mathcal H,
    \qquad
    E_{\mathrm{out}}:\mathbb C^{n_{\mathrm{out}}}\to\mathcal H
\]
be isometric embeddings into a common qubit space $\mathcal H$.
A unitary $U_M$ on $\mathcal H$ is a generalized block-encoding of $M$
with normalization $\alpha>0$ and error $\eta_{\mathrm{BE}}\geq 0$ if
\[
    \bigl\|M-\alpha E_{\mathrm{out}}^\dagger U_M E_{\mathrm{in}}\bigr\|
    \leq \eta_{\mathrm{BE}},
\]
where $\|\cdot\|$ denotes the operator norm. The encoding is exact when
$\eta_{\mathrm{BE}}=0$, in which case
\begin{equation}
    E_{\mathrm{out}}^\dagger U_M E_{\mathrm{in}}=\frac M\alpha.
    \label{eq:1}
\end{equation}
\end{definition}

The orthogonal projections onto the input and output signal spaces
are given by
\[
    \Pi_{\mathrm{in}}=E_{\mathrm{in}}E_{\mathrm{in}}^\dagger,
    \qquad
    \Pi_{\mathrm{out}}=E_{\mathrm{out}}E_{\mathrm{out}}^\dagger.
\]
Taking $E_{\mathrm{in}}=E_{\mathrm{out}}=|0\rangle^{\otimes a}\otimes I$,
we recover the usual block-encoding of a square matrix.
For an exact encoding, let $|\psi\rangle$ be a normalized input state.
After applying $U_M$ to $E_{\mathrm{in}}|\psi\rangle$, the probability
of obtaining a state in the output signal space is
\[
    p_{\mathrm{succ}}=
    \bigl\|\Pi_{\mathrm{out}}U_M E_{\mathrm{in}}|\psi\rangle\bigr\|_2^2
    =\frac{\|M|\psi\rangle\|_2^2}{\alpha^2}.
\]
Thus, for a given input, $\alpha$ determines both the success
probability and the scaling of the singular values in QSVT.

To construct the circuits in higher dimensions, we use the following
two properties of generalized block-encodings~\cite{r24}.

\begin{lemma}[Tensor products and matrix products]
\label{thm:2.2}
Let $U_A$ and $U_B$ be exact generalized block-encodings of $A$ and $B$
with normalizations $\alpha_A$ and $\alpha_B$, respectively. Then the
following statements hold.
\begin{enumerate}
  \item The unitary $U_A\otimes U_B$ block-encodes $A\otimes B$ exactly
  with normalization $\alpha_A\alpha_B$.
  \item If the output embedding of $B$ agrees with the input embedding
  of $A$, an exact block-encoding of $AB$ with normalization
  $\alpha_A\alpha_B$ can be constructed using one call to each of $U_B$
  and $U_A$ and a coherent test of the intermediate signal subspace.
\end{enumerate}
\end{lemma}

\subsection{Quantum singular value transformation}
\label{sec:2.2}

By quantum singular value transformation (QSVT), we can apply a
polynomial to the singular values of a block-encoded matrix. For
matrix inversion, it suffices to consider odd polynomials.

\begin{theorem}[QSVT for odd polynomials]
\label{thm:2.3}
Let $U_M$ be an exact generalized block-encoding of $M$ with normalization
$\alpha$, and write
\[
    \frac M\alpha=\sum_j\sigma_j|u_j\rangle\langle v_j|.
\]
For any real odd polynomial $p$ of degree $r$ satisfying $|p(x)|\leq 1$
on $[-1,1]$, QSVT implements a block-encoding with unit normalization of
\begin{equation}
    p^{(\mathrm{SV})}(M/\alpha)=\sum_jp(\sigma_j)|u_j\rangle\langle v_j|.
    \label{eq:2}
\end{equation}
The circuit uses a total of $r$ calls to $U_M$ and $U_M^\dagger$,
together with $O(r)$ phase rotations and coherent tests of the input
and output signal subspaces.
\end{theorem}

Theorem~\ref{thm:2.3} follows from~\cite{r10}.
Let $G_{\mathrm{BE}}$ denote the elementary gate cost of one call to $U_M$
or $U_M^\dagger$, and let $G_\Pi$ be an upper bound on the cost of
either test. Counting each single-qubit rotation as one elementary
gate, we obtain a gate complexity of
\begin{equation}
    O\bigl(r(G_{\mathrm{BE}}+G_\Pi+1)\bigr).
    \label{eq:3}
\end{equation}

\begin{corollary}[QSVT inversion on the range]
\label{thm:2.4}
Suppose that $M$ is positive semidefinite and that the nonzero eigenvalues
of $M/\alpha$ lie in $[\delta,1]$, where $0<\delta\leq 1/2$.
For any $0<\eta\leq 1/2$, there is a real odd polynomial $p$, bounded by
one on $[-1,1]$, such that
\[
    \left\|p^{(\mathrm{SV})}(M/\alpha)
          -\frac{\delta}{2}(M/\alpha)^+\right\|\leq\eta,
    \qquad
    \deg p=O\left(\frac{1}{\delta}\log\frac{1}{\eta}\right).
\]
Here $M^+$ denotes the Moore--Penrose pseudoinverse.
\end{corollary}

\begin{proof}
Applying the reciprocal approximation in~\cite{r10} with gap
$\delta/2$ and tolerance $\eta$, we obtain a real odd
polynomial $q$ of degree $O(\delta^{-1}\log(1/\eta))$, bounded by
one on $[-1,1]$, that approximates $3\delta/(8t)$ for
$\delta/2\le |t|\le1$. Set $p(x)=(2/3)q(x/2)$. Then $p$ is bounded
by one on $[-1,1]$ and
\[
 \left|p(x)-\frac{\delta}{2x}\right|\le\frac{2\eta}{3}
 \qquad(\delta\le |x|\le1).
\]
Since $p(0)=0$, we obtain the desired result by applying $p$ to
the eigenvalues of $M/\alpha$.
\end{proof}

To prepare the normalized solution state, we also need to account for
the success probability. Suppose that one execution succeeds with
probability $p_{\mathrm{succ}}>0$. By amplitude amplification, we
obtain a constant success probability with $O(p_{\mathrm{succ}}^{-1/2})$
applications of the state preparation circuit and its adjoint.
Thus the total number of queries to the matrix oracle is
$O(r/\sqrt{p_{\mathrm{succ}}})$, where $r=\deg p$.

\section{BPX preconditioning for the Poisson equation}
\label{sec:3}

\subsection{Finite difference discretization}
\label{subsec:discretization}

Since the Dirichlet boundary data affect only the right-hand side
$\bm b$, we consider the Poisson equation on $\Omega=(0,1)^d$ with
homogeneous Dirichlet boundary conditions,
\begin{equation}
 -\Delta u=f\quad\text{in }\Omega,\qquad u=0\quad\text{on }\partial\Omega.
 \label{eq:poisson}
\end{equation}
For $\ell=1,\ldots,L$, let $n_\ell=2^\ell$, $h_\ell=n_\ell^{-1}$
and $\mathcal I_\ell=\{1,\ldots,n_\ell-1\}^d$. On the finest grid,
the mesh size is $h=h_L$ and the number of interior nodes is
$N=(n_L-1)^d$. Applying the standard second-order finite difference
scheme and multiplying the resulting equations by $h^d$, we obtain
\begin{equation}
 \mathcal A\bm u_h=\bm b,\qquad
 \mathcal A=h^d\mathcal A_{\mathrm{fd}},\qquad
 \bm b=h^d\bm f_h,
 \label{eq:setup-discrete-system}
\end{equation}
where $\bm f_h=(f(h\bm i))_{\bm i\in\mathcal I_L}$.
For $\bm i\in\mathcal I_L$, the nonzero matrix entries are
\begin{equation}
 \mathcal A_{\bm i,\bm i}=2d\,h^{d-2},\qquad
 \mathcal A_{\bm i,\bm i\pm\bm e_k}=-h^{d-2}
 \quad\text{if }\bm i\pm\bm e_k\in\mathcal I_L .
 \label{eq:stencil}
\end{equation}

To factorize the discrete Laplacian, we first consider the
one-dimensional case. Setting $v_0=v_{n_\ell}=0$, we define
$(\mathsf D_\ell^{\mathrm{1d}}\bm v)_j=v_{j+1}-v_j$ for $0\le j<n_\ell$.
Taking into account the boundary values in the first and last rows,
we obtain
\[
 \mathsf D_\ell^{\mathrm{1d}}=
 \begin{bmatrix}
  1&&&\\
  -1&1&&\\
  &\ddots&\ddots&\\
  &&-1&1\\
  &&&-1
 \end{bmatrix}
 \in\mathbb R^{n_\ell\times(n_\ell-1)}.
\]
In $d$ dimensions, we stack the directional differences to obtain
\[
 \mathsf D_\ell^{(k)}
   = I_{n_\ell-1}^{\otimes(k-1)}\otimes\mathsf D_\ell^{\mathrm{1d}}
                    \otimes I_{n_\ell-1}^{\otimes(d-k)},\qquad
 \mathsf D_\ell=
 \begin{bmatrix}\mathsf D_\ell^{(1)}\\[-2pt]\vdots\\[-2pt]\mathsf D_\ell^{(d)}\end{bmatrix}.
\]
Since $(\mathsf D_L^{\mathrm{1d}})^{\mathsf T}\mathsf D_L^{\mathrm{1d}}$
is the tridiagonal matrix with diagonal $2$ and off-diagonals $-1$,
\eqref{eq:stencil} gives
\[
 \mathcal A=\mathcal C_L^{\mathsf T}\mathcal C_L,\qquad
 \mathcal C_L=h^{(d-2)/2}\mathsf D_L .
\]
In particular, $\mathcal A$ is symmetric positive definite.

\subsection{BPX preconditioning}
\label{subsec:review-bpx}

Let $\mathcal J_{\ell\to L}$ denote the prolongation matrix from
level $\ell$ to the finest grid. We use multilinear interpolation
with zero boundary values. For the scaled system
\eqref{eq:setup-discrete-system}, the Bramble--Pasciak--Xu (BPX)
preconditioner in~\cite{jin2026bpx} is given by
\begin{equation}
 B=\sum_{\ell=1}^L h_\ell^{\,2-d}
        \mathcal J_{\ell\to L}\mathcal J_{\ell\to L}^{\mathsf T}
   =\mathcal S\mathcal S^{\mathsf T},\qquad
 \mathcal S=[\,\mathcal S_1\ \cdots\ \mathcal S_L\,],\qquad
 \mathcal S_\ell=h_\ell^{(2-d)/2}\mathcal J_{\ell\to L}.
 \label{eq:review-bpx}
\end{equation}
The sum starts at level one since level zero has no interior nodes.
In one dimension, refinement preserves the values at even nodes
and averages the two neighboring values at odd nodes. Thus, for
$1\le j<n_t$,
\[
 \mathcal J_{t\to t+1}^{\mathrm{1d}}\bm e_j
    =\tfrac12\bm e_{2j-1}+\bm e_{2j}+\tfrac12\bm e_{2j+1}.
\]
Applying this interpolation successively in each coordinate, we obtain
\begin{equation}
 J_\ell:=\mathcal J_{\ell\to L}^{\mathrm{1d}}
    =\mathcal J_{L-1\to L}^{\mathrm{1d}}\cdots
                       \mathcal J_{\ell\to\ell+1}^{\mathrm{1d}},\qquad
 \mathcal J_{\ell\to L}=J_\ell^{\otimes d},\qquad J_L=I .
 \label{eq:setup-nodal-prolongation}
\end{equation}
In particular, $(J_\ell)_{ij}=\max\{1-|2^{\ell-L}i-j|,0\}$ for
$1\le i<n_L$ and $1\le j<n_\ell$.

Let $\bm y$ be the coefficient vector with components $\bm y_\ell$
on the successive grids. Writing
$\bm u_h=\mathcal S\bm y=\sum_{\ell=1}^L\mathcal S_\ell\bm y_\ell$
and multiplying \eqref{eq:setup-discrete-system} on the left by
$\mathcal S^{\mathsf T}$, we obtain the preconditioned system
\begin{equation}
 \mathcal A_{\mathrm B}\bm y=\bm b_{\mathrm B},\qquad
 \mathcal A_{\mathrm B}=\mathcal S^{\mathsf T}\mathcal A\mathcal S,\qquad
 \bm b_{\mathrm B}=\mathcal S^{\mathsf T}\bm b.
 \label{eq:setup-preconditioned-system}
\end{equation}
Since $\mathcal S_L=h^{(2-d)/2}I$, $\mathcal S$ has full row rank.
It follows that \eqref{eq:setup-preconditioned-system} is consistent
and all its solutions give the same fine-grid solution $\bm u_h$.
We choose the solution of minimum norm,
$\bm y=\mathcal A_{\mathrm B}^{+}\bm b_{\mathrm B}$.

Let $F=\mathcal A^{1/2}\mathcal S$. The positive eigenvalues of
$\mathcal A_{\mathrm B}=F^{\mathsf T}F$ coincide with those of
$FF^{\mathsf T}=\mathcal A^{1/2}B\mathcal A^{1/2}$, which is similar
to $B\mathcal A$. We denote the ratio of the largest and smallest
positive eigenvalues by $\kappa_+(\mathcal A_{\mathrm B})$ and the
smallest positive eigenvalue by $\lambda_{\min}^+(\mathcal A_{\mathrm B})$.

\subsection{A sharp linear bound in the spatial dimension}
\label{sec:dim}
\newtext{We now estimate the dependence of the condition number on
the spatial dimension. The proof of the following theorem is given
in Appendix~\ref{app:spectrum}.}

\begin{theorem}[\newtext{Dimension-explicit spectral bounds}]
\label{thm:fd-bpx-dimension-explicit}
For every $d,L\ge1$, the positive eigenvalues of the matrix
$\mathcal A_{\mathrm B}$ in \eqref{eq:setup-preconditioned-system} satisfy
\[
 c_*:=\frac{1}{2+\pi^4/24}\ \le\ \lambda\ \le\ C_*d,\qquad
 C_*:=4(3+2\sqrt2).
\]
\newtext{In particular, the condition number on the positive spectrum satisfies
\[
 \kappa_+(\mathcal A_{\mathrm B})\le \frac{C_*}{c_*}\,d
 \qquad\text{uniformly in }L .
\]}
\end{theorem}

\begingroup\color{currentrev}
We next show that the linear dependence on $d$ in
Theorem~\ref{thm:fd-bpx-dimension-explicit} is sharp for a bound
uniform in the mesh size. For this purpose, we consider a fine-grid
mode for which all coarse-grid corrections vanish.

\begin{proposition}[Sharpness of the linear bound]\label{prop:fd-sharp}
For every $d,L\ge1$, with $h=2^{-L}$,
\[
 \frac{2d}{2+\pi^2(d-1)h^2}
 \ \le\ \kappa_+(\mathcal A_{\mathrm B})
 \ \le\ \frac{C_*d}{\max\{c_*,4dh^2\}} .
\]
Consequently, $\kappa_+(\mathcal A_{\mathrm B})=\Theta(\min\{d,4^L\})$
with absolute constants. In particular,
$\kappa_+(\mathcal A_{\mathrm B})=\Theta(d)$ whenever $4^L\ge d$.
\end{proposition}

\begin{proof}
Let $K=h^{2-d}\mathcal A$ and $R=h^{d-2}B$. As shown in
Section~\ref{subsec:review-bpx}, the positive eigenvalues of
$\mathcal A_{\mathrm B}$ are the eigenvalues of
$H=K^{1/2}RK^{1/2}$. The finest level contributes $I$ to $R$, which
implies $H\succeq K$. Since the diagonal entries of $K$ are $2d$
and its eigenvectors are products of discrete sines, we obtain
\[
 \lambda_{\max}(H)\ge 2d,\qquad
 \lambda_{\min}(H)\ge\lambda_{\min}(K)
 =4d\sin^2(\pi h/2)\ge 4dh^2.
\]
Combining these estimates with Theorem~\ref{thm:fd-bpx-dimension-explicit}
gives the upper bound.

To derive the lower bound, we consider the nonzero vector
\[
 v_{\bm i}=\sin(\pi i_1/2)\prod_{j=2}^d\sin(\pi h i_j),
 \qquad \bm i\in\mathcal I_L .
\]
The first factor vanishes at each even index and has opposite
values at the two adjacent odd indices. For $L\ge2$, applying the
transpose of the one-step interpolation in~\eqref{eq:setup-nodal-prolongation}
to this factor therefore gives zero. Since the grids are nested,
$\mathcal J_{\ell\to L}^{\mathsf T}\bm v=0$ for every $\ell<L$.
Thus $R\bm v=\bm v$, which also holds for $L=1$ since $R=I$.
The vector $\bm v$ is a sine eigenvector of $K$, so
\[
 H\bm v=K\bm v=
 \bigl(2+4(d-1)\sin^2(\pi h/2)\bigr)\bm v.
\]
It follows that $\lambda_{\min}(H)\le 2+\pi^2(d-1)h^2$.
Together with $\lambda_{\max}(H)\ge 2d$, this proves the lower bound.
The remaining assertions follow by considering the two cases
$dh^2\le1$ and $dh^2>1$.
\end{proof}
\endgroup

\subsection{Factorization of the BPX-preconditioned matrix}
\label{subsec:bpx-factorization}

For the quantum circuit implementation, we first write
$\mathcal A_{\mathrm B}$ in the form
\[
 \mathcal A_{\mathrm B}=\mathcal G^\dagger\mathcal G,\qquad
 \mathcal G=\mathcal C_L\mathcal S=[\,\mathsf G_1\ \cdots\ \mathsf G_L\,],
 \qquad \mathsf G_\ell=\mathcal C_L\mathcal S_\ell .
\]
In $\mathsf G_\ell$, we first interpolate the nodal values and then
take differences on the finest grid. We show below how to reverse
the order of these two operations.

In one dimension, each coarse interval consists of
$r=r_{\ell,L}=h_\ell/h=2^{L-\ell}$ fine intervals. Linear
interpolation divides the difference between the two endpoints
equally among the $r$ fine intervals. Thus, denoting by $\bm 1_r$
the column vector of $r$ ones, we have
\[
 \mathsf D_L^{\mathrm{1d}}J_\ell
   =r^{-1}\mathcal E_{\ell\to L}^{\mathrm{1d}}\mathsf D_\ell^{\mathrm{1d}},
 \qquad \mathcal E_{\ell\to L}^{\mathrm{1d}}=I_{n_\ell}\otimes\bm 1_r.
\]
For the difference in direction $k$, we still interpolate nodal
values in the other $d-1$ directions. Taking the tensor product
with $J_\ell$ in these directions, we obtain
\[
 \mathsf D_L^{(k)}\mathcal J_{\ell\to L}
   =r^{-1}\mathcal E_{\ell\to L}^{(k)}\mathsf D_\ell^{(k)},\qquad
 \mathcal E_{\ell\to L}^{(k)}
  =J_\ell^{\otimes(k-1)}\otimes\mathcal E_{\ell\to L}^{\mathrm{1d}}
                           \otimes J_\ell^{\otimes(d-k)} .
\]
The product of the scalings in $\mathcal C_L$ and $\mathcal S_\ell$
is $r^{(2-d)/2}$. Combining this factor with $r^{-1}$ yields the
commuting identity of Jin et al.~\cite{jin2026bpx},
\begin{equation}
 \mathsf G_\ell=\mathcal C_L\mathcal S_\ell
       =\mathsf T_{\ell\to L}\mathsf D_\ell,\qquad
 \mathsf T_{\ell\to L}=\bigoplus_{k=1}^d\mathsf T_{\ell\to L}^{(k)},
 \qquad
 \mathsf T_{\ell\to L}^{(k)}=r^{-d/2}\mathcal E_{\ell\to L}^{(k)} .
 \label{eq:commuting}
\end{equation}
We use~\eqref{eq:commuting} to construct the quantum circuits in
Section~\ref{sec:4}.

\section{Explicit quantum circuits for BPX preconditioning}
\label{sec:4}

\chg{In the quantum finite element method of Deiml and Peterseim~\cite{r24},
a single increment is applied to a superposition of levels, and the
refinement operations are shared among the levels. We use a similar
idea for finite differences. With our encoding of the nodal indices,
we need only one decrement followed by a level-dependent correction.
For linear interpolation, we use the difference of two uniformly
distributed offsets.}

\begin{figure}[!htbp]
\centering
\resizebox{0.98\linewidth}{!}{%
\begin{tikzpicture}[node distance=12mm]
  \node[cbox,minimum width=30mm] (d) {\(\diff_\ell\)\\stacked difference};
  \node[cbox,minimum width=30mm,right=of d] (t) {\(\trans_{\ell\to L}\)\\interlevel transfer};
  \node[gbox,minimum width=30mm,right=of t] (g) {\(\gblock_\ell=\cC_L\cS_\ell = \trans_{\ell\to L}\diff_\ell\)};
  \node[obox,minimum width=34mm,below=12mm of t] (gram)
    {\(\cA_{\rm B}=(\cC_L\cS)^\dagger(\cC_L\cS)\)};
  \draw[flow] (d) -- node[above=6mm,font=\small]{matched projector} (t);
  \draw[flow] (t) -- (g);
  \draw[flow] (g) |- (gram);
  \node[font=\small,below=2mm of d] {\(\alpha_{\diff}=2\sqrt d\)};
  \node[font=\small,below=2mm of t] {\(\alpha_{\trans}=1\)};
  \node[font=\small,below=2mm of g,xshift=-11mm] {\(\alpha_{\gblock,\ell}=2\sqrt d\)};
\end{tikzpicture}}
\caption{Construction of $\mathcal A_{\mathrm B}=\mathcal G^\dagger\mathcal G$
from the level blocks $\mathsf G_\ell$ in~\eqref{eq:commuting}.
Here $\mathcal S=[\mathcal S_1,\ldots,\mathcal S_L]$,
$\mathcal A=\mathcal C_L^\dagger\mathcal C_L$ and
$B=\mathcal S\mathcal S^{\mathsf T}$.}
\label{fig:1}
\end{figure}
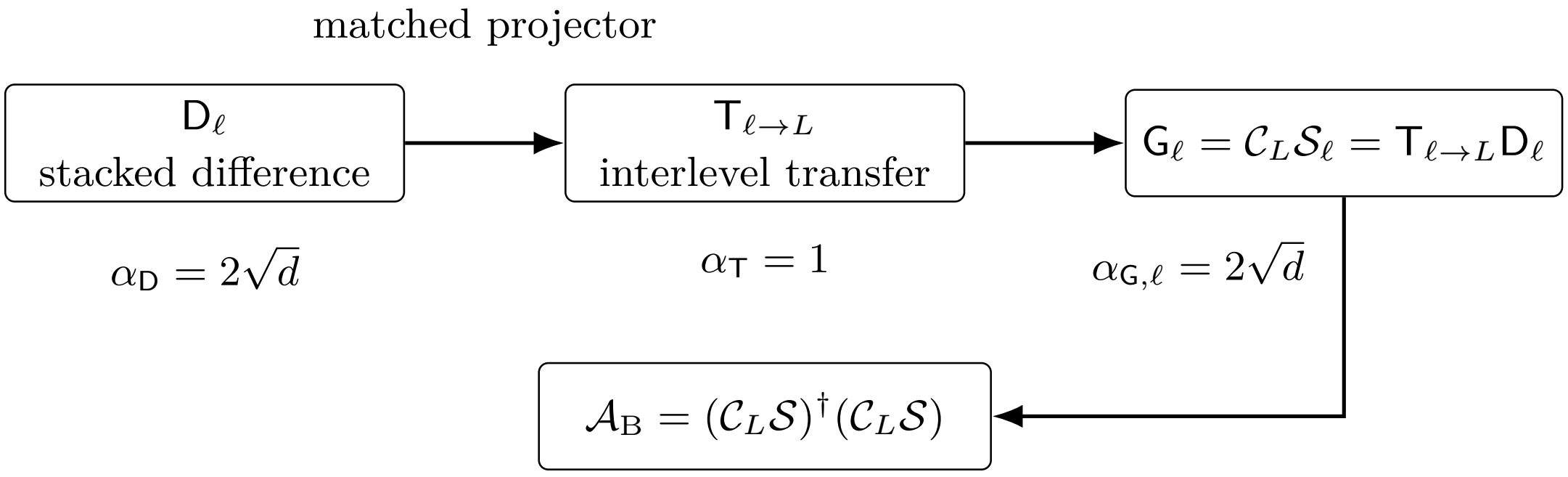

By~\eqref{eq:commuting}, we first take differences on each coarse
grid and then transfer them to the finest grid. Figure~\ref{fig:1}
shows how to combine the resulting blocks $\mathsf G_\ell$ to
construct the circuit for $\mathcal A_{\mathrm B}=\mathcal G^\dagger\mathcal G$.

\FloatBarrier

\subsection{Circuit for the stacked difference matrix}
\label{subsec:bpx-difference}

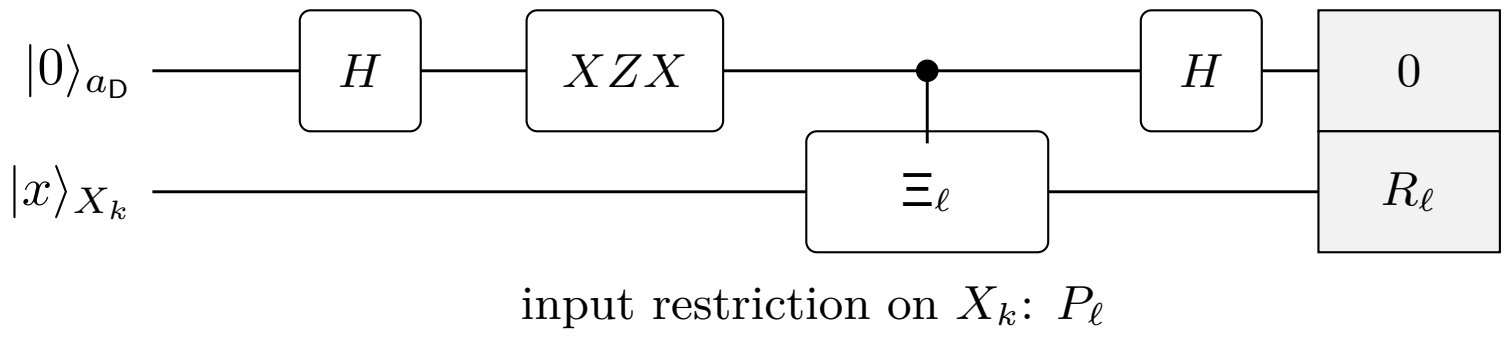
\begin{figure}[!htbp]
\centering
\begin{tikzpicture}[x=1.25cm,y=0.8cm]
  \draw[wire] (0,1) -- (7,1);
  \draw[wire] (0,0) -- (7,0);
  \node[left] at (0,1) {\(\lvert0\rangle_{a_\diff}\)};
  \node[left] at (0,0) {\(\lvert x\rangle_{X_k}\)};
  \node[cbox,minimum width=8mm] at (1.1,1) {\(H\)};
  \node[cbox,minimum width=13mm] at (2.5,1) {\(XZX\)};
  \node[dot] at (4.1,1) {};
  \node[cbox,minimum width=16mm] at (4.1,0) {\(\shiftop_\ell\)};
  \draw[wire] (4.1,1) -- (4.1,0.4);
  \node[cbox,minimum width=8mm] at (5.55,1) {\(H\)};
  \node[measure] at (6.65,1) {\(0\)};
  \node[measure] at (6.65,0) {\(\edgeproj_\ell\)};
  \node[font=\small,below=5mm] at (3.5,0)
    {input restriction on \(X_k\): \(\proj_\ell\)};
\end{tikzpicture}
\caption{LCU circuit $U_{\Delta,\ell}$ for the one-dimensional difference matrix
$\widehat{\mathsf D}_\ell^{\mathrm{1d}}=(\mathsf\Xi_\ell-I)P_\ell$.
The sequence $XZX$ acts on $a_{\mathsf D}$, and $\mathsf\Xi_\ell$
acts on $X_k$ only when $a_{\mathsf D}=1$.}
\label{fig:2}
\end{figure}

We first construct the circuit for the stacked difference matrix
$\mathsf D_\ell$ in Section~\ref{subsec:discretization}.
In each $L$-qubit register $X_k$, the $\ell$ most significant qubits
store the level-$\ell$ index. The interior nodes are numbered
$1,\ldots,n_\ell-1$ and the edges $0,\ldots,n_\ell-1$, with edge $j$
joining nodes $j$ and $j+1$. The node and edge projectors are therefore
\begin{equation}
 P_\ell=I_{n_\ell}-|0^\ell\rangle\langle0^\ell|,\qquad R_\ell=I_{n_\ell}.
 \label{eq:setup-padded-projectors}
\end{equation}
Using the embedding
\begin{equation}
 V_{\ell,L}|j\rangle=|j\rangle\otimes|0^{L-\ell}\rangle
                    =|2^{L-\ell}j\rangle,
 \label{eq:high-bit-embedding}
\end{equation}
we obtain the corresponding projectors on the full register
\begin{align}
 \widetilde P_\ell&=V_{\ell,L}P_\ell V_{\ell,L}^\dagger
         =P_\ell\otimes|0^{L-\ell}\rangle\langle0^{L-\ell}|,
    \label{eq:embedded-projectors1}\\
 \widetilde R_\ell&=V_{\ell,L}R_\ell V_{\ell,L}^\dagger
         =R_\ell\otimes|0^{L-\ell}\rangle\langle0^{L-\ell}|.
    \label{eq:embedded-projectors2}
\end{align}
Throughout this section, we identify each grid operator with its
action on the corresponding signal spaces. Since the interior nodes
exclude index zero, we add a zero column to the left of the
one-dimensional difference matrix to represent it on $\ell$ qubits,
\[
 \widehat{\mathsf D}_\ell^{\mathrm{1d}}
 =\bigl[\,\bm 0\ \ \mathsf D_\ell^{\mathrm{1d}}\,\bigr]
 \in\mathbb R^{n_\ell\times n_\ell}.
\]
Let $H_{a_{\mathsf D}}$ be the Hadamard gate on the auxiliary qubit
$a_{\mathsf D}$. Define the modular decrement by
\[
 \mathsf\Xi_\ell|j\rangle=|j-1\bmod 2^\ell\rangle .
\]
We combine this decrement with the identity to obtain the unitary
\[
 U_{\Delta,\ell}=(H_{a_{\mathsf D}}\otimes I)
 \left(-|0\rangle\langle0|_{a_{\mathsf D}}\otimes I
       +|1\rangle\langle1|_{a_{\mathsf D}}\otimes\mathsf\Xi_\ell\right)
 (H_{a_{\mathsf D}}\otimes I).
\]
Using the projectors in~\eqref{eq:setup-padded-projectors}, we obtain
\[
 (\langle0|_{a_{\mathsf D}}\otimes R_\ell)\,U_{\Delta,\ell}\,
 (|0\rangle_{a_{\mathsf D}}\otimes P_\ell)
 =\tfrac12\widehat{\mathsf D}_\ell^{1\mathrm d}.
\]
As shown in Figure~\ref{fig:2}, applying $XZX=-Z$ to $a_{\mathsf D}$
gives the minus sign for $a_{\mathsf D}=0$. The normalization factor
for the resulting block-encoding is $2$.

For direction $k$, we apply $U_{\Delta,\ell}^{(k)}$ to $a_{\mathsf D}$
and the high $\ell$ qubits of $X_k$, leaving the other coordinates
unchanged. The normalization remains $2$. The input and output
projectors for $\mathcal S_\ell$ are $\Pi_\ell^{\mathrm n}=\widetilde P_\ell^{\otimes d}$
and $\Pi_L^{\mathrm n}$. Replacing the $k$th node index by an edge
index gives the projectors
\begin{align}
 \widetilde Q_\ell^{(k)}
   &=\widetilde P_\ell^{\otimes(k-1)}\otimes\widetilde R_\ell
                      \otimes\widetilde P_\ell^{\otimes(d-k)},
      \label{eq:transfer-direction-projectors1}\\
 Q_L^{(k)}&=\widetilde Q_L^{(k)}
   =P_L^{\otimes(k-1)}\otimes R_L\otimes P_L^{\otimes(d-k)} .
      \label{eq:transfer-direction-projectors2}
\end{align}
For a valid nodal input, the output data of $U_{\Delta,\ell}^{(k)}$
lie in $\operatorname{Ran}(\widetilde Q_\ell^{(k)})$ for both values of
$a_{\mathsf D}$.

To combine all directions, we use $B_d$ to prepare the
$q_d=\lceil\log_2d\rceil$ qubits of $\mathsf K$ in the uniform superposition
\[
 B_d|0^{q_d}\rangle=\frac1{\sqrt d}\sum_{\kappa=0}^{d-1}|\kappa\rangle.
\]
The circuit for the stacked difference matrix is then given by
\[
 U_{\mathsf D,\ell}=\operatorname{SELECT}_{\mathsf D,\ell}(B_d\otimes I),
 \qquad
 \operatorname{SELECT}_{\mathsf D,\ell}=
 \sum_{\kappa=0}^{d-1}|\kappa\rangle\langle\kappa|_{\mathsf K}
 \otimes U_{\Delta,\ell}^{(\kappa+1)}+U_{\rm invalid}.
\]
On the branch $\mathsf K=k-1$, the quantum multiplexor
$\operatorname{SELECT}_{\mathsf D,\ell}$~\cite{sbm2006} applies the
circuit of Figure~\ref{fig:2} to $a_{\mathsf D}$ and $X_k$.
Only the target register of the decrement depends on $k$.
The direction label is retained for the interlevel transfer.
On unused labels, $U_{\rm invalid}$ acts as $H(XZX)H=-X$ on
$a_{\mathsf D}$ and leaves the data unchanged.

On the nodal input space, the stacked difference matrix is
\[
 \widehat{\mathsf D}_\ell
 =\sum_{k=1}^d |k-1\rangle_{\mathsf K}\otimes
 \bigl(I_{n_\ell}^{\otimes(k-1)}\otimes
 \widehat{\mathsf D}_\ell^{\mathrm{1d}}\otimes I_{n_\ell}^{\otimes(d-k)}\bigr),
\]
where we suppress inactive padding qubits.

Let $\Pi_{a_{\mathsf D}}=|0\rangle\langle0|_{a_{\mathsf D}}$.
The input and output projectors for the stacked difference matrix are
\begin{align}
 \Pi_{\mathsf D}^{\rm in}(\ell)&=\Pi_{a_{\mathsf D}}\otimes
 |0\rangle\langle0|_{\mathsf K}\otimes\widetilde P_\ell^{\otimes d},
 \label{eq:17}\\
 \Pi_{\mathsf D}^{\rm out}(\ell)&=\Pi_{a_{\mathsf D}}\otimes
 \sum_{\kappa=0}^{d-1}|\kappa\rangle\langle\kappa|_{\mathsf K}
 \otimes\widetilde Q_\ell^{(\kappa+1)}.\label{eq:18}
\end{align}
In the diagrams, $\Pi_\ell^{\mathrm e}$ denotes the sum over directions
in~\eqref{eq:18}. The brackets mark the signal subspaces and entail
no measurement.

Projecting onto $a_{\mathsf D}=0$ gives the desired difference
in each direction. Taking into account the factor $1/\sqrt d$
from $B_d$, we obtain the normalization factor $2\sqrt d$ for
the stacked difference matrix.

\begin{remark}[Hadamards when $d$ is not a power of two]\label{thm:4.1}
If we apply $H^{\otimes q_d}$ to the direction register, we obtain a
uniform superposition of $2^{q_d}$ states. This number equals $d$
only when $d$ is a power of two. If we extend the matrix by zero
blocks, the normalization factor becomes $2\sqrt{\widetilde d}$,
where $\widetilde d=2^{q_d}$. To obtain the normalization $2\sqrt d$,
we use $B_d$ to prepare the uniform superposition of exactly $d$
states. This requires $O(\log d)$ gates (Section~\ref{sec:5.2}).
\end{remark}
\FloatBarrier

\subsection{Circuit for the interlevel transfer matrix}
\label{subsec:bpx-transfer}

We next construct the circuit for the interlevel transfer matrix
$\mathsf T_{\ell\to L}$. On the branch $\mathsf K=k-1$, we copy the
differences along coordinate $k$ and interpolate in the remaining
$d-1$ coordinates.

Consider first the matrix $\mathcal E_{\ell\to L}^{\mathrm{1d}}$
in Section~\ref{subsec:bpx-factorization}. Write the index of a
fine edge as \(\lvert q\rangle\lvert s\rangle\), where $q$ denotes
the coarse edge and $s$ its offset on the fine grid. Applying
Hadamard gates to the last \(L-\ell\) qubits produces a uniform
superposition of the fine edges belonging to the same coarse edge.
Thus we use the unitary
\begin{equation*}
  U_E^{1{\rm d}}
  =I_{n_\ell}\otimes H^{\otimes(L-\ell)}
\end{equation*}
which satisfies
\begin{equation*}
  \edgeproj_L U_E^{1{\rm d}} V_{\ell,L}\edgeproj_\ell
  =
  \frac{1}{\sqrt{r_{\ell,L}}}\cE_{\ell\to L}^{1{\rm d}}.
\end{equation*}
Its normalization is \(\sqrt{r_{\ell,L}}\).

\begingroup\color{revised}
\medskip\noindent\textbf{Direct interpolation on a transverse coordinate.}
Write $r=r_{\ell,L}=2^{L-\ell}$, and let $X$ denote one $L$-qubit
coordinate register. By~\eqref{eq:high-bit-embedding}, a coarse
node $j$ is represented by $|jr\rangle_X$, whose last $L-\ell$
bits are zero. To obtain the linear interpolation weights, we use
these $L-\ell$ bits for one offset and an auxiliary $(L-1)$-qubit
register $W$, initialized to zero, for the other.
For $Y=X,W$, let $H_\ell(Y)$ denote the Hadamard gates on the
$L-\ell$ least significant qubits of $Y$. For the subtraction,
we interpret $W$ as an unsigned integer with a leading zero.
The circuit in Figure~\ref{fig:refinement}(a) is then given by
\[
 \mathrm{SUB}\,|x,w\rangle=|(x-w)\bmod 2^L,w\rangle,\qquad
 U_{J,\ell\to L}=H_\ell(W)\,\mathrm{SUB}\,H_\ell(W)H_\ell(X).
\]
The two initial Hadamard layers create the state
$r^{-1}\sum_{s,w=0}^{r-1}|jr+s,w\rangle$. For $1\le j<2^\ell$,
\[
 1\le jr+s-w\le 2^L-1.
\]
Thus the subtraction does not wrap around, and all the resulting
indices correspond to interior nodes, irrespective of the final value
of $W$. To determine the coefficient of each fine node, we count
the pairs of offsets giving the same difference. For $|k|<r$, there
are precisely $r-|k|$ pairs $(s,w)$ with $k=s-w$. After applying the
last Hadamard layer, we take the zero component of $W$ and obtain
\begin{align*}
 (I\otimes\langle 0|_W)U_{J,\ell\to L}|jr,0\rangle
 &=r^{-3/2}\sum_{s,w=0}^{r-1}|jr+s-w\rangle\\
 &=\frac1{\sqrt r}\sum_{|k|<r}
 \left(1-\frac{|k|}{r}\right)|jr+k\rangle
 =\frac1{\sqrt r}\,J_\ell|j\rangle .
\end{align*}
Here $J_\ell$ is the nodal prolongation in~\eqref{eq:setup-nodal-prolongation},
with the output embedded in the fine nodal space. The input and output projectors are
$\widetilde P_\ell\otimes |0\rangle\langle0|_W$ and
$P_L\otimes |0\rangle\langle0|_W$, respectively. For $\ell=L$, the
circuit is the identity on this input space.

\begin{figure}[!htbp]
\centering\color{revised}
\textbf{(a)}\quad Nodal prolongation $J_\ell$ from level $\ell$ to level $L$\par\smallskip
\resizebox{\linewidth}{!}{%
\begin{tikzpicture}[circ,y=-.86cm]
\rwire{1}{12.4}{X=\ket{jr}}
\rwire{2}{12.4}{W=\ket0}
\gate{1.55}{1}{H_\ell}
\gate{3.65}{2}{H_\ell}
\gate{10.1}{2}{H_\ell}
\opbox{5.05}{.65}{8.65}{2.35}{\sub:\ X\gets X-W}
\node[anchor=west] at (12.42,2) {$W=0$};
\end{tikzpicture}%
}
\par\medskip
\textbf{(b)}\quad $\mathrm{MAJ}$ and $\mathrm{UMA}$ blocks of the ripple-carry adder\par
\begin{tikzpicture}[circ,y=-.59cm]
\foreach \p/\op in {0/\ma,7/\um}{
\begin{scope}[xshift=\p cm]
\rwire{0}{5.3}{a}\rwire{1}{5.3}{b}\rwire{2}{5.3}{c}
\node[revised] at (2.65,-.61) {$\op$};
\end{scope}}
\cx{.98}{0}{1}\cx{2.65}{0}{2}\cc{4.32}{1}{2}{0}
\cc{7.98}{1}{2}{0}\cx{9.65}{0}{2}\cx{11.32}{2}{1}
\end{tikzpicture}
\caption{Circuit $U_{J,\ell\to L}$ for the nodal prolongation matrix
$J_\ell$ in~\eqref{eq:setup-nodal-prolongation}.
(a) Each $H_\ell$ applies Hadamard gates to the $L-\ell$ least
significant qubits of its register. The $W=0$ signal block is
$J_\ell/\sqrt r$, with no intermediate measurement.
(b) The $\mathrm{MAJ}$ and $\mathrm{UMA}$ gates form the ripple-carry
adder. Reversing the full adder implements subtraction.}
\label{fig:refinement}
\end{figure}
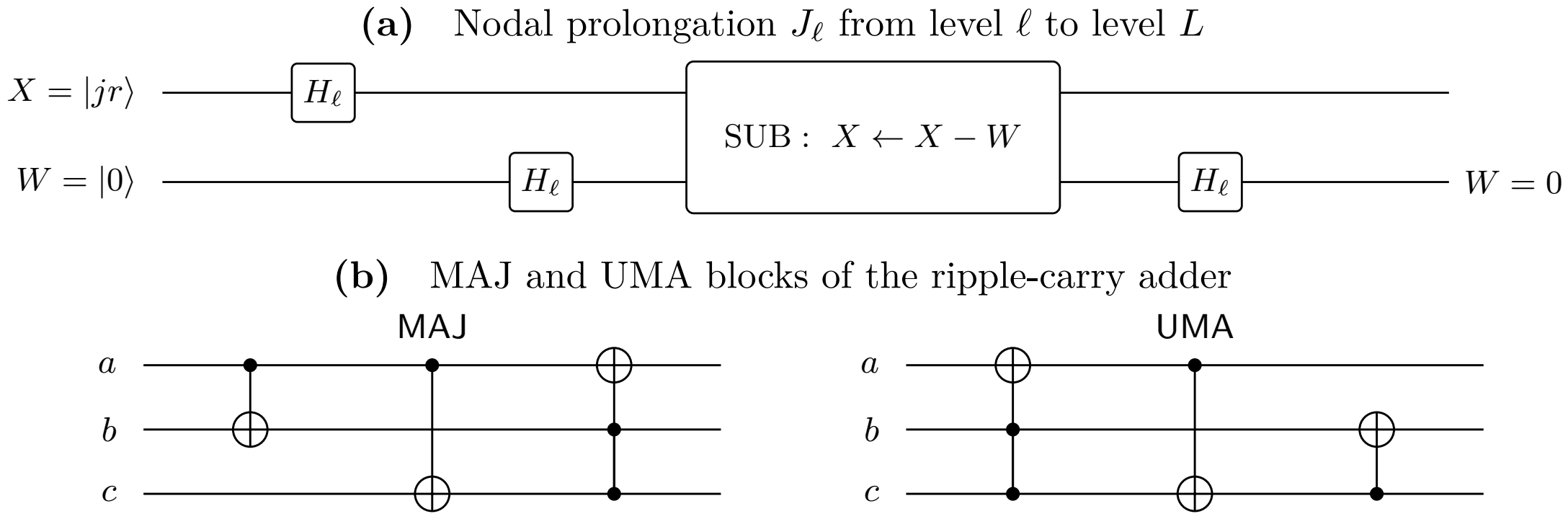

\FloatBarrier
\noindent\textbf{Reversible subtraction.}
The $\mathrm{SUB}$ block in Figure~\ref{fig:refinement}(a) is
implemented by reversing the ripple-carry adder of Cuccaro et
al.~\cite{cdkm}, whose elementary $\mathrm{MAJ}$ and $\mathrm{UMA}$
gates are shown in Figure~\ref{fig:refinement}(b). The subtraction
requires one clean carry qubit, which is restored to $|0\rangle$
after use.
\par\endgroup

For direction $k$, the circuit for $\mathcal E_{\ell\to L}^{(k)}$
uses $U_E^{\mathrm{1d}}$ on $X_k$ and $U_{J,\ell\to L}$ on each
transverse coordinate.
The tensor-product normalization is
\begin{equation*}
  \alpha_{E,k}
  =
  \left(\sqrt{r_{\ell,L}}\right)^{d-1}
  \sqrt{r_{\ell,L}}
  =r_{\ell,L}^{d/2}.
\end{equation*}
The factor $r_{\ell,L}^{-d/2}$ in~\eqref{eq:commuting} cancels this
normalization. Thus the same circuit $U_{\mathsf T,\ell}^{(k)}$
encodes $\mathsf T_{\ell\to L}^{(k)}$ with normalization one.
Selecting these circuits with the direction register implements
the direct sum $\trans_{\ell\to L}=\bigoplus_{k=1}^d
\trans_{\ell\to L}^{(k)}$, with the same normalization.

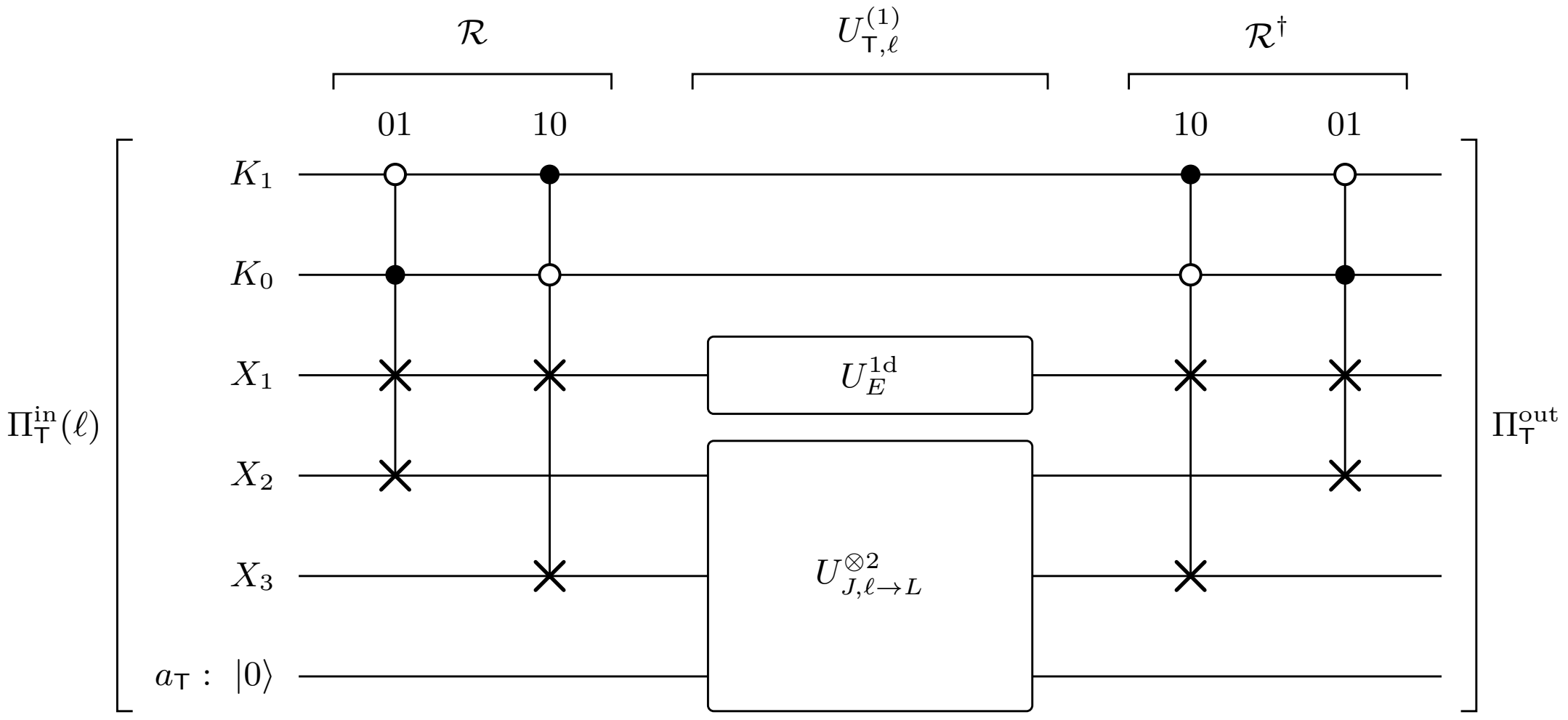
\begin{figure}[!htbp]
\centering
\begin{tikzpicture}[x=1pt,y=-1pt,font=\small,line width=.55pt,
  inner sep=0pt,outer sep=0pt,
  gate/.style={draw=black,fill=white,rounded corners=1.5pt,
               minimum width=84pt,minimum height=20pt,inner sep=2pt}]
 \foreach \y in {0,26,52,78,104,130} \draw (0,\y)--(296,\y);
 \node[anchor=east] at (-6,0) {$K_1$};
 \node[anchor=east] at (-6,26) {$K_0$};
 \foreach \idx/\y in {1/52,2/78,3/104}
   \node[anchor=east] at (-6,\y) {$X_{\idx}$};
 \node[anchor=east] at (-6,130) {$a_{\mathsf T}:\ |0\rangle$};
 \draw (-43,-9)--(-47,-9)--(-47,139)--(-43,139);
 \node[anchor=east] at (-51,65) {$\Pi_{\mathsf T}^{\rm in}(\ell)$};
 \draw (301,-9)--(305,-9)--(305,139)--(301,139);
 \node[anchor=west] at (309,65) {$\Pi_{\mathsf T}^{\rm out}$};
 \foreach \x/\w/\desc in {9/81/{\mathcal R},102/194/{U_{\mathsf T,\ell}^{(1)}},
                           215/287/{\mathcal R^\dagger}}{
   \draw (\x,-22)--(\x,-26)--(\w,-26)--(\w,-22);
   \node at ({(\x+\w)/2},-37) {$\desc$};
 }
 \foreach \pos/\row/\bits in {25/78/01,65/104/10,231/104/10,271/78/01}{
   \node at (\pos,-13) {$\bits$};
   \draw (\pos,0)--(\pos,\row);
   \foreach \y in {52,\row}{
     \draw[line width=1pt,line cap=round]
       (\pos-3.65,\y-3.65)--(\pos+3.65,\y+3.65)
       (\pos-3.65,\y+3.65)--(\pos+3.65,\y-3.65);
   }
 }
 \foreach \pos/\row in {25/0,65/26,231/26,271/0}
   \draw[fill=white,line width=.75pt] (\pos,\row) circle[radius=2.65pt];
 \foreach \pos/\row in {25/26,65/0,231/0,271/26}
   \fill (\pos,\row) circle[radius=2.55pt];
 \node[gate] at (148,52) {$U_E^{\mathrm{1d}}$};
 \node[gate,minimum height=70pt] at (148,104) {$U_{J,\ell\to L}^{\otimes 2}$};
\end{tikzpicture}
\caption{Circuit $U_{\mathsf T,\ell}$ for the interlevel transfer matrix
$\mathsf T_{\ell\to L}$ in~\eqref{eq:commuting} with $d=3$.
Here $K_1$ is the most significant bit of $\mathsf K=K_1K_0$.
Open and filled circles denote controls on $0$ and $1$, respectively.
The paired crosses implement $S_2^{(L)}$ for $01$ and $S_3^{(L)}$ for
$10$. No swap is needed for $00$. In the routed order the two copies of
$U_{J,\ell\to L}$ act on $(X_2,W_2)$ and $(X_3,W_3)$.
The brackets denote the signal projectors~\eqref{eq:19} and~\eqref{eq:20}.}
\label{fig:transfer}
\end{figure}

\Needspace{15\baselineskip}
Let $S_k^{(L)}$ swap the $L$-qubit registers $X_1$ and $X_k$, with
$S_1^{(L)}=I$. The routing network
\[
 \mathcal R=
 \sum_{k=1}^d |k-1\rangle\langle k-1|_{\mathsf K}\otimes S_k^{(L)}
 +\sum_{\kappa=d}^{2^{q_d}-1}
 |\kappa\rangle\langle\kappa|_{\mathsf K}\otimes I
\]
moves the selected coordinate to $X_1$. For $d=3$, $\mathcal R$ consists
of the two controlled exchanges on the left of Figure~\ref{fig:transfer}.
For each exchange, we
compute $a_{\mathrm{sel}}=[\mathsf K=k-1]$, use it to control all $L$
bitwise swaps and uncompute it (Section~\ref{sec:5.2.4}).
We then apply $U_E^{1\mathrm d}$
to $X_1$ and $U_{J,\ell\to L}$ to each of the remaining coordinates.
Applying the controlled exchanges in reverse order implements
$\mathcal R^\dagger$ and restores the original coordinate order.
Thus, for the valid direction labels, we have
\[
 U_{\mathsf T,\ell}
 =\mathcal R^\dagger
   \bigl(I_{\mathsf K}\otimes U_{\mathsf T,\ell}^{(1)}\bigr)\mathcal R,
 \qquad
 U_{\mathsf T,\ell}^{(1)}
 =U_E^{1\mathrm d}\otimes U_{J,\ell\to L}^{\otimes(d-1)}.
\]
\Needspace{12\baselineskip}
{\color{revised}We denote the transverse work registers by
$a_J^{(j)}=W_j$, $j=2,\ldots,d$, in the routed order. They comprise
$a_{\mathsf T}$ and each has $L-1$ bits. Both routing networks leave
$a_{\mathsf T}$ unchanged. Each subtraction restores its
carry, whereas the registers $W_j$ can be entangled with the data and
must be kept until the output projection.}
Let $\Pi_{a_{\mathsf T}}$ project all these ancillas onto zero.
The transfer projectors are
\begin{align}
 \Pi_{\mathsf T}^{\rm in}(\ell)
 &=\Pi_{a_{\mathsf T}}\otimes
 \sum_{\kappa=0}^{d-1}|\kappa\rangle\langle\kappa|_{\mathsf K}
 \otimes\widetilde Q_\ell^{(\kappa+1)},\label{eq:19}\\
 \Pi_{\mathsf T}^{\rm out}
 &=\Pi_{a_{\mathsf T}}\otimes
 \sum_{\kappa=0}^{d-1}|\kappa\rangle\langle\kappa|_{\mathsf K}
 \otimes Q_L^{(\kappa+1)}.\label{eq:20}
\end{align}

\FloatBarrier

\Needspace{18\baselineskip}
\subsection{Circuit for the BPX-preconditioned matrix}
\label{subsec:bpx-assembly}

We now construct the circuit for
$\mathcal A_{\mathrm B}=\mathcal G^\dagger\mathcal G$.
For a fixed level $\ell$, it follows from~\eqref{eq:commuting}
that the circuit for $\mathsf G_\ell=\mathcal C_L\mathcal S_\ell$
is obtained by applying $U_{\mathsf D,\ell}$ from
Section~\ref{subsec:bpx-difference} followed by $U_{\mathsf T,\ell}$
from Section~\ref{subsec:bpx-transfer}, as shown in the first row of
Figure~\ref{fig:level}(a). Indeed, the projectors on the direction and
data registers in~\eqref{eq:18} and~\eqref{eq:19} coincide. For a
valid input, the data lie in the corresponding edge space for
either value of $a_{\mathsf D}$. Since the two circuits use separate
ancillas, we can pass $\mathsf K,X$ directly from one circuit to
the other without an intermediate projection.
Figure~\ref{fig:decrement} shows the decrement shared by all levels
in Figure~\ref{fig:level}(c).

In Figures~\ref{fig:level}(a) and~\ref{fig:routed}, the open square
on $\mathsf K$ and the box connected to it denote an entire routing
network, $\mathcal R$ or $\mathcal R^\dagger$. For $d=3$, each such
network comprises the two controlled exchanges shown on the corresponding
side of Figure~\ref{fig:transfer}. On the branch $\mathsf K=k-1$,
$\mathcal R$ exchanges $X_k$ and $X_1$ and leaves $a_{\mathsf D}$
unchanged. Thus, on the subspace of valid direction labels,
\[
 S_k^{(L)}U_{\Delta,\ell}^{(k)}
 =U_{\Delta,\ell}^{(1)}S_k^{(L)},\qquad
 \mathcal R\operatorname{SELECT}_{\mathsf D,\ell}
 =(I_{\mathsf K}\otimes U_{\Delta,\ell}^{(1)})\mathcal R.
\]
The dashed boxes in Figure~\ref{fig:level}(a) show how routing first
allows all directions to share the difference circuit of
Figure~\ref{fig:2} on $X_1$. On the input signal space, we obtain
\begin{align*}
 U_{\mathsf G,\ell}
 &=U_{\mathsf T,\ell}U_{\mathsf D,\ell}
 =\mathcal R^\dagger U_{\mathsf T,\ell}^{(1)}
 (\mathcal R\operatorname{SELECT}_{\mathsf D,\ell})(B_d\otimes I)\\
 &=\mathcal R^\dagger
 \underbrace{U_{\mathsf T,\ell}^{(1)}U_{\Delta,\ell}^{(1)}}_{U_\ell^{\mathrm{can}}}
 \mathcal R(B_d\otimes I).
\end{align*}
The fixed-direction block has normalization $2$, giving
$\alpha_{\mathsf G,\ell}=2\sqrt d$ after direction preparation.

\begingroup\color{revised}
\medskip\noindent\textbf{Sharing the arithmetic over all levels.}
In Figure~\ref{fig:level}(a), only $U_\ell^{\mathrm{can}}$ depends on
$\ell$. On valid level labels and the corresponding embedded nodal
inputs, Figure~\ref{fig:level}(c) implements
\[
 \operatorname{SELECT}_{\mathrm{lev}}
 =\sum_{\ell=1}^{L}|\ell-1\rangle\langle\ell-1|_{\mathsf C}
       \otimes U_\ell^{\mathrm{can}},
\]
where we omit the work register $a_f$, which starts and ends in the
zero state. The decoder converts $\ell-1$ into flags shared by the
difference, edge copy and interpolation blocks of $U_\ell^{\mathrm{can}}$.

\smallskip\noindent\emph{Computing the level flags.}
To select the $L-\ell$ least significant qubits at level $\ell$, we
use the flags $f_t=[c<t]=[\ell\le t]$ for $1\le t<L$, where
$c=\ell-1$ and $[P]$ is one if $P$ holds and zero otherwise.
The decoder $\mathcal F$ acts on the $q_L=\lceil\log_2 L\rceil$ qubits
of $\mathsf C$ and $r_L=L-1-q_L$ clean qubits in $a_f$.
\[
 \mathcal F:\ |0^{r_L}\rangle_{a_f}|c\rangle_{\mathsf C}
 \longmapsto |f_1\cdots f_{L-1}\rangle
 = |0^{\ell-1}1^{L-\ell}\rangle .
\]
For $L=4$ and $\ell=2$, the circuit in Figure~\ref{fig:level}(b)
maps $|0\rangle_{a_f}|01\rangle_{\mathsf C}$ to $|011\rangle$.
The two active flags $f_2$ and $f_3$ select bits $1$ and $0$,
respectively, in Figure~\ref{fig:level}(c).
Appendix~\ref{app:decoder} gives the recursive construction for general $L$.

\Needspace{17\baselineskip}
\smallskip\noindent\emph{Sharing the interpolation circuit.}
On a data or work register $Y$, the flag $f_t$ controls the Hadamard
gate on bit $L-1-t$. Thus the layer
\[
 H_f(Y)=\prod_{t=1}^{L-1}\mathrm{CH}(f_t,Y_{L-1-t})
\]
acts as $H_\ell(Y)$ at level $\ell$.

We use $H_f(X_1)$ for edge copying. For each pair
$(X,W)=(X_j,W_j)$ with $j=2,\ldots,d$, replacing the three $H_\ell$
layers in Figure~\ref{fig:refinement}(a) by $H_f$ gives
\[
 U_{J,f}=H_f(W)\,\mathrm{SUB}\,H_f(W)H_f(X).
\]
The interpolation block in Figure~\ref{fig:level}(c) implements
$U_{J,f}^{\otimes(d-1)}$ with one unconditional subtraction per
transverse coordinate.

Since the flags are used only as controls, $\mathcal F^\dagger$
restores $|c\rangle_{\mathsf C}$ and clears $a_f$ after the last
controlled operation. For the transfer alone, we apply $\mathcal R$
before decoding and $\mathcal R^\dagger$ after uncomputation.

\medskip\noindent\textbf{Sharing the decrement across all levels.}
Next, we show how the same flags can be used to implement the
difference on all levels with a single decrement. Recall
from~\eqref{eq:high-bit-embedding} that the index $j$ on level
$\ell$ is stored as $jr$ in $X_1$, where $r=2^{L-\ell}$.
Decreasing $j$ by one therefore amounts to subtracting $r$ from
the integer stored in $X_1$,
\[
 |jr\rangle\longmapsto |(j-1)r\rangle.
\]
For example, when $L=4$, the same input state $|1000\rangle$
is mapped to a different output at each level,
\[
 \begin{aligned}
 \ell=2:\quad &|1000\rangle\longmapsto |0100\rangle,\\
 \ell=3:\quad &|1000\rangle\longmapsto |0110\rangle,\\
 \ell=4:\quad &|1000\rangle\longmapsto |0111\rangle.
 \end{aligned}
\]

To implement these level-dependent decrements using a single
arithmetic circuit, observe that
\[
 jr-1=(j-1)r+(r-1).
\]
Since $r=2^{L-\ell}$, the binary representation of $jr-1$ consists
of the $\ell$-bit representation of $j-1$ followed by $L-\ell$ ones.
It therefore suffices to first decrement the full $L$-qubit register
by one and then flip its $L-\ell$ least significant qubits,
\[
 |jr\rangle\xrightarrow{\;\Xi_L\;}|(j-1)r+(r-1)\rangle
 \xrightarrow{\;I^{\otimes\ell}\otimes X^{\otimes(L-\ell)}\;}
 |(j-1)r\rangle.
\]
In the above example, the shared decrement first maps $|1000\rangle$
to $|0111\rangle$. Flipping the last two, one, or zero qubits gives
the desired outputs for $\ell=2,3,4$, respectively.

\Needspace{39\baselineskip}
As in Figure~\ref{fig:2}, the decrement in Figure~\ref{fig:level}(c)
is controlled only by $a_{\mathsf D}$, and $XZX$ acts unconditionally
on $a_{\mathsf D}$. To see why no additional control is needed,
note that the input signal space contains only labels $c<L$.
For the adjoint circuit, the state
$B_L|0\rangle=L^{-1/2}\sum_{c=0}^{L-1}|c\rangle$ also contains
only valid labels. On unused labels $c\ge L$, the same gates define
a reversible extension. The flags need not vanish there.
For a valid level $\ell$, the decrement is followed by the correction
\[
 \prod_{t=1}^{L-1}\mathrm{CCX}(a_{\mathsf D},f_t;X_{1,L-1-t}).
\]
Since $f_t=[\ell\le t]$, these gates flip exactly the lowest $L-\ell$
qubits on the decrement branch.

\medskip\noindent\textbf{Implementation of the controlled decrement.}
Figure~\ref{fig:decrement} implements $\mathrm C\mathsf\Xi_L$
with $L-2$ clean ancillas and $O(L)$ elementary gates for $L\ge2$.
Use $a_{\mathsf D}$ directly as the initial borrow $b_0$.
For $0\le i\le L-2$, update the data bit and propagate the borrow by
\[
 x'_i=x_i\oplus b_i,\qquad b_{i+1}=b_i\land x'_i=b_i\land\neg x_i.
\]
Only $b_1,\ldots,b_{L-2}$ require storage. A final Toffoli with
controls $b_{L-2}$ and $x'_{L-2}$ updates $x_{L-1}$ directly.
Reversing the borrow computation restores all $L-2$ ancillas
to $|0\rangle$.

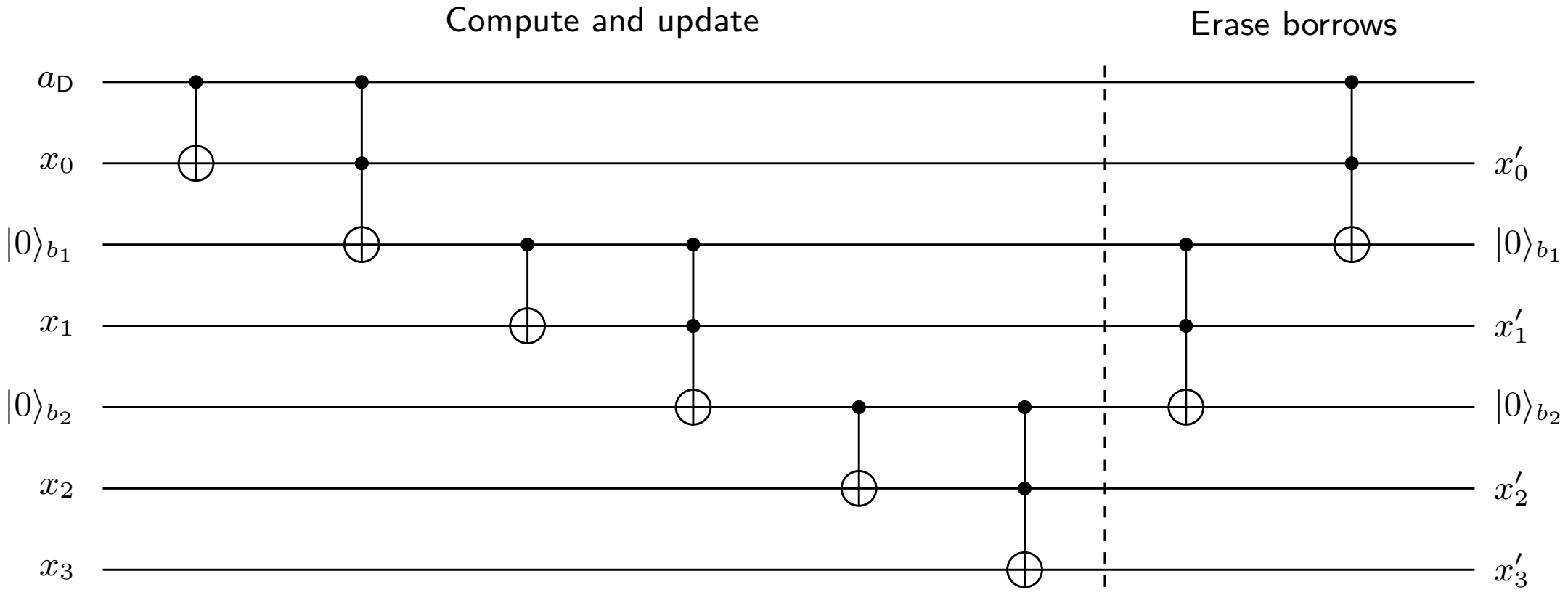
\begin{figure}[!htbp]
\centering
\begin{tikzpicture}[circ,y=-.74cm]
\foreach \i/\lab in {0/a_{\mathsf D},1/x_0,2/{\ket0_{b_1}},3/x_1,4/{\ket0_{b_2}},5/x_2,6/x_3}{
\rwire{\i}{12.5}{\lab}}
\cx{.85}{0}{1}\cc{2.36}{0}{1}{2}
\cx{3.87}{2}{3}\cc{5.38}{2}{3}{4}
\cx{6.89}{4}{5}\cc{8.40}{4}{5}{6}
\draw[dashed,revised] (9.13,-.20)--(9.13,6.30);
\cc{9.87}{2}{3}{4}\cc{11.38}{0}{1}{2}
\foreach \i/\j in {2/1,4/2}{\node[anchor=west] at (12.55,\i) {$\ket0_{b_{\j}}$};}
\foreach \i/\j in {1/0,3/1,5/2,6/3}{\node[anchor=west] at (12.55,\i) {$x'_{\j}$};}
\node[revised] at (4.55,-.73) {\sffamily Compute and update};
\node[revised] at (10.85,-.73) {\sffamily Erase borrows};
\end{tikzpicture}
\caption{Circuit for the controlled decrement
$\mathrm C\mathsf\Xi_L=\operatorname{diag}(I,\mathsf\Xi_L)$
for $L=4$, with $x_0$ the least significant bit.
The control $a_{\mathsf D}$ serves as $b_0$. Both borrow qubits
return to $|0\rangle$ before the level-dependent correction in
Figure~\ref{fig:level}(c).}
\label{fig:decrement}
\end{figure}
\begin{figure}[!htbp]
\centering
\newcommand{\componentbracket}[4]{%
  \draw[line width=.55pt] (#1,#3) -- ([yshift=-4pt]#1,#3) --
    node[midway,below=3pt,font=\footnotesize,inner sep=0pt] {#4}
    ([yshift=-4pt]#2,#3) -- (#2,#3);}
\rev{\textbf{(a)}\quad Fixed-level block $\mathsf G_\ell=\mathcal C_L\mathcal S_\ell$}\par\smallskip
\vspace{3pt}\scalebox{.895}{%
\begin{tikzpicture}[x=1pt,y=-1pt,inner sep=0pt,outer sep=0pt,font=\small,line width=.55pt,
 gate/.style={draw,fill=white,rounded corners=1.5pt,
    minimum width=22pt,minimum height=18pt,inner sep=1.5pt},
 chain/.style={-Latex,line width=.55pt,shorten >=2pt,shorten <=2pt},
 focus/.style={dash pattern=on 3pt off 2pt,rounded corners=2pt,line width=.6pt}]
 \node[anchor=east] at (-6,0) {\emph{Direct}};
 \node[anchor=east] at (-6,48) {\emph{Optimized}};
 \foreach \y in {0,48}{
   \node (B\y) at (14,\y) {$B_d$};
   \node (T\y) at (238,\y) {$U_{\mathsf T,\ell}^{(1)}$};
   \node (R\y) at (315,\y) {$\mathcal R^\dagger$};
   \draw[chain] (T\y)--(R\y);
   \draw[focus] (31,\y-12) rectangle (180,\y+12);
 }
 \node (a1) at (80,0) {$\operatorname{SELECT}_{\mathsf D,\ell}$};
 \node (a2) at (158,0) {$\mathcal R$};
 \node (b1) at (47,48) {$\mathcal R$};
 \node (b2) at (123,48) {$U_{\Delta,\ell}^{(1)}$};
 \draw[chain] (B0)--(a1);
 \draw[chain] (a1)--(a2);
 \draw[chain] (a2)--(T0);
 \draw[chain] (B48)--(b1);
 \draw[chain] (b1)--(b2);
 \draw[chain] (b2)--(T48);
 \draw (4,-17)--(4,-21)--(123,-21)--(123,-17);
 \draw (132,-17)--(132,-21)--(329,-21)--(329,-17);
 \node at (63,-31) {Section~\ref{subsec:bpx-difference}\quad $U_{\mathsf D,\ell}$};
 \node at (230,-31) {Section~\ref{subsec:bpx-transfer}\quad $U_{\mathsf T,\ell}$};
 \node[font=\normalsize] at (70,24) {$\Downarrow$};
 \node[anchor=west,font=\small] at (80,24) {Route $X_k$ to $X_1$ first};
 \begin{scope}[shift={(0,85)}]
 \foreach \y in {0,26,52,78,104} \draw (0,\y)--(337,\y);
 \node[anchor=east] at (-5,0) {$a_{\mathsf D}:\ |0\rangle$};
 \node[anchor=east] at (-5,26) {$\mathsf K:\ |0^{q_d}\rangle$};
 \node[anchor=east] at (-5,52) {$X_1$};
 \node[anchor=east] at (-5,78) {$X_{2:d}$};
 \node[anchor=east] at (-5,104) {$a_{\mathsf T}:\ |0\rangle$};
 \draw (-47,44)--(-51,44)--(-51,86)--(-47,86);
 \node[anchor=east] at (-55,65) {$\Pi_\ell^{\mathrm n}$};
 \draw (341,18)--(345,18)--(345,86)--(341,86);
 \node[anchor=west] at (349,52) {$\Pi_L^{\mathrm e}$};
 \node[gate,minimum width=25pt] at (14,26) {$B_d$};
 \foreach \x in {47,315}{
    \draw (\x,26)--(\x,65);
    \draw[fill=white,line width=.75pt] (\x-2.45,23.55) rectangle (\x+2.45,28.45);
 }
 \node at (47,14) {$\mathcal R$};
 \node at (315,14) {$\mathcal R^\dagger$};
 \node[gate,minimum width=34pt,minimum height=45pt] at (47,65) {$S_k^{(L)}$};
 \node[gate,minimum width=36pt,minimum height=45pt] at (315,65) {$(S_k^{(L)})^\dagger$};
 \node[gate,minimum width=18pt] at (79,0) {$H$};
 \node[gate,minimum width=32pt] at (108,0) {$XZX$};
 \fill (139,0) circle (2.5pt);
 \draw (139,0)--(139,52);
 \node[gate,minimum width=24pt] at (139,52) {$\mathsf\Xi_\ell$};
 \node[gate,minimum width=18pt] at (167,0) {$H$};
 \node[gate,minimum width=42pt,minimum height=20pt] at (205.5,52)
       {$U_E^{\mathrm{1d}}$};
 \node[gate,minimum width=56pt,minimum height=45pt] at (263.5,91)
       {$U_{J,\ell\to L}^{\otimes(d-1)}$};
 \draw (70,-13)--(70,-17)--(176,-17)--(176,-13);
 \draw (183,-13)--(183,-17)--(293,-17)--(293,-13);
 \componentbracket{70}{176}{118}{Difference}
 \componentbracket{183}{228}{118}{Edge copy}
 \componentbracket{234}{293}{118}{Interpolation}
 \draw (70,138)--(70,142)--(293,142)--(293,138);
 \node at (181.5,152) {$U_\ell^{\mathrm{can}}$};
 \end{scope}
\end{tikzpicture}%
}
\par\medskip
{\color{revised}\textbf{(b)}\quad Recursive level decoder $\mathcal F$ for $L=4$\par\smallskip
\scalebox{.895}{%
\begin{tikzpicture}[circ,y=-.91cm]
\rwire{0}{9.4}{\ket0}
\rwire{1}{9.4}{\ket{c_1}}
\rwire{2}{9.4}{\ket{c_0}}
\gate{1.15}{1}{X}\gate{1.15}{2}{X}
\cc{3.52}{2}{1}{0}
\cx{5.88}{1}{2}
\cx{8.25}{0}{2}
\foreach \i/\j in {0/1,1/2,2/3}{
 \node[anchor=west] at (9.50,\i) {$\ket{f_{\j}}$};}
\end{tikzpicture}%
}
\par\medskip
\begingroup
\renewcommand{\rwire}[3]{\draw[revised] (-.54,#1)--(#2,#1);\node[anchor=east] at (-.61,#1) {$#3$};}
\scalebox{.895}{%
\begin{tikzpicture}[circ,x=.850cm,y=-.79cm]
\draw[line width=.65pt,dash pattern=on 3pt off 2pt,rounded corners=3pt]
     (-.16,-.79) rectangle (14.30,6.81);
\node[fill=white,inner xsep=5pt,inner ysep=2pt] at (7.07,-.79)
     {\textbf{(c)}\quad $\operatorname{SELECT}_{\mathrm{lev}}$ oracle};
\rwire{0}{.14}{\ket{0^{r_L}}_{a_f}}
\rwire{1}{.14}{\mathsf C}
\foreach \y in {0,1}{\draw (14.00,\y)--(14.68,\y);}
\node[anchor=west] at (14.75,0) {$\ket{0^{r_L}}_{a_f}$};
\node[anchor=west] at (14.75,1) {$\mathsf C$};
\draw (1.12,.50)--(13.02,.50);
\draw (1.67,.66)--(1.95,.34);
\node[above,inner sep=2pt] at (2.55,.40) {$f_1,\ldots,f_{L-1}$};
\rwire{2}{14.68}{a_{\mathsf D}}
\rwire{3}{14.68}{X_1}
\rwire{4}{14.68}{X_{2:d}}
\rwire{5}{14.68}{a_{\mathsf T}}
\opbox{.14}{-.36}{1.12}{1.36}{\mathcal F}
\gate{.86}{2}{H}
\node[gt,minimum width=33pt] at (2.18,2) {$XZX$};
\draw[revised](3.44,2)--(3.44,3);\dotq{3.44}{2}
\gate{3.44}{3}{\mathsf\Xi_L}
\draw[revised](4.99,.50)--(4.99,3);\dotq{4.99}{.50}\dotq{4.99}{2}
\node[above,fill=white,inner sep=1pt] at (4.99,.36) {$f_t$};
\gate{4.99}{3}{X_{L-1-t}}
\node[font=\scriptsize] at (4.99,3.65) {$t=1,\ldots,L-1$};
\gate{6.34}{2}{H}
\foreach \pos/\row in {7.67/3,9.10/4,9.94/5,12.50/5}{
  \draw[revised] (\pos,.50)--(\pos,\row);
  \dotq{\pos}{.50}
  \node[above,fill=white,inner sep=1pt] at (\pos,.36) {$f_t$};
  \gate{\pos}{\row}{H}
}
\opbox{10.58}{3.61}{11.86}{5.39}{\sub}
\componentbracket{.47}{6.67}{5.65}{Difference}
\componentbracket{6.78}{8.56}{5.65}{Edge copy}
\componentbracket{8.68}{12.98}{5.65}{Interpolation}
\opbox{13.02}{-.36}{14.00}{1.36}{\mathcal F^\dagger}
\end{tikzpicture}%
}\endgroup\par}
\caption{\rev{(a) Circuit $U_{\mathsf G,\ell}$ for
$\mathsf G_\ell=\mathsf T_{\ell\to L}\mathsf D_\ell$ in~\eqref{eq:commuting}.
Routing first lets all $d$ directions share one decrement on $X_1$.
Open squares denote the routing operations in Figure~\ref{fig:transfer}.
(b) The decoder $\mathcal F$ for $L=4$ uses one clean qubit.
(c) The dashed box expands $\operatorname{SELECT}_{\mathrm{lev}}$
in Figure~\ref{fig:routed}. Matching brackets identify the three
blocks of $U_\ell^{\mathrm{can}}$ in (a) and (c). The slashed wire
carries the $L-1$ flags on $a_f$ and $\mathsf C$. Only
$a_{\mathsf D}$ controls $\mathsf\Xi_L$. Each $H$ linked to $f_t$
denotes $L-1$ controlled Hadamards per register. The subtraction
is unconditional. $\mathcal F^\dagger$ restores both registers.}}
\label{fig:level}
\end{figure}
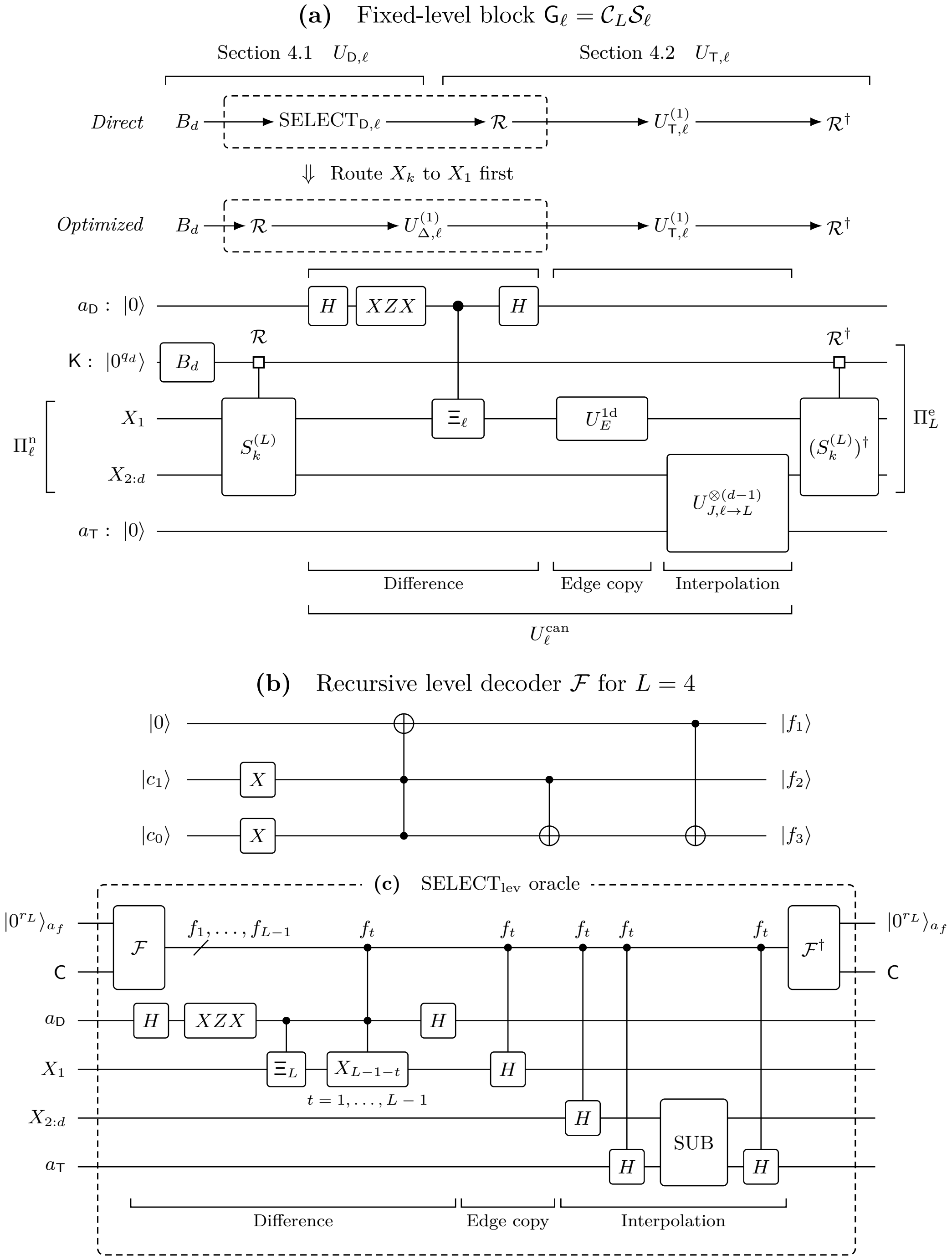

To obtain Figure~\ref{fig:routed}(a), we replace $U_\ell^{\mathrm{can}}$
in Figure~\ref{fig:level}(a) by the $\operatorname{SELECT}_{\mathrm{lev}}$
oracle in Figure~\ref{fig:level}(c). Since the directional differences
are stacked vertically, $B_d$ prepares a uniform superposition of
directions before routing, and the output retains the direction label.
The blocks $\mathsf G_\ell$ are concatenated horizontally in $\mathcal G$,
so we apply $B_L^\dagger$ after level selection to sum their contributions
coherently in the $|0\rangle_{\mathsf C}$ signal block. Thus
\[
 U_{\mathrm{lev}}=(B_L^\dagger\otimes I)\operatorname{SELECT}_{\mathrm{lev}},
 \qquad U_{\mathcal G}=\mathcal R^\dagger U_{\mathrm{lev}}\mathcal R(B_d\otimes I).
\]
\par\endgroup

\FloatBarrier
\begin{figure}[!htbp]
\centering
\resizebox{\linewidth}{!}{%
\begin{tikzpicture}[x=1pt,y=1pt,font=\small,line width=.55pt,
  gate/.style={draw=black,fill=white,rounded corners=1.5pt,
      minimum width=27pt,minimum height=19pt,inner sep=1.5pt},
  branch/.style={gate,minimum width=42pt,minimum height=72pt},
  dots/.style={fill=white,inner xsep=1pt,inner ysep=0pt},
  control/.style={below,font=\footnotesize,inner sep=1pt}]
 \node[anchor=west,inner sep=0pt] at (-56,35)
    {\textbf{(a)}\quad Multilevel circuit $U_{\mathcal G}$ for $\mathcal G=\mathcal C_L\mathcal S$};
 \foreach \y in {0,-30,-56,-82,-108,-138}
   \draw (0,\y)--(338,\y);
 \node[left] at (0,0)    {$\mathsf K:\ |0^{q_d}\rangle$};
 \node[left] at (0,-30)  {$X:\ \Pi_\ell^{\mathrm n}$};
 \node[left] at (0,-56) {$|0^{r_L}\rangle_{a_f}$};
 \node[right] at (338,-56) {$|0^{r_L}\rangle_{a_f}$};
 \node[left] at (0,-82)  {$a_{\mathsf T}:\ |0\rangle$};
 \node[left] at (0,-108)  {$a_{\mathsf D}:\ |0\rangle$};
 \node[left] at (0,-138) {$\mathsf C:\ |\ell-1\rangle$};
 \draw (342,7)--(346,7)--(346,-37)--(342,-37);
 \node[right] at (347,-15) {$\Pi_L^{\mathrm e}$};
 \node[gate] at (18,0) {$B_d$};
 \foreach \x in {50,288}{
    \draw (\x,0)--(\x,-30);
    \draw[fill=white,line width=.75pt] (\x-2.45,-2.45) rectangle (\x+2.45,2.45);
 }
 \node[above,inner sep=2pt] at (50,4) {$\mathcal R$};
 \node[above,inner sep=2pt] at (288,4) {$\mathcal R^\dagger$};
 \node[gate,minimum width=36pt,minimum height=23pt] at (50,-30) {$S_k^{(L)}$};
 \node[gate,minimum width=36pt,minimum height=23pt] at (288,-30) {$(S_k^{(L)})^\dagger$};
 \node[gate,draw=revised,text=revised,minimum height=128pt,minimum width=126pt]
    at (166,-84) {$\operatorname{SELECT}_{\mathrm{lev}}$};
 \node[gate] at (251,-138) {$B_L^\dagger$};
 \draw (81,-157)--(81,-161)--(265,-161)--(265,-157);
 \node[below,inner sep=1.5pt] at (173,-161) {$U_{\mathrm{lev}}$};
 \begin{scope}[yshift=-230pt]
 \node[anchor=west,inner sep=0pt] at (-56,44)
    {\textbf{(b)}\quad Gram circuit $U_{\mathrm B}$ for $\mathcal A_{\mathrm B}=\mathcal G^\dagger\mathcal G$};
 \foreach \y in {7,-30,-56,-82,-110,-137,-164,-190,-216}
    \draw (0,\y)--(338,\y);
 \node[left] at (0,7)    {$\mathsf K:\ |0^{q_d}\rangle$};
 \node[left] at (0,-30)  {$\mathsf C_R:\ |\ell-1\rangle$};
 \node[left] at (0,-56)  {$a_{\mathsf D,R}:\ |0\rangle$};
 \node[left] at (0,-82)  {$a_{\mathsf T,R}:\ |0\rangle$};
 \node[left] at (0,-110) {$X:\ \Pi_\ell^{\mathrm n}$};
 \node[left] at (0,-137) {$|0^{r_L}\rangle_{a_f}$};
 \node[right] at (338,-137) {$|0^{r_L}\rangle_{a_f}$};
 \node[left] at (0,-164) {$a_{\mathsf T,L}:\ |0\rangle$};
 \node[left] at (0,-190) {$a_{\mathsf D,L}:\ |0\rangle$};
 \node[left] at (0,-216) {$\mathsf C_L:\ |0^{q_L}\rangle$};
 \node[right] at (338,-110) {$X$};
 \node[right] at (338,-216) {$\mathsf C_L$};
 \node[gate] at (17,7) {$B_d$};
 \node[gate] at (321,7) {$B_d^\dagger$};
 \foreach \x in {50,288}{
    \draw (\x,7)--(\x,-110);
    \draw[fill=white,line width=.75pt] (\x-2.45,4.55) rectangle (\x+2.45,9.45);
 }
 \node[above,inner sep=2pt] at (50,11) {$\mathcal R$};
 \node[above,inner sep=2pt] at (288,11) {$\mathcal R^\dagger$};
 \node[gate,minimum width=36pt,minimum height=23pt] at (50,-110) {$S_k^{(L)}$};
 \node[gate,minimum width=36pt,minimum height=23pt] at (288,-110) {$(S_k^{(L)})^\dagger$};
 \node[above,inner sep=2pt,font=\small] at (169,-137) {$a_f$};
 \node[gate,minimum width=74pt,minimum height=127pt] at (115,-83.5)
    {$\operatorname{SELECT}_{\mathrm{lev}}^{(R)}$};
 \node[gate] at (169,-30) {$B_L^\dagger$};
 \node[gate] at (169,-216) {$B_L$};
 \node[gate,minimum width=74pt,minimum height=126pt] at (223,-163)
    {$\bigl(\operatorname{SELECT}_{\mathrm{lev}}^{(L)}\bigr)^\dagger$};
 \draw (78,-17.5)--(78,-14)--(183,-14)--(183,-17.5);
 \node[above,inner sep=1pt] at (130.5,-14) {$U_{\mathrm{lev}}^{(R)}$};
 \draw (155,-232)--(155,-236)--(260,-236)--(260,-232);
 \node[below,inner sep=1pt] at (207.5,-237)
          {$\bigl(U_{\mathrm{lev}}^{(L)}\bigr)^\dagger$};
 \end{scope}
\end{tikzpicture}%
}
\caption{(a) Circuit $U_{\mathcal G}$ for the preconditioned gradient
$\mathcal G=\mathcal C_L\mathcal S$. Figure~\ref{fig:level}(c) expands
$\operatorname{SELECT}_{\mathrm{lev}}$.
(b) Circuit $U_{\mathrm B}$ for the matrix $\mathcal A_{\mathrm B}$ in~\eqref{eq:setup-preconditioned-system}.
At level $m$ the output signal has $\mathsf C_L=m-1$,
$X$ in $\operatorname{Ran}(\Pi_m^{\mathrm n})$, and all other registers
in the zero state. The two oracles use $\mathsf C_R$ and
$\mathsf C_L$, respectively, and share the $r_L$ clean qubits of $a_f$.
Each oracle restores its level label and clears $a_f$.
Both panels use the routing notation of Figure~\ref{fig:level}(a).}
\label{fig:routed}
\end{figure}
\Needspace{6\baselineskip}
With $a_f$ in $|0^{r_L}\rangle$ at both input and output,
we write the signal projectors on the logical registers only. Let
$\Pi_{\mathrm{work}}$ project $a_{\mathsf D},a_{\mathsf T}$ onto zero.
For $U_{\mathcal G}$ we have
\begin{align*}
 \Pi_{\mathcal G}^{\mathrm{in}}
 &=\Pi_{\mathrm{work}}\otimes
 \sum_{\ell=1}^{L}|\ell-1\rangle\langle\ell-1|_{\mathsf C}
 \otimes |0\rangle\langle0|_{\mathsf K}\otimes\Pi_\ell^{\mathrm n},\\
 \Pi_{\mathcal G}^{\mathrm{out}}
 &=\Pi_{\mathrm{work}}\otimes|0\rangle\langle0|_{\mathsf C}
 \otimes\Pi_L^{\mathrm e}.
\end{align*}
For an input with level components $\psi_\ell$, the unnormalized output in the
signal space is
\[
 \frac{1}{2\sqrt{dL}}\sum_{\ell=1}^L\mathsf G_\ell\psi_\ell,
 \qquad
 \mathcal G=[\,\mathsf G_1\ \cdots\ \mathsf G_L\,],
\]
because $\langle0|B_L^\dagger|\ell-1\rangle=1/\sqrt L$.
Hence $\alpha_{\mathcal G}=2\sqrt{dL}$.

\Needspace{10\baselineskip}
The $(m,\ell)$ block of the Gram matrix $\mathcal A_{\mathrm B}$ is
$\mathsf G_m^\dagger\mathsf G_\ell$. To obtain Figure~\ref{fig:routed}(b),
we therefore apply the circuit in Figure~\ref{fig:routed}(a) followed by
the adjoint of a second copy. The two copies share $\mathsf K$ and $X$,
so the adjacent routing operations cancel in the product
\begin{align*}
 U_{\mathrm B}
 &=U_{\mathcal G}^{(L)\dagger}U_{\mathcal G}^{(R)}\\
 &=(B_d^\dagger\otimes I)\mathcal R^\dagger
 U_{\mathrm{lev}}^{(L)\dagger}
 \underbrace{\mathcal R\mathcal R^\dagger}_{I_{\mathsf K,X}}
 U_{\mathrm{lev}}^{(R)}\mathcal R(B_d\otimes I).
\end{align*}
To allow the input level $\ell$ and output level $m$ to vary independently,
we use separate level registers $\mathsf C_R$ and $\mathsf C_L$.
Thus $B_L^\dagger$ on $\mathsf C_R$ and $B_L$ on $\mathsf C_L$ cannot
cancel. The input ($s=R$) and output ($s=L$)
signal projectors on $\mathsf C_s,X$ are
$\sum_{m=1}^L |m-1\rangle\langle m-1|_{\mathsf C_s}\otimes\Pi_m^{\mathrm n}$,
with all other registers set to zero in each signal space.

\FloatBarrier
\begin{theorem}[Normalization of the explicit construction]\label{thm:4.2}
With exact direction and level state preparation, the unitary
$U_{\mathrm B}$ is an exact block-encoding of $\mathcal A_{\mathrm B}$
with normalization
\[
 \alpha_{\mathrm B}=\alpha_{\mathcal G}^2=4dL .
\]
\end{theorem}
\begin{proof}
The stacked difference has normalization $2\sqrt d$ and the
transfer has normalization one. Thus each $\mathsf G_\ell$ has
normalization $2\sqrt d$. Combining the $L$ blocks gives
$2\sqrt{dL}$.
\rev{For a valid input $(\ell,x)$ on the right and a valid output $(m,y)$
on the left, the matrix element of $U_{\mathrm B}$ equals
\[
 {}_L\langle m,y|U_{\mathcal G}^{(L)\dagger}U_{\mathcal G}^{(R)}
 |\ell,x\rangle_R
 =\frac{\langle\mathsf G_m y,\mathsf G_\ell x\rangle}{4dL}.
\]
Each factor leaves the other factor's level, difference and
interpolation registers at zero. Thus the inner product selects both
signal blocks without an intermediate projection. The shared decoder,
borrow and carry qubits return to zero on every branch.}
\end{proof}

Table~\ref{tab:1} summarizes the normalization factors.
\begin{table}[!htbp]
\centering
\caption{Normalization factors. Here $r=2^{L-\ell}$.}
\label{tab:1}
\small
\renewcommand{\arraystretch}{1.89315}
\begin{tabularx}{\textwidth}{@{}>{\raggedright\arraybackslash}p{39mm}
  >{\centering\arraybackslash}p{51mm}
  >{\raggedright\arraybackslash}X@{}}
\toprule
Encoded matrix & Normalization & Construction\\
\midrule
\(\widehat{\diff}_\ell\)
& \(2\sqrt d\) & Directional stacking\\
\(\cE_{\ell\to L}^{(k)}\)
& \((\sqrt r)^d=r^{d/2}\) & Tensor product\\
\(\trans_{\ell\to L}^{(k)}\)
& \(r^{-d/2}r^{d/2}=1\) & Scaling in~\eqref{eq:commuting}\\
\(\trans_{\ell\to L}\)
& \(1\) & Controlled direct sum\\
\(\gblock_\ell=\cC_L\cS_\ell\)
& \(1\cdot 2\sqrt d=2\sqrt d\) & Matrix product\\
\(\cG=\cC_L\cS\)
& \(\sqrt L\cdot 2\sqrt d=2\sqrt{dL}\) & Horizontal concatenation\\
\(\cA_{\rm B}=\cG^\dagger\cG\)
& \((2\sqrt{dL})^2=4dL\) & Gram product\\
\bottomrule
\end{tabularx}
\end{table}

\FloatBarrier
\Needspace{10\baselineskip}
\section{Complexity analysis}
\label{sec:5}

We first count the qubits and elementary gates for $U_{\mathrm B}$ in
Figure~\ref{fig:routed}(b) and the gradient circuit in Figure~\ref{fig:routed}(a).
Using the spectral bounds in Theorem~\ref{thm:fd-bpx-dimension-explicit}
and the normalization in Theorem~\ref{thm:4.2}, we then estimate the
complexity of preparing the multilevel coefficient state by QSVT
for both circuits.

\subsection{Qubit complexity}
\label{sec:5.1}

Table~\ref{tab:2} lists the registers of the two circuits in
Figure~\ref{fig:routed}. Let $q_d=\lceil\log_2 d\rceil$ and
$q_L=\lceil\log_2 L\rceil$. In $U_{\mathcal G}$, the $d$ coordinate
registers $X_1,\ldots,X_d$ contain $L$ qubits each. At level $\ell$,
we use the $L-\ell$ low bits of the selected register to copy edge
values. All levels and directions share the LCU qubit $a_{\mathsf D}$,
so the stacked difference circuit uses $dL+q_d+1$ qubits.
For interpolation, we group the offset registers for the transverse
coordinates into $a_{\mathsf T}=(W_2,\ldots,W_d)$.
Each $W_j$ needs $L-1$ qubits at level one and serves all levels
until $B_L^\dagger$ mixes the level labels.

The two factors of $U_{\mathrm B}$ in Figure~\ref{fig:routed}(b) share
the data register $X$ and the direction register $\mathsf K$.
The registers $\mathsf C_R$ and $\mathsf C_L$ store the input and
output levels, respectively. Each factor uses its own $a_{\mathsf D}$
and $a_{\mathsf T}$ since they may remain entangled with the data
until the final projection. Implementing $B_d$ and $B_L$ without
ancillas, we obtain the persistent qubit counts
\begin{align*}
 n_{\mathcal G} &= dL+q_d+q_L+1+(d-1)(L-1),\\
 n_{\mathrm B} &= dL+q_d+2\bigl[q_L+1+(d-1)(L-1)\bigr].
\end{align*}

\begin{table}[!htbp]
\centering
\caption{Qubit counts per call to \(U_{\mathcal G}\) or \(U_{\mathrm B}\) for \(L\ge2\).
The workspace counts refer to the schedule in Figure~\ref{fig:routed}.}
\label{tab:2}
\small
\setlength{\tabcolsep}{5pt}
\renewcommand{\arraystretch}{1.20}
\begin{tabularx}{\textwidth}{@{}lcc>{\raggedright\arraybackslash}X@{}}
\toprule
Register & \(U_{\mathcal G}\) & \(U_{\mathrm B}\) & Purpose\\
\midrule
\multicolumn{4}{@{}l}{\textbf{Persistent registers}}\\
Fine-grid data \(X\) & \(dL\) & \(dL\) & Stores the spatial coordinates.\\
Direction register \(\mathsf K\) & \(q_d\) & \(q_d\) & Selects the derivative direction.\\
Level register \(\mathsf C\) & \(q_L\) & \(2q_L\) & Holds the label or part of the flags.\\
Difference ancilla \(a_{\mathsf D}\) & \(1\) & \(2\) & Selects the two LCU terms.\\
Offset registers \(a_{\mathsf T}\) & \((d-1)(L-1)\) & \(2(d-1)(L-1)\) & Store the interpolation offsets.\\
\addlinespace[2pt]
Subtotal & \(n_{\mathcal G}\) & \(n_{\mathrm B}\) & Logical circuit width.\\
\midrule
\multicolumn{4}{@{}l}{\textbf{Reusable workspace}}\\
Decoder ancillas \(a_f\) & \(r_L\) & \(r_L\) & Complete the \(L-1\) flag qubits.\\
Borrow/carry register & \(w_{d,L}\) & \(w_{d,L}\) & Stores borrows or a carry.\\
Direction test & \(u_d\) & \(u_d\) & Shares space with level selection.\\
\addlinespace[2pt]
Peak workspace & \(W_{d,L}\) & \(W_{d,L}\) & Clean auxiliary qubits.\\
\midrule
\textbf{Total} & \(n_{\mathcal G}+W_{d,L}\) & \(n_{\mathrm B}+W_{d,L}\) & Compiled circuit width.\\
\bottomrule
\end{tabularx}
\end{table}

The $L-1$ flags occupy the $q_L$ level qubits and $r_L=L-1-q_L$
clean qubits. This is the minimum additional storage for simultaneous
flags (Appendix~\ref{app:decoder}). The two level oracles share $a_f$
because each restores its label and clears $a_f$.

The flags remain in use during arithmetic. The decrement in
Figure~\ref{fig:decrement} releases its $L-2$ borrow qubits before
interpolation, which needs one carry qubit for $d\ge2$. Hence
$w_{d,L}=\max\{L-2,[d\ge2]\}$. The direction test needs
$u_d=[d\ge3]+[d\ge5]$ qubits, one for $a_{\mathrm{sel}}$ if $d\ge3$
and one for the multi-controlled NOT if $q_d\ge3$
(Theorem~\ref{thm:5.1}). For $d=2$ the direction bit controls the swaps
directly.

Since routing and level selection occur at different times, the
peak workspace is $W_{d,L}=\max\{r_L+w_{d,L},u_d\}$. Both circuits
therefore use $O(dL)$ qubits. For $d=2$ and $L=8$, $U_{\mathcal G}$
and $U_{\mathrm B}$ require $38$ and $49$ qubits, respectively,
including $10$ clean qubits each.

\begingroup
\newtheorem*{ancillareuse}{Remark}
\begin{ancillareuse}[Ancilla reuse]
The oracles in Figure~\ref{fig:routed}(b) can share
$a=(a_{\mathsf D},a_{\mathsf T})$ of size $n_a=1+(d-1)(L-1)$.
Between them, flip a flag qubit initialized to $|0\rangle$ if $a\ne0$.
Projecting the flag onto $|0\rangle$ at the output inserts $|0^{n_a}\rangle\langle0^{n_a}|_a$
between the factors, preserving the normalization $4dL$.
This saves $n_a-1=(d-1)(L-1)$ qubits. An $X$ on the flag followed
by a NOT with $n_a$ negative controls reuses the released workspace
and adds $\chi_2(n_a)$ CNOTs and $\chi_1(n_a)+2n_a+1$ one-qubit gates
per call to $U_{\mathrm B}$ (Theorem~\ref{thm:5.1}).
\end{ancillareuse}
\endgroup
\FloatBarrier
\subsection{Elementary gate complexity}
\label{sec:5.2}

We now count the elementary gates for $d\geq1$ and $L\geq2$.
As shown in Figure~\ref{fig:routed}(b), one application of
$U_{\mathrm B}$ consists of $B_d$, $B_d^\dagger$, two routing
networks and one application each of $U_{\mathrm{lev}}$ and its adjoint.

\subsubsection{Elementary gate decompositions}
\label{sec:5.2.1}

We use the elementary gate set
\begin{equation*}
  \{\mathrm{CNOT},H,X,T,T^\dagger,R_y(\theta)\}.
\end{equation*}
Here \(H\) is the Hadamard gate, \(X\) is the Pauli bit flip,
\(T=\operatorname{diag}(1,e^{i\pi/4})\), and
\(R_y(\theta)=e^{-i\theta Y/2}\), where \(Y\) is the Pauli \(Y\)
operator and \(\theta\) is a real angle. For a circuit $U$, we denote
the numbers of one-qubit gates and CNOTs by $\nu_1(U)$ and
$\nu_2(U)$, respectively. We use the same index $i\in\{1,2\}$ for
each component of the circuit.

We allow CNOTs between any two qubits and assume that each
decomposition restores its clean auxiliary qubits to zero. We count
the gates as drawn, with the simplifications for state preparation
described below. Each rotation counts as one gate, excluding its
synthesis over a finite Clifford+\(T\) gate set.

\Needspace{14\baselineskip}
\begin{theorem}[Elementary decompositions]
\label{thm:5.1}
An exact Toffoli gate can be implemented with six CNOTs and nine
one-qubit gates. For $n\ge2$, an $n$-controlled NOT gate can be
implemented with at most one clean scratch qubit and gate counts
\begin{equation}
  \chi_2(n)=12n-18,\qquad
  \chi_1(n)=18n-27+2\max\{n-3,0\}.
  \label{eq:21}
\end{equation}
For $n=1$, $\chi_2(1)=1$ and $\chi_1(1)=0$. Let $a_n=0$ for $n\le2$
and $a_n=1$ for $n\ge3$. The following gate counts are achievable.
\begin{center}
\begin{tabular}{@{}lccc@{}}
\toprule
Gate & CNOTs & One-qubit gates & Clean scratch\\
\midrule
$C^nX$, $n\ge1$ & $\chi_2(n)$ & $\chi_1(n)$ & $a_n$\\
$C^nH$, $n\ge1$ & $\chi_2(n)$ & $\chi_1(n)+2$ & $a_n$\\
$C^nZ$, $n\ge1$ & $\chi_2(n)$ & $\chi_1(n)+2$ & $a_n$\\
$CR_y(\theta)$ & 2 & 2 & 0\\
$C^nR_y(\theta)$, $n\ge2$ & $\chi_2(n)-2$ & $\chi_1(n)-5$ & $a_n$\\
\bottomrule
\end{tabular}
\end{center}
\end{theorem}

\begin{proof}
The exact Toffoli decomposition in~\cite{r25} uses six CNOTs
and nine one-qubit gates. For $n\ge3$, the construction of Khattar
and Gidney~\cite{khattar} implements $C^nX$ using one
clean scratch qubit, $2n-3$ Toffoli gates and $2(n-3)$ Pauli-$X$ gates.
Substituting the elementary Toffoli decomposition gives~\eqref{eq:21}.

The identities
\[
  H=R_y(-\pi/4)X R_y(\pi/4),\qquad Z=HXH
\]
give the counts for $C^nH$ and $C^nZ$. By the uniformly controlled
rotation decomposition in~\cite{mottonen}, $CR_y(\theta)$ and
$C^2R_y(\theta)$ require two and four gates of each type, respectively.
For $n\ge2$, replacing the central Toffoli in the decomposition of
$C^nX$ by $C^2R_y(\theta)$ gives the last row of the table.
\end{proof}

For a negative control, we count an \(X\) gate on the control qubit
before and after the operation.

\subsubsection{Uniform state preparation}
\label{sec:5.2.2}

For an integer \(s\geq1\), let
\[
  B_s|0^{q_s}\rangle
  =\frac{1}{\sqrt s}\sum_{j=0}^{s-1}|j\rangle,
  \qquad
  q_s=\lceil\log_2s\rceil,
  \qquad
  \beta_i(s)=\nu_i(B_s).
\]
We use the ancilla-free construction of Shukla and Vedula~\cite{r26}.
For \(s=2^m\), including \(m=0\), one Hadamard per qubit suffices. Thus
\begin{equation*}
  \beta_2(s)=0,\qquad \beta_1(s)=m.
\end{equation*}
Otherwise, let
\[
  b_s=\lfloor\log_2s\rfloor,\qquad
  v_s=\max\{v\in\mathbb Z_{\geq0}:2^v\mid s\},
  \qquad
  w_s=\operatorname{popcount}(s),
\]
where \(v_s\) counts trailing zero bits and \(w_s\)
counts nonzero binary digits.
The construction in~\cite{r26} uses
\[
\begin{array}{@{}ll@{}}
 w_s-1 & \text{Pauli-\(X\) gates,}\\
 v_s & \text{Hadamard gates,}\\
 1 & \text{uncontrolled \(R_y\) rotation,}\\
 b_s-v_s & \text{negative-controlled Hadamard gates,}\\
 w_s-2 & \text{negative-controlled \(R_y\) rotations.}
\end{array}
\]
For $r$ successive Hadamard gates controlled on $c=0$, the circuit
\[
  (X_c CH_{t_r}X_c)\cdots(X_c CH_{t_2}X_c)(X_c CH_{t_1}X_c)
\]
reduces to
\[
  X_c(CH_{t_r}\cdots CH_{t_2}CH_{t_1})X_c.
\]
Thus each of the $w_s-1$ groups of Hadamard gates and each
negative-controlled rotation requires one pair of $X$ gates. We obtain
\begin{align*}
  \beta_2(s)&=b_s-v_s+2w_s-4,\\
  \beta_1(s)&=2b_s-v_s+7w_s-10.
\end{align*}
The same counts hold for \(B_s^\dagger\).

\subsubsection{\texorpdfstring{\rev{Cost of the shared arithmetic}}{Cost of the shared arithmetic}}
\label{sec:5.2.3}

\begingroup\color{revised}
Write $\boldsymbol\nu(U)=(\nu_2(U),\nu_1(U))$ in the order
(CNOTs, one-qubit gates). Let $\boldsymbol h=(1,2)$ and
$\boldsymbol\tau=(6,9)$ be the costs of a controlled Hadamard
and an exact Toffoli, respectively.

\medskip\noindent\textbf{Transverse interpolation.}
Each pair of $\mathrm{MAJ}$ and $\mathrm{UMA}$ gates in
Figure~\ref{fig:refinement}(b) uses two Toffolis and four CNOTs.
Including the CNOT on the most significant bit, we obtain
\[
 \boldsymbol\nu(\mathrm{SUB})
 =2(L-1)\boldsymbol\tau+(4L-3,0)=(16L-15,18L-18).
\]
In Figure~\ref{fig:level}(c), interpolation requires one subtraction
and three layers of $L-1$ controlled Hadamards. Edge copying requires
only one such layer. The respective gate counts $\boldsymbol j$ and
$\boldsymbol e$ are
\[
 \boldsymbol j=(19L-18,24L-24),\qquad
 \boldsymbol e=(L-1)\boldsymbol h .
\]
Thus $43L-42$ elementary gates per transverse coordinate suffice
for a superposition of all starting levels.

\medskip\noindent\textbf{Difference.}
In Figure~\ref{fig:decrement}, $a_{\mathsf D}$ supplies the initial
borrow. We need $2(L-2)$ Toffolis to compute and uncompute the
$L-2$ stored borrows and one more to update the most significant bit.
Including the $L-1$ CNOTs on the remaining bits, we obtain
\[
 \boldsymbol\nu(\mathrm C\mathsf\Xi_L)
 =(2L-3)\boldsymbol\tau+(L-1,0)
 =(13L-19,18L-27).
\]
The suffix correction uses $L-1$ Toffolis. In the gate set of
Section~\ref{sec:5.2.1}, we implement the sign as
$XZX=R_y(\pi/2)X R_y(-\pi/2)$. Including the two Hadamards on
$a_{\mathsf D}$, the total gate count for the difference circuit is
\[
 \boldsymbol\Delta=(13L-19,18L-27)+(L-1)\boldsymbol\tau+(0,5)
                  =(19L-25,27L-31).
\]
\par\endgroup

\subsubsection{Level selection and direction routing}
\label{sec:5.2.4}

For an \(r\)-bit nonnegative integer \(v\), define
\begin{equation*}
  z_r(v)=r-\operatorname{popcount}(v),
  \qquad 0\leq v<2^r.
\end{equation*}
Thus \(z_r(v)\) counts zero bits in the fixed-width
representation, with \(z_0(0)=0\).

\begingroup\color{revised}
Let $\omega_L=\operatorname{popcount}(L-1)$. As shown in
Appendix~\ref{app:decoder}, the forward decoder uses $r_L$ Toffoli
gates, $2r_L+q_L-\omega_L$ CNOTs and $\omega_L$ Pauli-$X$ gates.
Using $\boldsymbol\tau=(6,9)$, we obtain
\[
 \boldsymbol f=\boldsymbol\nu(\mathcal F)
   =(8r_L+q_L-\omega_L,\;9r_L+\omega_L).
\]
Let $\boldsymbol\beta(s)=(\beta_2(s),\beta_1(s))$. To implement
$U_{\mathrm{lev}}$, we apply $\mathcal F$ and its inverse, one
difference, one edge copy, $d-1$ transverse interpolations and
$B_L^\dagger$. Therefore
\[
 \boldsymbol\nu(U_{\mathrm{lev}})=
 2\boldsymbol f+\boldsymbol\Delta+\boldsymbol e+
 (d-1)\boldsymbol j+\boldsymbol\beta(L).
\]
Substituting the above counts, we obtain
\begin{align}
 \nu_2(U_{\mathrm{lev}})
  &=\beta_2(L)+2\nu_2(\mathcal F)+(19d+1)L-18d-8,\label{eq:22}\\
 \nu_1(U_{\mathrm{lev}})
  &=\beta_1(L)+2\nu_1(\mathcal F)+(24d+5)L-24d-9.\label{eq:23}
\end{align}
\par\endgroup

It remains to count the routing network $\mathcal R$ of
Figure~\ref{fig:transfer}. Write $r_i(d,L)=\nu_i(\mathcal R)$.
The identity branch $k=1$ requires no gates. Each controlled SWAP
uses a Toffoli between two CNOTs, for a total of eight CNOTs and
nine one-qubit gates.

For \(d\geq3\), each branch \(k=2,\ldots,d\)
computes \(a_{\mathrm{sel}}=[\mathsf K=k-1]\), performs \(L\)
controlled SWAPs between corresponding qubits of
\(X_1\) and \(X_k\), and uncomputes the flag.
The resulting costs are
\begin{align*}
  r_2(d,L)
  &=(d-1)\bigl[8L+2\chi_2(q_d)\bigr],\\
  r_1(d,L)
  &=(d-1)\bigl[9L+2\chi_1(q_d)\bigr]
    +2\sum_{\kappa=1}^{d-1}z_{q_d}(\kappa).
\end{align*}
The last sum accounts for the negative controls. We omit label zero
since it requires no exchange.

For \(d=2\), the single qubit of \(\mathsf K\) directly
controls all \(L\) exchanges, giving
\begin{equation*}
  r_2(2,L)=8L,\qquad r_1(2,L)=9L.
\end{equation*}
For \(d=1\), define
\[
  r_2(1,L)=r_1(1,L)=0.
\]

\subsubsection{Total gate count for the BPX block-encoding}
\label{sec:5.2.5}

For \(d\ge3\), interpolation is the most expensive part of
\(U_{\mathrm{lev}}\). In this range, either interpolation or direction
routing dominates the full circuits, depending on \(d\) and \(L\)
(Table~\ref{tab:gate-count}).

\begin{table}[!htbp]
\centering
\caption{Elementary gate counts per call to \(U_{\mathcal G}\) and \(U_{\mathrm B}\) in Figure~\ref{fig:routed}.}
\label{tab:gate-count}
\small
\setlength{\tabcolsep}{2.5pt}
\renewcommand{\arraystretch}{1.17}
\begin{tabularx}{\textwidth}{@{}l*{4}{>{\centering\arraybackslash}X}@{}}
\toprule
\multirow{2}{*}{Circuit component}
 & \multicolumn{2}{c}{\(U_{\mathcal G}\)}
 & \multicolumn{2}{c}{\(U_{\mathrm B}\)}\\
\cmidrule(lr){2-3}\cmidrule(lr){4-5}
 & CNOTs & One-qubit gates & CNOTs & One-qubit gates\\
\midrule
Direction preparation
 & \(\beta_2(d)\) & \(\beta_1(d)\) & \(2\beta_2(d)\) & \(2\beta_1(d)\)\\
Direction routing
 & \(2r_2(d,L)\) & \(2r_1(d,L)\) & \(2r_2(d,L)\) & \(2r_1(d,L)\)\\
\midrule
\multicolumn{5}{@{}l}{\textbf{Level circuit}}\\
\quad Level decoder
 & \(2\nu_2(\mathcal F)\) & \(2\nu_1(\mathcal F)\)
 & \(4\nu_2(\mathcal F)\) & \(4\nu_1(\mathcal F)\)\\
\quad Difference
 & \(19L-25\) & \(27L-31\)
 & \(38L-50\) & \(54L-62\)\\
\quad Edge copy
 & \(L-1\) & \(2(L-1)\)
 & \(2(L-1)\) & \(4(L-1)\)\\
\quad Interpolation
 & \((d-1)(19L-18)\) & \((d-1)(24L-24)\)
 & \(2(d-1)(19L-18)\) & \(2(d-1)(24L-24)\)\\
\quad Level mixing \(B_L^{(\dagger)}\)
 & \(\beta_2(L)\) & \(\beta_1(L)\)
 & \(2\beta_2(L)\) & \(2\beta_1(L)\)\\
\cmidrule(l){1-5}
Level subtotal
 & \(\nu_2(U_{\mathrm{lev}})\) & \(\nu_1(U_{\mathrm{lev}})\)
 & \(2\nu_2(U_{\mathrm{lev}})\) & \(2\nu_1(U_{\mathrm{lev}})\)\\
\midrule
\textbf{Total}
 & \(\nu_2(U_{\mathcal G})\) & \(\nu_1(U_{\mathcal G})\)
 & \(\nu_2(U_{\mathrm B})\) & \(\nu_1(U_{\mathrm B})\)\\
\bottomrule
\end{tabularx}
\par\smallskip
\begin{minipage}{\linewidth}
\footnotesize
Each level oracle uses \(\mathcal F\) and \(\mathcal F^\dagger\), each costing
\((8r_L+q_L-\omega_L,9r_L+\omega_L)\).
Level mixing uses \(B_L^\dagger\) in \(U_{\mathcal G}\) and both
\(B_L^\dagger\) and \(B_L\) in \(U_{\mathrm B}\).
\end{minipage}
\end{table}
\FloatBarrier

\begingroup
\setlength{\abovedisplayskip}{7pt}
\setlength{\belowdisplayskip}{7pt}
\begin{theorem}[Elementary gate complexity]\label{thm:5.2}
Let \(d\ge1\) and \(L\ge2\). For \(i=1,2\), the circuits in
Figure~\ref{fig:routed} satisfy
\begin{equation}
\begin{aligned}
 \nu_i(U_{\mathcal G})
 &=\beta_i(d)+\nu_i(U_{\mathrm{lev}})+2r_i(d,L),\\
 \nu_i(U_{\mathrm B})
 &=2\nu_i(U_{\mathcal G})-2r_i(d,L).
\end{aligned}
\label{eq:24}
\end{equation}
Here \(\nu_i(U_{\mathrm{lev}})\) is given by~\eqref{eq:22}--\eqref{eq:23}.
Each circuit requires \(O(d(L+\log d))\) elementary gates per call,
or \(\Theta_d(L)\) for fixed \(d\).
\end{theorem}
\begin{proof}
The first identity follows from Table~\ref{tab:gate-count} and the second
from the cancellation \(\mathcal R\mathcal R^\dagger=I\) in
Figure~\ref{fig:routed}(b). The bounds follow from \(\nu_i(\mathcal F)=O(L)\),
\(\beta_i(s)=O(\log s)\), \(r_i(d,L)=O(d(L+\log d))\) and the
\(\Theta(L)\) cost of the difference circuit.
\end{proof}
\endgroup

\FloatBarrier
\begingroup
\setlength{\abovedisplayskip}{6pt plus 2pt minus 2pt}
\setlength{\belowdisplayskip}{6pt plus 2pt minus 2pt}
\subsection{Complexity of the BPX--QSVT solver}
\label{sec:5.3}

We first regard the dimension $d$, the number of levels $L$ and the
accuracy $\epsilon$ as independent parameters. In
Section~\ref{sec:5.3.3}, we choose $L$ according to the discretization error.

\subsubsection{Quantum input and output}
\label{sec:5.3.1}

We represent both the input and output in the multilevel basis.
For a nonzero vector $\bm z$ with level components $\bm z_\ell$, let
\[
 |z\rangle=\frac{1}{\|\bm z\|_2}
 \sum_{\ell=1}^L\sum_{\bm j\in\mathcal I_\ell}
  (\bm z_\ell)_{\bm j}\,|\ell-1\rangle_{\mathsf C}
               \otimes V_{\ell,L}^{\otimes d}|\bm j\rangle_X .
\]
For $\bm b\ne 0$, we assume access to a unitary that prepares
$|b_{\mathrm B}\rangle$ and to its adjoint, where
$\bm b_{\mathrm B}=\mathcal S^{\mathsf T}\bm b$.
By~\eqref{eq:setup-preconditioned-system},
$\bm b_{\mathrm B}\in\operatorname{Ran}(\mathcal A_{\mathrm B})$.
We seek the state corresponding to the minimum-norm solution
$\bm y=\mathcal A_{\mathrm B}^+\bm b_{\mathrm B}$,
\[
 |y\rangle
 =\frac{\mathcal A_{\mathrm B}^{+}|b_{\mathrm B}\rangle}
        {\|\mathcal A_{\mathrm B}^{+}|b_{\mathrm B}\rangle\|_2}.
\]
In Figure~\ref{fig:routed}(b), $\mathsf C_R$ and $\mathsf C_L$
store the input and output levels, respectively. To recover the
fine-grid solution state $|u_h\rangle$, we further apply $\mathcal S$.

\subsubsection{\texorpdfstring{\chg{Gram-based QSVT inversion}}{Gram-based QSVT inversion}}
\label{sec:5.3.2}

To estimate the degree of the inverse polynomial, we need a lower
bound on the smallest positive eigenvalue of
$\mathcal A_{\mathrm B}/\alpha_{\mathrm B}$. We first compare the
normalization $\alpha_{\mathrm B}=4dL$ with the norm of the Gram matrix.

\begin{lemma}[Lower bound for the spectral norm]
\label{thm:5.3}
For $d,L\geq 1$, the matrix in~\eqref{eq:setup-preconditioned-system}
satisfies
\begin{align}
 \|\mathcal A_{\mathrm B}\|_2
 &\geq 4d\cos^2\!\left(\frac{\pi}{2^{L+1}}\right)\geq 2d,
 \label{eq:25}\\
 \frac{\alpha_{\mathrm B}}{\|\mathcal A_{\mathrm B}\|_2}
 &\leq\frac{L}{\cos^2(\pi/2^{L+1})}\leq 2L.
 \label{eq:26}
\end{align}
\end{lemma}

\begin{proof}
Since $\mathcal S_L=h^{(2-d)/2}I$, the finest-level principal block is
\[
 \mathcal S_L^{\mathsf T}\mathcal A\mathcal S_L
 =h^{2-d}\mathcal A
 =\sum_{k=1}^d I_n^{\otimes(k-1)}\otimes T_n\otimes I_n^{\otimes(d-k)},
 \qquad n=n_L-1,
\]
where $T_n=\operatorname{tridiag}(-1,2,-1)$. The largest eigenvalue
of this Kronecker sum is $d\lambda_{\max}(T_n)=4d\cos^2(\pi/2^{L+1})$.
By restricting the Rayleigh quotient of $\mathcal A_{\mathrm B}$
to the finest level, we obtain~\eqref{eq:25}. Dividing $4dL$ by
this lower bound gives~\eqref{eq:26}. Padding with zeros leaves
the nonzero eigenvalues unchanged.
\end{proof}

For the smallest positive eigenvalue of the normalized matrix, we obtain
\[
 \frac{\alpha_{\mathrm B}}{\lambda_{\min}^+(\mathcal A_{\mathrm B})}
 =\frac{\alpha_{\mathrm B}}{\|\mathcal A_{\mathrm B}\|_2}
   \,\kappa_+(\mathcal A_{\mathrm B})
 \leq 2L\,\kappa_+(\mathcal A_{\mathrm B})=O(dL)
\]
by Theorem~\ref{thm:fd-bpx-dimension-explicit}
(see also~\cite{r28,r27} for related spectral estimates).
Since $\|\mathcal A_{\mathrm B}\|_2\leq C_*d$,
the relative normalization is at least $4L/C_*$. Hence it grows
linearly with $L$ even for fixed $d$.

\begin{theorem}[\chg{Gram-based inversion}]
\label{thm:5.4}
Let $d\geq1$, $L\geq2$ and $0<\epsilon\leq1/2$. Under the input
model of Section~\ref{sec:5.3.1}, QSVT applied to the block-encoding in
Figure~\ref{fig:routed}(b) prepares a state $|\widetilde y\rangle$ satisfying
$\|\,|\widetilde y\rangle-|y\rangle\,\|_2\leq\epsilon$ up to a global
phase, with constant success probability. Including amplitude
amplification, the algorithm uses $O(d)$ calls to the preparation
oracle for $|b_{\mathrm B}\rangle$ or its adjoint and
\begin{equation}
 Q_{\mathrm B}=O\!\left(d^2L\log\frac d\epsilon\right)
 \label{eq:27}
\end{equation}
calls in total to $U_{\mathrm B}$ and $U_{\mathrm B}^{\dagger}$.
In the gate model of Section~\ref{sec:5.2}, the elementary gate count is
\begin{equation}
 \color{revised}
 G_{\mathrm{inv}}(d,L,\epsilon)=
 O\!\left(d^3L(L+\log d)\log\frac d\epsilon\right).
 \label{eq:28}
\end{equation}
The algorithm uses $O(dL)$ qubits. These gate and qubit counts exclude
the internal cost of the right-hand-side preparation oracle.
\end{theorem}

\begin{proof}
Let $M=\mathcal A_{\mathrm B}/(4dL)$ and $\delta_{\mathrm B}=c_*/(4dL)$.
By Theorems~\ref{thm:fd-bpx-dimension-explicit} and~\ref{thm:4.2}, the
positive eigenvalues of $M$ lie in $[\delta_{\mathrm B},1]$. The scaled
inverse in Corollary~\ref{thm:2.4} gives the ideal success vector
\[
 \bm v=\frac{\delta_{\mathrm B}}2 M^+|b_{\mathrm B}\rangle
      =\frac{c_*}2\mathcal A_{\mathrm B}^+|b_{\mathrm B}\rangle,\qquad
 |y\rangle=\frac{\bm v}{\|\bm v\|_2}.
\]
Since $|b_{\mathrm B}\rangle\in\operatorname{Ran}(\mathcal A_{\mathrm B})$,
Theorem~\ref{thm:fd-bpx-dimension-explicit} yields
\begin{equation}
 \frac{c_*^2}{4C_*^2d^2}\leq p_{\mathrm{inv}}:=\|\bm v\|_2^2\leq\frac14 .
 \label{eq:29}
\end{equation}

To obtain the desired accuracy after normalization, we take
$\eta=c_*\epsilon/(4C_*d)$ in Corollary~\ref{thm:2.4}.
Then the approximate vector $\widetilde{\bm v}$ satisfies
$\|\widetilde{\bm v}-\bm v\|_2\leq\eta\leq(\epsilon/2)\|\bm v\|_2$.
Hence $\|\widetilde{\bm v}\|_2\geq\|\bm v\|_2/2=\Omega(1/d)$ and
\[
 \left\|\frac{\widetilde{\bm v}}{\|\widetilde{\bm v}\|_2}
         -\frac{\bm v}{\|\bm v\|_2}\right\|_2
 \leq\frac{2\|\widetilde{\bm v}-\bm v\|_2}{\|\bm v\|_2}\leq\epsilon .
\]

By Theorem~\ref{thm:2.3} and Corollary~\ref{thm:2.4}, one execution
prepares $|b_{\mathrm B}\rangle$ once and makes
\[
 m=O\!\left(\delta_{\mathrm B}^{-1}\log\frac1\eta\right)
  =O\!\left(dL\log\frac d\epsilon\right)
\]
calls to $U_{\mathrm B}$ or $U_{\mathrm B}^\dagger$.
To achieve a constant success probability, we use randomized amplitude
amplification~\cite{r16}, which requires $O(d)$ applications of the
circuit or its adjoint. Thus we need $O(d)$ preparation queries and
$Q_{\mathrm B}=O(dm)$ matrix queries, proving~\eqref{eq:27}.

By Theorem~\ref{thm:5.2}, each matrix query requires
$O(d(L+\log d))$ elementary gates. It remains to count the gates
for the QSVT phases. For either signal projector $\Pi$ in
Figure~\ref{fig:routed}(b), the tests for a valid level, nonzero
nodal indices and zero padding require $O(dL)$ elementary gates.
When $L$ is not a power of two, we test $c<L$ before applying
$\mathcal F$ and undo the test after $\mathcal F^\dagger$.
For powers of two every label is valid.
Let
\[
 C_\Pi X=(I-\Pi)\otimes I+\Pi\otimes X.
\]
Since $XR_y(\theta)X=R_y(-\theta)$, we have
\[
 C_\Pi X\bigl(I\otimes R_y(2\phi_j)\bigr)C_\Pi X
 =e^{i\phi_j(2\Pi-I)\otimes Y}.
\]
Thus the two eigenstates of $Y$ give QSVT phase sequences with
opposite signs. Preparing and projecting the phase qubit in
$|0\rangle$ gives their equal-weight average, as required for
real polynomial transformations~\cite{r10}. By Theorem~\ref{thm:5.1},
each $C_\Pi X$ requires $O(dL)$ gates. Hence each QSVT phase uses
$O(dL)$ gates, including uncomputation. From~\eqref{eq:3}, we obtain
\[
 G_{\rm inv}=O\!\left(Q_{\rm B}\,d(L+\log d)\right)
 =O\!\left(d^3L(L+\log d)\log\frac d\epsilon\right).
\]
This proves~\eqref{eq:28}. Since the same test qubits and phase
qubit can be used throughout the sequence, $O(dL)$ qubits suffice.
\end{proof}

\subsubsection{\texorpdfstring{\chg{Factor-based QSVT inversion}}{Factor-based QSVT inversion}}
\label{sec:factor}
\begingroup\color{changes}
We can reduce the polynomial degree by applying QSVT to the
preconditioned gradient and its adjoint. Deiml and Peterseim~\cite{r24} solve two
least-squares problems to evaluate a linear functional. We use their
factorization to prepare $|y\rangle$ as in Theorem~\ref{thm:5.4} by
combining the two transformations coherently. Let $\sigma_{\min}^+(\mathcal G)$
denote the smallest positive singular value of $\mathcal G$. Then
\[
 \mathcal A_{\mathrm B}^+=
 \mathcal G^+(\mathcal G^\dagger)^+,\qquad
 \frac{\sigma_{\min}^+(\mathcal G)}{\alpha_{\mathcal G}}
 =\sqrt{\frac{\lambda_{\min}^+(\mathcal A_{\mathrm B})}{4dL}}.
\]
For example, when $d=1,L=4$, the smallest positive eigenvalue of the
Gram matrix is $2$. After normalization, the reciprocal of the
smallest positive singular value is $\sqrt8$ for the factor
and $8$ for the Gram matrix.

\begin{theorem}[Two transformations of the gradient factor]\label{thm:factor}
Under the assumptions of Theorem~\ref{thm:5.4}, QSVT applied to the
block-encoding in Figure~\ref{fig:routed}(a) prepares $|y\rangle$ with Euclidean error
at most $\epsilon$ up to a global phase and with constant success
probability. Including amplification, we need $O(d)$ calls to the
oracle preparing $|b_{\mathrm B}\rangle$ or its adjoint and
\begin{align}
 Q_{\rm fac}
 &=O\!\left(d^{3/2}\sqrt L\log\frac d\epsilon\right)
       \quad\text{calls to $U_{\mathcal G}$ or $U_{\mathcal G}^\dagger$},
       \label{eq:fac-query}\\
 G_{\rm fac}
 &=O\!\left(d^{5/2}\sqrt L\,(L+\log d)
                 \log\frac d\epsilon\right)
       \quad\text{elementary gates}.\label{eq:fac-gates}
\end{align}
The circuit requires $O(dL)$ qubits. As before, we exclude the
cost of implementing the preparation oracle.
\end{theorem}

\begin{proof}
Write $H=\mathcal G/(2\sqrt{dL})=U\Sigma V^\dagger$ in compact
singular value form. Since $H^\dagger H=\mathcal A_{\mathrm B}/(4dL)$,
the entries on the diagonal of $\Sigma$ lie in $[\delta,1]$ for
$\delta=\sqrt{c_*}/(2\sqrt{dL})$. Corollary~\ref{thm:2.4} for
$\Sigma$ and Theorem~\ref{thm:2.3} for $H$ give a block
$P=Up(\Sigma)V^\dagger$ satisfying
\[
 \|P-F\|_2\le\eta,\qquad
 F=\frac{\delta}{2}U\Sigma^{-1}V^\dagger
   =\frac{\sqrt{c_*}}{2}(\mathcal G^\dagger)^+,\qquad
 F^\dagger F=\frac{c_*}{4}\mathcal A_{\mathrm B}^+ .
\]

For the QSVT unitary $W_p$, we have $P=E_E^\dagger W_p E_N$,
where $E_N$ and $E_E$ embed the node and edge spaces with the phase
qubit in $|0\rangle$. Before applying $W_p^\dagger$, we use
$\Pi_E=E_E E_E^\dagger$ to flip a flag retained until the final projection.
\begin{center}
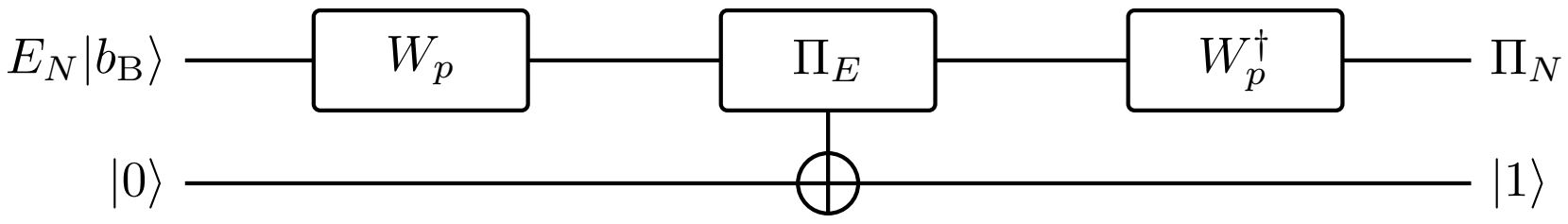

\begin{minipage}{\linewidth}
\centering
\setlength{\abovecaptionskip}{4pt}
\begin{tikzpicture}[x=1cm,y=.86cm,thick,draw=changes,text=changes,
 g/.style={draw=changes,rounded corners=1.3pt,fill=white,minimum height=7mm,minimum width=15mm}]
\draw (0,0) node[left] {$E_N|b_{\mathrm B}\rangle$} -- (9,0) node[right] {$\Pi_N$};
\draw (0,-1) node[left] {$|0\rangle$}--(9,-1) node[right] {$|1\rangle$};
\node[g] at (1.65,0) {$W_p$};
\node[g] at (7.35,0) {$W_p^\dagger$};
\draw (4.5,0)--(4.5,-1);
\node[g] at (4.5,0) {$\Pi_E$};
\draw[fill=white] (4.5,-1)circle(6pt);
\draw (4.5,-1)++(-6pt,0)--++(12pt,0) (4.5,-1)++(0,-6pt)--++(0,12pt);
\end{tikzpicture}
\captionof{figure}{Factor-based QSVT circuit with signal block
$P^\dagger P\approx (c_*/4)\mathcal A_{\mathrm B}^{+}$.}
\label{fig:factor-qsvt}
\end{minipage}
\end{center}
\noindent In Figure~\ref{fig:factor-qsvt}, projecting onto flag value $1$
and the node space $\Pi_N=E_NE_N^\dagger$ gives
\[
 E_N^\dagger W_p^\dagger\Pi_E W_p E_N=P^\dagger P.
\]
The ideal vector $\bm v=F^\dagger F|b_{\mathrm B}\rangle$ is half
that in Theorem~\ref{thm:5.4}. By~\eqref{eq:29}, the ideal joint
success probability satisfies
\begin{equation}
 \frac{c_*^2}{16C_*^2d^2}\le p_{\rm fac}:=\|\bm v\|_2^2
 =\frac{p_{\rm inv}}4\le\frac1{16}.\label{eq:fac-success}
\end{equation}

Choose $\eta=c_*\epsilon/(16C_*d)$. Since $\|P\|_2\le1$ and
$\|F\|_2\le1/2$,
\[
 \|P^\dagger P-F^\dagger F\|_2
 \le(\|P\|_2+\|F\|_2)\eta\le2\eta\le(\epsilon/2)\|\bm v\|_2 .
\]
As in the proof of Theorem~\ref{thm:5.4}, the error after normalization
is at most $\epsilon$ and the joint success amplitude is $\Omega(1/d)$.

Each execution prepares $|b_{\mathrm B}\rangle$ once. The two
transformations require $2r$ calls to $U_{\mathcal G}$ or
$U_{\mathcal G}^\dagger$, where Corollary~\ref{thm:2.4} gives
\[
 r=\deg p=O\!\left(\delta^{-1}\log\frac1\eta\right)
 =O\!\left(\sqrt{dL}\log\frac d\epsilon\right).
\]
With amplitude amplification, we use $O(d)$ preparation queries and
$Q_{\rm fac}=O(dr)$ factor queries, proving~\eqref{eq:fac-query}.
Each factor query costs $O(d(L+\log d))$ gates by Section~\ref{sec:5.2}.
As in Theorem~\ref{thm:5.4}, each projector phase rotation costs
$O(dL)$ gates, as does the intermediate projection. By~\eqref{eq:3},
\[
 G_{\rm fac}=O\!\left(Q_{\rm fac}\,d(L+\log d)\right)
 =O\!\left(d^{5/2}\sqrt L\,(L+\log d)\log\frac d\epsilon\right),
\]
proving~\eqref{eq:fac-gates}. Sharing the auxiliary registers, we
need $O(dL)$ qubits including the flag.
\end{proof}
\par\endgroup

\subsubsection{Discretization error and solution recovery}
\label{sec:5.3.3}

Fix $d$ and a sufficiently smooth nonzero solution of~\eqref{eq:poisson}
with $\|\bm u_{\mathrm{ex},h}\|_h$ bounded below independently
of $L$. The constants in $O_d(\cdot)$ may depend on $d$.
The second-order approximation $\bm u_h$ satisfies
\begin{equation}
    \|\bm u_h-\bm u_{\mathrm{ex},h}\|_h
    \le C_{\mathrm{disc}}h^2,
    \qquad
    \|\bm v\|_h:=h^{d/2}\|\bm v\|_2,
    \label{eq:30}
\end{equation}
where $\bm u_{\mathrm{ex},h}$ contains the exact solution values at the interior nodes.
Balancing the errors with $h=\Theta(\epsilon^{1/2})$ gives
\begin{equation}
    N=\Theta(\epsilon^{-d/2}),
    \qquad
    L=\Theta\!\left(\log\frac1\epsilon\right).
    \label{eq:31}
\end{equation}

\begin{corollary}[Fixed dimension]
\label{thm:5.5}
For fixed $d$ and $h=\Theta(\epsilon^{1/2})$, the algorithm of
Theorem~\ref{thm:5.4} prepares $|y\rangle$ to accuracy $\epsilon$
with constant success probability using $O_d(\log(1/\epsilon))$ qubits
and
\begin{equation}
 \color{revised}
 G_{\mathrm{inv}}=O_d\!\left(\log^3(1/\epsilon)\right)
 \label{eq:32}
\end{equation}
elementary gates, in addition to $O_d(1)$ right-hand-side oracle calls.
\chg{Under the same assumptions, the circuit in Theorem~\ref{thm:factor}
has the same asymptotic qubit and preparation costs and requires
\[
 G_{\rm fac}=O_d\!\left(L^{3/2}\log(1/\epsilon)\right)
            =O_d\!\left(\log^{5/2}(1/\epsilon)\right)
\]
elementary gates.}
\end{corollary}

\begin{proof}
Substituting $L=\Theta(\log(1/\epsilon))$ into~\eqref{eq:28}
gives~\eqref{eq:32}. The qubit bound follows from the $O(dL)$
width in Theorem~\ref{thm:5.4}. \chg{The same substitution in
\eqref{eq:fac-gates} gives the factor bound.}
\end{proof}

To recover the solution on the finest grid, we apply a block-encoding
of $\mathcal S$ to $|y\rangle$. Upon successful projection, we obtain
\[
 |u_h\rangle=\frac{1}{\|\bm u_h\|_2}
       \sum_{\bm i\in\mathcal I_L}(\bm u_h)_{\bm i}|\bm i\rangle_X,
 \qquad \bm u_h=\mathcal S\bm y .
\]
\chg{The bounds in Corollary~\ref{thm:5.5} extend to this state}
if preparation and recovery satisfy the same gate bounds, succeed
with constant probability and amplify errors by a mesh-independent
factor. By~\eqref{eq:30}, the Euclidean error relative to the normalized
samples of the exact solution is then $O(\epsilon)$. Estimating
observables or reading out the solution incurs an additional cost.

\begin{remark}[State preparation and solution recovery]
\label{thm:5.6}
Suppose that $f$ is fixed, smooth and nonzero and that $|b\rangle$
can be prepared efficiently. We use a block-encoding of $\mathcal S$
and its adjoint for the recovery of $|u_h\rangle$ and the preparation
of $|b_{\mathrm B}\rangle$, respectively. We show that the joint success
probability stays bounded away from zero under mesh refinement.

The prolongation circuits in Section~\ref{subsec:bpx-transfer} give
a normalization $h_\ell^{(2-d)/2}r_{\ell,L}^{d/2}=h^{-d/2}h_\ell$
for $\mathcal S_\ell$. Combining the levels with amplitudes
proportional to $h_\ell$ gives a normalization $\beta$ for
$\mathcal S$ satisfying
\[
  \beta^2=h^{-d}s_L,\qquad
  s_L=\sum_{\ell=1}^L h_\ell^2=\frac{1-4^{-L}}{3}.
\]

Since $\mathcal S$ has full row rank,
$\mathcal S\mathcal A_{\mathrm B}^+\mathcal S^{\mathsf T}
 =\mathcal A^{-1}$.
\chg{Take $\gamma=c_*/2$ for Gram inversion and $\gamma=c_*/4$
for factor inversion.} The ideal block for preparation,
inversion and recovery is therefore
$\gamma\mathcal A^{-1}/\beta^2$.
Using $\bm b=h^d\bm f_h$ and $\bm u_h=\mathcal A^{-1}\bm b$, we obtain
\[
  p_{\mathrm{succ}}
  =\frac{\gamma^2\|\mathcal A^{-1}\bm b\|_2^2}
         {\beta^4\|\bm b\|_2^2}
  =\left(\frac{\gamma}{s_L}
        \frac{\|\bm u_h\|_h}{\|\bm f_h\|_h}\right)^2.
\]
For fixed $d$, consistency and convergence yield
\[
  \frac{\|\bm u_h\|_h}{\|\bm f_h\|_h}
  \longrightarrow
  \frac{\|u\|_{L^2(\Omega)}}{\|f\|_{L^2(\Omega)}}>0.
\]
Thus $p_{\mathrm{succ}}=\Omega(1)$ under mesh refinement. The lower
bound may depend on the source and need not hold uniformly for
mesh-dependent right-hand sides.
Since $\|\mathcal S/\beta\|_2\leq1$, composing the approximate
inverse block with $\mathcal S/\beta$ and its adjoint changes the
joint success vector by at most \chg{$\eta$ for the Gram circuit
or $2\eta$ for the two-pass factor circuit}. The lower bound on
$p_{\mathrm{succ}}$ therefore also controls the error after normalization.
With one interpolation circuit per coordinate, each transfer uses
$O(dL)$ gates for interpolation and $O(L)$ for preparing the level
state with amplitudes $h_\ell/\sqrt{s_L}$. Together they cost
$O(dL)$ gates beyond the preparation of $|b\rangle$.
\end{remark}

\endgroup
\section{Comparison with other quantum linear solvers}
\label{sec:6}

\chg{We compare the two BPX--QSVT algorithms with direct QSVT, HHL,
two adiabatic algorithms and steady-state Schr\"odingerization.
Tables~\ref{tab:3} and~\ref{tab:amplified} give the query bounds
before and after amplitude amplification.}

\subsection{Oracle model and notation}
\label{sec:6.1}

Let $L\geq2$ and $\bm b\ne0$. For~\eqref{eq:setup-discrete-system},
we use a block-encoding $U_{\mathrm A}$ of $\mathcal A$ with normalization
$\alpha_{\mathrm A}$ and an oracle $U_b$ to prepare $|b\rangle$.
For~\eqref{eq:setup-preconditioned-system}, we use $U_{\mathrm B}$
in Figure~\ref{fig:routed}(b) \chg{or $U_{\mathcal G}$ in
Figure~\ref{fig:routed}(a)} and a separate oracle to prepare
$|b_{\mathrm B}\rangle$. The corresponding solution states are
\[
 |u_h\rangle=\frac{\mathcal A^{-1}|b\rangle}
                    {\|\mathcal A^{-1}|b\rangle\|_2},
 \qquad
 |y\rangle=\frac{\mathcal A_{\mathrm B}^{+}|b_{\mathrm B}\rangle}
                  {\|\mathcal A_{\mathrm B}^{+}|b_{\mathrm B}\rangle\|_2}.
\]
We require a Euclidean error of at most $\epsilon$ up to a global
phase, where $0<\epsilon\leq1/2$. For BPX we estimate the cost of
preparing the multilevel coefficient state. Section~\ref{sec:5.3.3}
discusses when the bound extends to the recovery of $|u_h\rangle$.

Write $\widehat{\mathcal A}=\mathcal A/\|\mathcal A\|_2$ and set
\[
 \kappa=\kappa(\mathcal A),\qquad
 \bar\alpha_{\mathrm A}=\frac{\alpha_{\mathrm A}}{\|\mathcal A\|_2},
 \qquad \rho=\bar\alpha_{\mathrm A}\kappa .
\]
Thus $1/\rho$ is the smallest eigenvalue of the encoded matrix
$\mathcal A/\alpha_{\mathrm A}$. For BPX the corresponding quantities are
\[
 \kappa_+(\mathcal A_{\mathrm B})=O(d),
 \qquad
 \bar\alpha_{\mathrm B}=\frac{\alpha_{\mathrm B}}{\|\mathcal A_{\mathrm B}\|_2}
 =\Theta(L)
\]
by $\alpha_{\mathrm B}=4dL$, Theorem~\ref{thm:fd-bpx-dimension-explicit} and Lemma~\ref{thm:5.3}.
We retain the dimension dependence for BPX and fix $d$ when studying
mesh refinement. Each use of an exact oracle, its adjoint or a
controlled version counts as one query.

\subsection{Query complexity per execution}
\label{sec:6.2}

Table~\ref{tab:3} gives the queries for one execution up to the
success test. For steady-state Schr\"odingerization, we set
$T=\kappa\log(4/\epsilon)$ and use
$\log(T/\epsilon)=\Theta(\log(\kappa/\epsilon))$ in both tables.
For adiabatic quantum computing (AQC), we include coarse preparation
and endpoint filtering.

\begin{table}[!htbp]
\centering
\caption{Queries per execution before amplitude amplification.
The counts include adjoints. BPX uses the preconditioned right-hand side.}
\label{tab:3}
\small\medskip
\renewcommand{\arraystretch}{1.36}
\setlength{\tabcolsep}{3pt}
\begin{tabular*}{\linewidth}{@{\extracolsep{\fill}}lcc@{}}
\toprule
Method & Matrix queries & Right-hand-side queries\\
\midrule
BPX, factor & $O(\sqrt{dL}\log(d/\epsilon))$ & $1$\\
BPX, Gram & $O(dL\log(d/\epsilon))$ & $1$\\
Direct QSVT~\cite{r10} & $O(\bar\alpha_{\mathrm A}\kappa\log(2\bar\alpha_{\mathrm A}\kappa/\epsilon))$ & $1$\\
HHL~\cite{r9} & $O(\bar\alpha_{\mathrm A}\kappa/\epsilon+\log^2(\kappa/\epsilon))$ & $1$\\
Schr\"odingerization~\cite{jin2026bpx} &
$O(\bar\alpha_{\mathrm A}\kappa\log(4/\epsilon)\log(\kappa/\epsilon))$ & $1$\\
\cmidrule(l){2-3}
Discrete AQC~\cite{r12} &
\multicolumn{2}{c@{}}{$O(\bar\alpha_{\mathrm A}\kappa\log(1/\epsilon))$\enspace per oracle}\\
\addlinespace[2pt]
Continuous AQC~\cite{r11,r13,r29} &
\multicolumn{2}{c@{}}{$O\!\left(\bar\alpha_{\mathrm A}\kappa
 \left[\frac{\log(2\bar\alpha_{\mathrm A}\kappa)}
 {\log\log(4\bar\alpha_{\mathrm A}\kappa)}
 +\log(1/\epsilon)\right]\right)$\enspace per oracle}\\
\bottomrule
\end{tabular*}
\par\smallskip
$\bar\alpha_{\mathrm A}=\alpha_{\mathrm A}/\|\mathcal A\|_2,\qquad
\kappa=\kappa(\mathcal A),\qquad T=\kappa\log(4/\epsilon).$
\end{table}

\chg{For BPX, we make $2r$ queries to the gradient or $m$ to the
Gram matrix, including adjoints, by Theorems~\ref{thm:factor}
and~\ref{thm:5.4}. Both algorithms prepare the input once.}

For direct QSVT, Corollary~\ref{thm:2.4} with
$\delta=1/\rho$ and $\eta=\epsilon/(4\kappa)$ gives
$m=O(\rho\log(\rho\kappa/\epsilon))=O(\rho\log(2\rho/\epsilon))$.
The choice of $\eta$ accounts for normalization of the output.

For HHL, we apply phase estimation~\cite{r9} to
$\widehat{\mathcal A}$ using a sine-weighted clock with
$m_{\rm ph}=O(\log(\kappa/\epsilon))$ qubits. The total evolution
time for phase estimation and its inverse is $O(\kappa/\epsilon)$.
We simulate each controlled evolution~\cite{r10} with state error
$O(\epsilon/(\kappa m_{\rm ph}))$. The two terms in Table~\ref{tab:3}
account for the evolution time and the accumulated cost of achieving
this accuracy. Neither the rotation nor the uncomputation requires
further calls to $U_b$.

Both AQC algorithms first prepare a state with constant overlap
with the solution. Discrete AQC requires $O(\rho)$ walk
steps~\cite{r12}. Simulating the continuous adiabatic evolution to
constant accuracy requires $O(\rho\log(2\rho)/\log\log(4\rho))$
queries in the block-encoding model~\cite{r11,r13,r29}. Endpoint
filtering then uses $O(\rho\log(1/\epsilon))$ queries in either
case. Each composite query involves $O(1)$ matrix calls and $O(1)$
RHS calls, since the projector $I-|b\rangle\langle b|$ uses $U_b$
and $U_b^\dagger$. We analyze Schr\"odingerization with a smooth
auxiliary profile in Section~\ref{sec:6.4}.

\FloatBarrier
\subsection{Success probability and total query complexity}
\label{sec:6.3}

Let $p$ denote the success probability of one execution.
Amplitude amplification~\cite{r16} achieves constant success probability
with $O(1/\sqrt p)$ applications of the circuit and its adjoint.
This factor multiplies both query counts in Table~\ref{tab:3}.
Independent trials require $O(1/p)$ executions.

For direct QSVT the ideal scaled inverse is
$\widehat{\mathcal A}^{-1}/(2\kappa)$. Hence
\[
 p_{\rm dir}
 =\frac{\|\widehat{\mathcal A}^{-1}|b\rangle\|_2^2}{4\kappa^2},
 \qquad \frac{1}{4\kappa^2}\leq p_{\rm dir}\leq\frac14 .
\]
With a sufficiently small constant, an operator error of order
$\epsilon/\kappa$ preserves the lower bound up to a constant factor
and gives a normalized state error of at most $\epsilon$.
The reciprocal rotation in HHL gives the same worst-case scaling~\cite{r9}.
\chg{For BPX, the lower bounds in~\eqref{eq:29} and
\eqref{eq:fac-success} are proportional to} $d^{-2}$ uniformly in
$L$. In both AQC algorithms, the constant initial overlap gives
a constant probability of successful filtering~\cite{r12,r13}.

\begin{table}[!htbp]
\centering
\caption{Worst-case queries for constant success probability.
Both totals include the amplification factor for single-execution
success probability $p$.}
\label{tab:amplified}
\small\medskip
\renewcommand{\arraystretch}{1.36}
\setlength{\tabcolsep}{1.5pt}
\begin{tabular*}{\linewidth}{@{\extracolsep{\fill}}lcccc@{}}
\toprule
Method & Lower bound on $p$ & Factor & Matrix queries & RHS queries\\
\midrule
\chg{BPX, factor} & \chg{$\Omega(d^{-2})$} & \chg{$O(d)$} &
$O(d^{3/2}\sqrt L\log(d/\epsilon))$ & $O(d)$\\
BPX, Gram & $\Omega(d^{-2})$ & $O(d)$ &
$O(d^2L\log(d/\epsilon))$ & $O(d)$\\
Direct QSVT & $\Omega(\kappa^{-2})$ & $O(\kappa)$ &
$O(\bar\alpha_{\mathrm A}\kappa^2\log(2\bar\alpha_{\mathrm A}\kappa/\epsilon))$ & $O(\kappa)$\\
HHL & $\Omega(\kappa^{-2})$ & $O(\kappa)$ &
$O(\bar\alpha_{\mathrm A}\kappa^2/\epsilon+\kappa\log^2(\kappa/\epsilon))$ & $O(\kappa)$\\
Schr\"odingerization & $\Omega((\kappa\log(4/\epsilon))^{-2})$ & $O(\kappa\log(4/\epsilon))$ &
$O(\bar\alpha_{\mathrm A}\kappa^2\log^2(4/\epsilon)\log(\kappa/\epsilon))$ & $O(\kappa\log(4/\epsilon))$\\
\cmidrule(l){4-5}
Discrete AQC & $\Omega(1)$ & $O(1)$ &
\multicolumn{2}{c@{}}{$O(\bar\alpha_{\mathrm A}\kappa\log(1/\epsilon))$\enspace per oracle}\\
\addlinespace[2pt]
Continuous AQC & $\Omega(1)$ & $O(1)$ &
\multicolumn{2}{c@{}}{$O\!\left(\bar\alpha_{\mathrm A}\kappa
 \left[\frac{\log(2\bar\alpha_{\mathrm A}\kappa)}
 {\log\log(4\bar\alpha_{\mathrm A}\kappa)}
 +\log(1/\epsilon)\right]\right)$\enspace per oracle}\\
\bottomrule
\end{tabular*}
\par\smallskip
$\bar\alpha_{\mathrm A}=\alpha_{\mathrm A}/\|\mathcal A\|_2,\qquad
\kappa=\kappa(\mathcal A),\qquad T=\kappa\log(4/\epsilon).$
\end{table}

\chg{For fixed $d$, the amplification factor is $O_d(1)$ for both
BPX algorithms. The query bounds differ by a factor of $\sqrt L$
since the smallest positive singular value of the normalized gradient
is the square root of the smallest positive eigenvalue of the
normalized Gram matrix.}

Schr\"odingerization requires one auxiliary state preparation per
execution and $O(T)$ calls to this oracle or its adjoint after
amplification.

\FloatBarrier
\subsection{Direct QSVT and steady-state Schr\"odingerization}
\label{sec:6.4}

For steady-state Schr\"odingerization of a symmetric positive
definite system, let
$H_1=(\mathcal A_f+\mathcal A_f^\dagger)/2$ be the Hermitian part
of the generator of the augmented system. Since
$\widehat{\mathcal A}\succeq0$, we have
\[
 H_1=\begin{bmatrix}
 -\widehat{\mathcal A}&\gamma I/(2T)\\
 \gamma I/(2T)&0
 \end{bmatrix}\preceq
 \begin{bmatrix}
 0&\gamma I/(2T)\\
 \gamma I/(2T)&0
 \end{bmatrix}.
\]
Hence the rightward propagation distance satisfies
$T\lambda_{\max}(H_1)\le\gamma/2$. Shifting the smooth cutoff
in~\cite{jinSmooth} to the left by $\gamma/2$ therefore allows
us to recover the solution for $p\ge 1/2$.

For fixed $\gamma$, the exponential profile contributes a constant
factor to the success probability. Since the solution component is
scaled by $\gamma/T$ and $\min_{\|\bm b\|_2=1}\|\bm u(T)\|_2=1-e^{-T}$,
the worst-case success probability is $\Theta(T^{-2})$. Hence we need
$O(T)$ applications of the solver and its adjoint for amplification.

Owing to the Gaussian decay of the Fourier coefficients, a cutoff
frequency $\mu_{\max}=O(\log(T/\epsilon))$ suffices to achieve
accuracy $O(\epsilon/T)$ before normalization~\cite{jin2026bpx,jinSmooth}.
The block-encoding of the resulting Hamiltonian has normalization
$\alpha_H=O(\bar\alpha_{\mathrm A}\,\mu_{\max})$ and requires
one call to $U_{\mathrm A}$ per query. With QSVT-based Hamiltonian
simulation~\cite{r10}, the query bounds before and after
amplification are
\[
 \begin{aligned}
 Q_{\rm Schr}^{(1)}
 &=O\!\left(\rho\log(4/\epsilon)\log(\kappa/\epsilon)\right),\\
 Q_{\rm Schr}^{\rm total}
 &=O\!\left(\kappa\rho\log^2(4/\epsilon)\log(\kappa/\epsilon)\right).
 \end{aligned}
\]
Compared with direct QSVT, Schr\"odingerization introduces one
additional logarithmic factor in $1/\epsilon$ per execution and two
after amplification, for fixed $\kappa$ and $\bar\alpha_{\mathrm A}=O(1)$.
Discretizing the auxiliary variable also requires
$O(\log(\mu_{\max}))$ additional qubits in the optimal
case~\cite{jin2026bpx}.

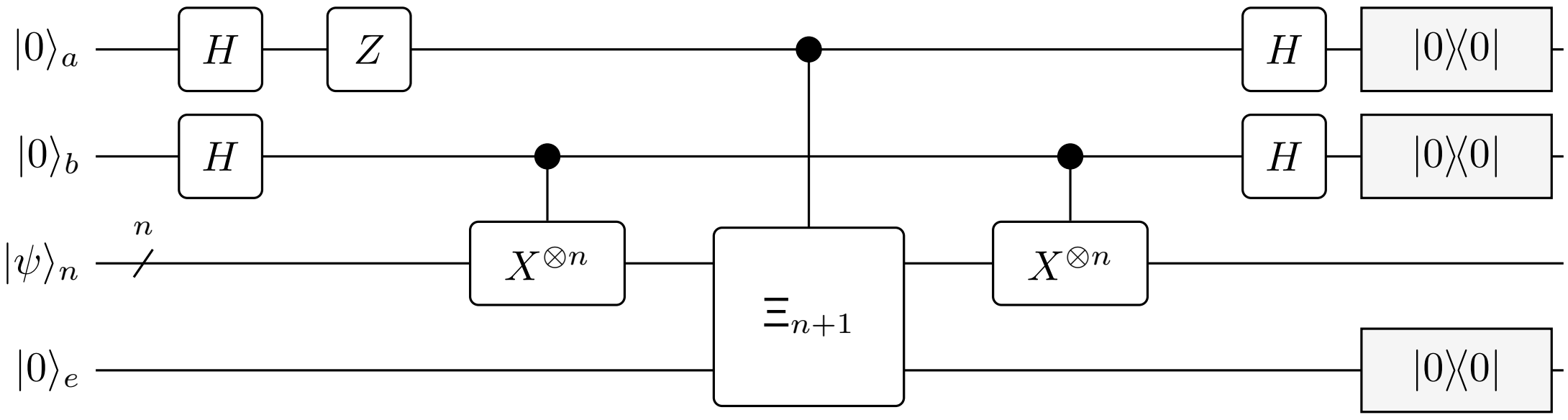
\begin{figure}[!htbp]
\centering
\resizebox{\linewidth}{!}{%
\begin{tikzpicture}[
  x=1cm,y=0.9cm,
  bpxwire/.style={line width=0.55pt},
  bpxgate/.style={
    draw=black,fill=white,
    rounded corners=2pt,line width=0.55pt,
    align=center,minimum width=7mm,
    minimum height=7mm,inner sep=2pt
  },
  bpxproj/.style={
    draw=black,fill=black!4,
    line width=0.55pt,align=center,
    minimum width=16mm,minimum height=7mm,
    inner sep=2pt
  },
  bpxdot/.style={
    circle,fill=black,
    minimum size=2.2mm,inner sep=0pt
  }
]

  \foreach \y in {0,1,2,3}
    \draw[bpxwire] (0,\y) -- (12.35,\y);

  \node[left] at (0,3) {$|0\rangle_a$};
  \node[left] at (0,2) {$|0\rangle_b$};
  \node[left] at (0,1) {$|\psi\rangle_n$};
  \node[left] at (0,0) {$|0\rangle_e$};

  \draw[bpxwire] (0.32,0.87) -- (0.48,1.13);
  \node[above,font=\scriptsize] at (0.40,1.13) {$n$};

  \node[bpxgate] at (1.05,3) {$H$};
  \node[bpxgate] at (1.05,2) {$H$};
  \node[bpxgate] at (2.30,3) {$Z$};

  \node[bpxgate,minimum width=13mm]
    (fin) at (3.80,1) {$X^{\otimes n}$};
  \draw[bpxwire] (3.80,2) -- (fin.north);
  \node[bpxdot] at (3.80,2) {};

  \node[bpxgate,minimum width=16mm,minimum height=15mm]
    (dec) at (6.00,0.5) {$\mathsf{\Xi}_{n+1}$};
  \draw[bpxwire] (6.00,3) -- (dec.north);
  \node[bpxdot] at (6.00,3) {};

  \node[bpxgate,minimum width=13mm]
    (fout) at (8.20,1) {$X^{\otimes n}$};
  \draw[bpxwire] (8.20,2) -- (fout.north);
  \node[bpxdot] at (8.20,2) {};

  \node[bpxgate] at (10.00,3) {$H$};
  \node[bpxgate] at (10.00,2) {$H$};

  \foreach \y in {0,2,3}
    \node[bpxproj] at (11.45,\y)
      {$|0\rangle\!\langle0|$};

\end{tikzpicture}%
}
\caption{Circuit $U_{\mathrm A}$ for the one-dimensional Dirichlet matrix
$K_M=\operatorname{tridiag}(-1,2,-1)$ with $M=2^n$.
The signal block is $K_M/4$. The controlled decrement $\mathsf\Xi_{n+1}$
uses the boundary flag $e$ as the most significant bit.
The final borrow records wrap-around. Grey boxes mark the output
signal projectors. The $n-1$ internal borrow qubits are omitted.}
\label{fig:direct}
\end{figure}

\medskip\noindent\textbf{Direct encoding.}\quad
For direct QSVT, we choose $M=2^n$ interior nodes
in each coordinate direction with mesh size $h_{\mathrm D}=(M+1)^{-1}$.
In one dimension each computational basis state indexed by
$j=0,\ldots,M-1$ represents an interior node. The truncated shift and the dimensionless Laplacian are
\[
    \mathsf J_M=\sum_{j=1}^{M-1}|j-1\rangle\langle j|,
    \qquad
    K_M=2I_M-\mathsf J_M-\mathsf J_M^\dagger
       =\operatorname{tridiag}(-1,2,-1).
\]
With the energy scaling of~\eqref{eq:setup-discrete-system}, the
one-dimensional matrix is $\mathcal A_{\mathrm D}=h_{\mathrm D}^{-1}K_M$.
The circuit in Figure~\ref{fig:direct} satisfies
\[
    \langle000|_{a,b,e} U_{\mathrm A}|000\rangle_{a,b,e}
    =\frac{K_M}{4}
    =\frac{\mathcal A_{\mathrm D}}{4h_{\mathrm D}^{-1}}.
\]
For the unscaled finite difference matrix $h_{\mathrm D}^{-2}K_M$,
the same circuit has normalization $4h_{\mathrm D}^{-2}$.

Let $\mathsf\Xi_{n+1}$ denote the modular decrement on $n+1$ qubits,
\[
 \mathsf\Xi_{n+1}|z\rangle=|(z-1)\bmod 2^{n+1}\rangle.
\]
We use the boundary flag $e$ as the most significant bit of the
extended data register, so that $|j\rangle|e\rangle$ represents
the integer $eM+j$. With $a$ as the control, the decrement acts as
\[
 |a\rangle|j\rangle|e\rangle
 \longmapsto |a\rangle|(j-a)\bmod M\rangle|e\oplus(a\land[j=0])\rangle .
\]
For $a=1$, the final borrow flips $e$ precisely when $j=0$. Thus
projecting $e$ onto zero removes the wrap-around term, giving
\[
 (I_M\otimes\langle0|_e)\,\mathsf\Xi_{n+1}\,(I_M\otimes|0\rangle_e)
 =\mathsf J_M .
\]
Since
\[
    X^{\otimes n}\mathsf J_M X^{\otimes n}=\mathsf J_M^\dagger,
\]
the two $b$-controlled bitwise complements select between $\mathsf J_M$
and $\mathsf J_M^\dagger$ when $a=1$ and cancel when $a=0$.
The $Z$ gate on $a$ introduces the negative signs. By applying
Hadamard gates to the LCU qubits $a,b$ before and after the controlled
operations, we obtain the average of the four terms
\[
    I_M,\qquad I_M,\qquad -\mathsf J_M,\qquad -\mathsf J_M^\dagger,
\]
which gives the block $K_M/4$ in Figure~\ref{fig:direct}.

With $L=n+1$ in Figure~\ref{fig:decrement}, the controlled
decrement $\mathrm C\mathsf\Xi_{n+1}$ requires $n$ CNOTs, $2n-1$ Toffolis and
$n-1$ clean scratch qubits. Table~\ref{tab:4} summarizes the elementary
gate counts for one call to $U_{\mathrm A}$.

\begin{table}[htbp]
\centering
\caption{Elementary gates per call to $U_{\mathrm A}$ for $d=1$.
Each Toffoli uses six CNOTs and nine single-qubit gates.}
\label{tab:4}
\small
\begin{tabular}{@{}lrr@{}}
\toprule
Circuit component & CNOTs & Single-qubit gates \\
\midrule
Four LCU Hadamards
    & $0$ & $4$ \\
Sign gate $Z=HXH$
    & $0$ & $3$ \\
Two controlled bitwise complements & $2n$ & $0$ \\
Controlled decrement with boundary flag & $13n-6$ & $18n-9$\\
\midrule
Total & $15n-6$ & $18n-2$ \\
\bottomrule
\end{tabular}
\end{table}

One call therefore costs $33n-8$ elementary gates and uses $2n+2$
qubits, comprising $n$ data qubits, $a,b,e$ and $n-1$ clean borrow
qubits.

In $d$ dimensions, let
\[
 K_M^{(d)}=\sum_{k=1}^d I_M^{\otimes(k-1)}\otimes K_M
                         \otimes I_M^{\otimes(d-k)},\qquad
 \mathcal A_{\mathrm D}=h_{\mathrm D}^{d-2}K_M^{(d)}.
\]
Uniform direction selection gives
\[
 \langle\mathbf0|U_{\mathrm A}^{(d)}|\mathbf0\rangle
 =\frac{K_M^{(d)}}{4d}=\frac{\mathcal A_{\mathrm D}}{4dh_{\mathrm D}^{d-2}} .
\]
For $d\ge2$, we prepare the direction register $\mathsf K$ by
applying $B_d$. For each coordinate $k$, we compute
$[a=1,\mathsf K=k-1]$, use it as the initial borrow $c_0$ and
uncompute it. The two $b$-controlled complements cancel on each
inactive coordinate. Since only the selected coordinate can change
$e$, the same boundary flag suffices for all directions. We apply
the four Hadamards and the sign gate only once. Including the costs
of $B_d$ and $B_d^\dagger$, we obtain
\begin{align*}
    \nu_2(U_{\mathrm A}^{(d)})
    &=d(15n-6)+2d\chi_2(q_d+1)+2\beta_2(d),\\
    \nu_1(U_{\mathrm A}^{(d)})
    &=d(18n-9)+7+2d\chi_1(q_d+1)
      +2\sum_{j=0}^{d-1}z_{q_d}(j)+2\beta_1(d).
\end{align*}
Each zero bit in a direction label requires one pair of $X$ gates.
By Theorem~\ref{thm:5.1}, the direction test needs at most one scratch
qubit, which can be drawn from the $n-1$ internal borrow qubits for
$n\ge2$. Including the direction flag, the width is then
$(d+1)n+q_d+3$.

\medskip\noindent\textbf{Cost per matrix call.}\quad
Setting $n=L$ gives both circuits the same number of data qubits. The direct and BPX
grids have $2^{dL}$ and $(2^L-1)^d$ interior nodes, respectively,
with $h_{\mathrm D}=h/(1+h)$. Both encodings cost $O(d(L+\log d))$
gates per call. For $d=2$ and $L=8$, the direct and BPX circuits require
$569$ and $1{,}834$ gates, respectively (Table~\ref{tab:5}).

\begin{table}[!htbp]
\centering
\setlength{\tabcolsep}{5pt}
\caption{Elementary gates per matrix call at equal data-register width.
BPX counts follow from~\eqref{eq:24}. The ratio is the BPX total
divided by the direct total.}
\label{tab:5}
\small
\begin{tabular}{@{}rr rr rr r@{}}
\toprule
& &
\multicolumn{2}{c}{Direct $U_{\mathrm A}$} &
\multicolumn{2}{c}{BPX $U_{\mathrm B}$} &
\\
\cmidrule(lr){3-4}
\cmidrule(lr){5-6}
$d$ & $n=L$
& CNOTs & Single-qubit
& CNOTs & Single-qubit
& Ratio \\
\midrule
1 & 4 & 54 & 70 & 140 & 214 & 2.855 \\
1 & 8 & 114 & 142 & 396 & 560 & 3.734 \\
2 & 4 & 132 & 173 & 320 & 432 & 2.466 \\
2 & 8 & 252 & 317 & 792 & 1,042 & 3.223 \\
3 & 4 & 272 & 378 & 550 & 738 & 1.982 \\
3 & 8 & 452 & 594 & 1,238 & 1,612 & 2.725 \\
\bottomrule
\end{tabular}
\end{table}

\FloatBarrier
\Needspace{13\baselineskip}
\medskip\noindent\textbf{Total gate complexity.}\quad
Since the spectrum of $K_M^{(d)}$ consists of sums of $d$ one-dimensional
eigenvalues, its smallest and largest eigenvalues are
$4d\sin^2(\pi h_{\mathrm D}/2)$ and $4d\cos^2(\pi h_{\mathrm D}/2)$,
respectively. Hence
\[
 \bar\alpha_{\mathrm A}=\sec^2(\pi h_{\mathrm D}/2)=\Theta(1),
 \qquad
 \kappa=\kappa(\mathcal A_{\mathrm D})
       =\cot^2(\pi h_{\mathrm D}/2)=\Theta(h_{\mathrm D}^{-2}).
\]
Signal phases and amplification reflections each cost $O(dL)$ gates.
Combining the cost per call with the amplified query bound in
Table~\ref{tab:amplified} gives
\[
 G_{\rm dir}
 =O\!\left(d(L+\log d)\,\kappa^2\log\frac{2\kappa}{\epsilon}\right).
\]
For fixed $d$, this is
$O_d(Lh_{\mathrm D}^{-4}\log(2/(h_{\mathrm D}^2\epsilon)))$.
For second-order discretization, take
$h_{\mathrm D},h=\Theta(\sqrt\epsilon)$ as in Section~\ref{sec:5.3.3}.
Then $L=\Theta(\log(1/\epsilon))$ and $\kappa=\Theta(\epsilon^{-1})$.
Together with Corollary~\ref{thm:5.5}, this yields
\[
 G_{\rm dir}=O_d\!\left(\epsilon^{-2}\log^2(1/\epsilon)\right),
\]
\[
 G_{\rm BPX}=G_{\rm inv}=O_d\!\left(\log^3(1/\epsilon)\right),\qquad
 G_{\rm fac}=O_d\!\left(\log^{5/2}(1/\epsilon)\right).
\]
These bounds include amplification to constant success probability
and exclude the cost of implementing the RHS oracles, queried
$O(\kappa)$ times for direct QSVT and $O(d)$ times for BPX.
Direct QSVT prepares the fine-grid solution state and both BPX
algorithms prepare the multilevel coefficient state. For fixed $d$,
the gate count per query grows linearly with $L$ in each case.
The saving with BPX comes from fewer matrix queries as the mesh
is refined.

\FloatBarrier
\section{Numerical validation}
\label{sec:7}

The constants hidden in the asymptotic estimates can substantially
affect the cost of a quantum computation. Section~\ref{sec:5.3} gives
complexity bounds for both Gram-based and factor-based QSVT.
Throughout this section, BPX--QSVT refers to the Gram-based method.
We verify the circuits, study how the condition number varies with
the spatial dimension and compare BPX--QSVT with three
other quantum solvers.

\subsection{\texorpdfstring{\chg{Circuit verification and inversion benchmarks}}{Circuit verification and inversion benchmarks}}
\label{sec:7.1}

We consider the Poisson equation~\eqref{eq:poisson} with
$f=-\Delta u$ on three grids corresponding to $L=2,3,4$.
The exact solutions in one and two dimensions are, respectively,
\begin{equation}
 u(x)=\sin(\pi x)+\sin(2\pi x),\qquad
 u(x,y)=\bigl[\sin(\pi x)+\tfrac12\sin(2\pi x)\bigr]\sin(\pi y).
 \label{eq:33}
\end{equation}

\begin{figure}[!htbp]
 \centering
 \includegraphics[width=\linewidth]{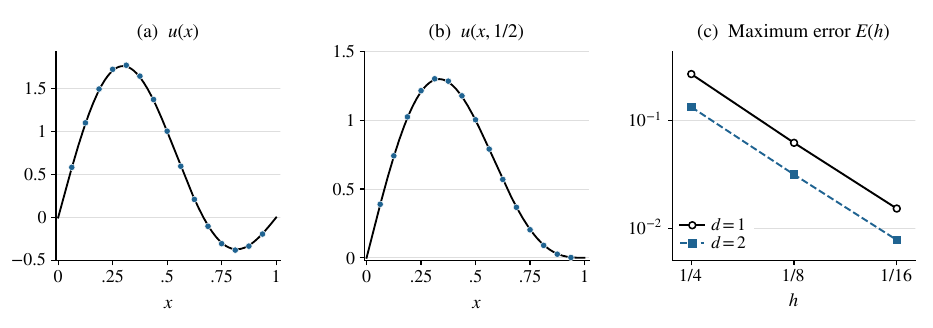}
 \caption{Circuit outputs (dots) and exact solutions (lines)
 from~\eqref{eq:33} at $L=4$ for (a) $u(x)$ and (b) $u(x,1/2)$.
 Panel (c) shows the maximum error over all interior nodes.}
 \label{fig:test1d}
\end{figure}

\noindent\textbf{Full solver and circuit verification.}
For all six examples, we simulated the full BPX--QSVT algorithm in
\textsf{UnitaryLab}~1.6.2 using the original circuit with
successive one-level interpolations. Starting from the all-zero
state, we prepared $\ket{b}$, applied the block-encoding of
$\mathcal S^{\mathsf T}$, performed QSVT inversion and applied the
block-encoding of $\mathcal S$. We retained all amplitudes until
the final projection. Figure~\ref{fig:test1d} shows the resulting
numerical solutions.

To study spatial convergence, we used the same phase sequence on
all three grids for each dimension. For each $d$, we used the
extreme positive eigenvalues of $\mathcal A_{\mathrm B}/\alpha_{\mathrm B}$,
$\alpha_{\mathrm B}=4dL$, to determine an interval $[a,b]$ containing
all three positive spectra. We approximated $c/x$ on this interval
independently of the right-hand side.

Let $\bm v$ be the unnormalized vector on the interior nodes with all
ancillary registers in their success subspaces. With $\beta$ as in
Remark~\ref{thm:5.6}, the ideal polynomial transformation gives
\[
 \bm v=\frac{\mathcal S P(\mathcal A_{\mathrm B}/\alpha_{\mathrm B})
                 \mathcal S^{\mathsf T}\bm b}{\beta^2\|\bm b\|_2},
 \qquad p=\|\bm v\|_2^2,\qquad
 \widehat{\bm u}=\frac{\beta^2\|\bm b\|_2}{c\alpha_{\mathrm B}}\bm v .
\]
We compute the residual and the error in $\widehat{\bm u}$ relative
to $\bm u_{\rm exact}$. We verify the signal block $M$ separately by
simulating the gates in Figure~\ref{fig:routed}(b) with the recursive decoder.

For $L=4$ all labels are valid. Index and padding tests use eight
Toffoli and eight $X$ gates per coordinate, giving $(48,80)$.
With clean ancillas, $k=n_{\mathrm B}-q_L$ zero controls cost
$2k-3$ Toffoli and $2k$ $X$ gates. Including rotation and
uncomputation, each signal phase costs
\[
 \boldsymbol\nu_{\rm ph}
 =2\bigl[\boldsymbol f+d(48,80)+(2k-3)\boldsymbol\tau\bigr]+(0,2k+1).
\]
The degree-$m$ inverse sequence costs
$m\boldsymbol\nu(U_{\mathrm B})+(m+1)\boldsymbol\nu_{\rm ph}$,
excluding input preparation, external transfers and amplification.

\begin{center}
\small
\renewcommand{\arraystretch}{1.11}
\begin{tabular*}{\linewidth}{@{\extracolsep{\fill}}lrr@{}}
\toprule
Quantity at $L=4$ ($h=1/16$) & $d=1$ & $d=2$\\
\midrule
Fine-grid unknowns / multilevel coefficients & 15 / 26 & 225 / 284\\
$\kappa_+(\mathcal A_{\rm B})$ & 3.4839 & 3.8869\\
$\|M-\mathcal A_{\rm B}/\alpha_{\rm B}\|_2$ &
 \rev{$4.96\times10^{-16}$} & \rev{$4.95\times10^{-16}$}\\
$\|\mathcal A\widehat{\bm u}-\bm b\|_2/\|\bm b\|_2$ &
 $2.70\times10^{-13}$ & $7.14\times10^{-13}$\\
$\|\widehat{\bm u}-\bm u_{\rm exact}\|_2/\|\bm u_{\rm exact}\|_2$ &
 $9.4362\times10^{-3}$ & $5.6958\times10^{-3}$\\
\midrule
Inverse polynomial degree $m$ & 423 & 531\\
CNOTs / one-qubit gates per $U_{\mathrm B}$ & 140 / 214 & 320 / 432\\
CNOTs / one-qubit gates per signal phase & 268 / 433 & 628 / 1,011\\
CNOTs / one-qubit gates per inverse sequence & 172,852 / 274,114 & 504,016 / 767,244\\
\bottomrule
\end{tabular*}
\end{center}

We compute the maximum error
$E(h)=\|\widehat{\bm u}-\bm u_{\rm exact}\|_\infty$ and estimate the
order of convergence by $\log_2(E(2h)/E(h))$.

\begin{center}
\small
\renewcommand{\arraystretch}{1.10}
\begin{tabular*}{.77\linewidth}{@{\extracolsep{\fill}}ccrr@{}}
\toprule
$d$ & $L$ & $E(h)$ & Order\\
\midrule
1 & 2 & $2.7120\times10^{-1}$ & ---\\
1 & 3 & $6.2187\times10^{-2}$ & 2.125\\
1 & 4 & $1.5227\times10^{-2}$ & 2.030\\
\midrule
2 & 2 & $1.3388\times10^{-1}$ & ---\\
2 & 3 & $3.1538\times10^{-2}$ & 2.086\\
2 & 4 & $7.7708\times10^{-3}$ & 2.021\\
\bottomrule
\end{tabular*}
\end{center}

As shown in Figure~\ref{fig:test1d}, we observe second-order
convergence in both dimensions. The finite difference discretization
preserves the sine modes but introduces different relative errors in
their eigenvalues, changing the weights of the modes in the solution.

\FloatBarrier

\subsection{Comparison of BPX preconditioners}
\label{sec:7.2}

We next study how the condition number varies with the spatial
dimension. We compare finite differences (FD) with multilinear
$Q_1$ elements on Cartesian grids~\cite{r24} and continuous piecewise
linear $P_1$ elements on Freudenthal triangulations~\cite{r28}.
For each finite element discretization, let $P_\ell$ denote the
prolongation to the finest grid and $M_\ell$ the level-$\ell$ mass
matrix. The nodal and projection-based BPX preconditioners are
\[
 B_{\rm nod}=\sum_{\ell=1}^L h_\ell^{2-d} P_\ell P_\ell^{\mathsf T},
 \qquad
 B_{\rm proj}=\sum_{\ell=1}^L h_\ell^2 P_\ell M_\ell^{-1}P_\ell^{\mathsf T}.
\]
All five systems have the same interior nodes and homogeneous
Dirichlet boundary conditions. We fix $L=3$ and $h=1/8$ and vary $d$
from one to six. For FD and nodal $Q_1$, $P_\ell=J_\ell^{\otimes d}$
and $B_{\rm nod}=B$ in~\eqref{eq:review-bpx}. Comparing them isolates
the effect of the stiffness matrix.

\begin{table}[!htbp]
\centering
\caption{Spectral condition numbers of the unpreconditioned stiffness
matrices at $h=1/8$. The FD and $P_1$ discretizations yield the same
stiffness matrix.}
\label{tab:dimcompare}
\smallskip
\begin{tabular}{@{}lrrrrrr@{}}
\toprule
$d$ & 1 & 2 & 3 & 4 & 5 & 6\\
\midrule
FD, $P_1$ & 25.2741 & 25.2741 & 25.2741 & 25.2741 & 25.2741 & 25.2741\\
$Q_1$ & 25.2741 & 12.8211 & 8.6701 & 6.5946 & 11.5349 & 26.4768\\
\bottomrule
\end{tabular}
\end{table}

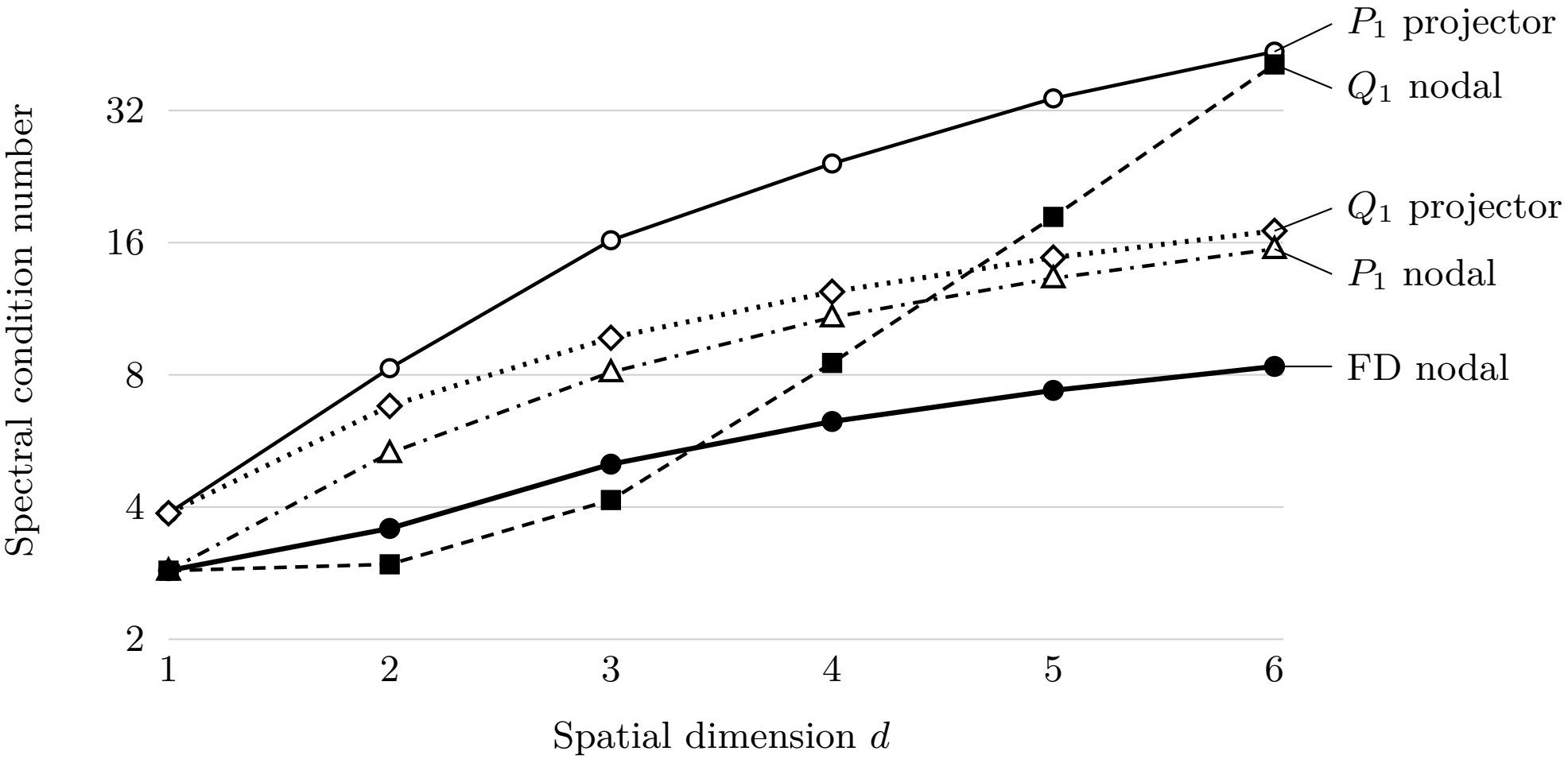
\begin{figure}[!htbp]
\centering
\begin{tikzpicture}[x=1.84cm,y=1.10cm,font=\small,draw=changes,text=changes]
\foreach \j/\lab in {0/2,1/4,2/8,3/16,4/32}{
  \draw[changes!18] (0,\j)--(5.04,\j);
  \node[anchor=east] at (-.04,\j){\lab};}
\foreach \j in {0,...,5}{\node[anchor=north] at (\j,-.02){\the\numexpr\j+1\relax};}
\node at (2.5,-.75){Spatial dimension $d$};
\node[rotate=90] at (-.66,2.34){Spectral condition number};

\draw[line width=.85pt,solid](0,0.953411)--(1,2.050503)--(2,3.018354)--(3,3.598590)--(4,4.091225)--(5,4.444939);
\draw[line width=.78pt,fill=white] (0,0.953411) circle (2pt);
\draw[line width=.78pt,fill=white] (1,2.050503) circle (2pt);
\draw[line width=.78pt,fill=white] (2,3.018354) circle (2pt);
\draw[line width=.78pt,fill=white] (3,3.598590) circle (2pt);
\draw[line width=.78pt,fill=white] (4,4.091225) circle (2pt);
\draw[line width=.78pt,fill=white] (5,4.444939) circle (2pt);
\draw[thin] (5,4.444939)--(5.26,4.654939) node[anchor=west]{$P_1$ projector};
\draw[line width=.85pt,densely dashed](0,0.519051)--(1,0.566978)--(2,1.053179)--(3,2.090159)--(4,3.194746)--(5,4.347976);
\draw[line width=.78pt,fill=changes] (0,0.519051) ++(-2pt,-2pt) rectangle ++(4pt,4pt);
\draw[line width=.78pt,fill=changes] (1,0.566978) ++(-2pt,-2pt) rectangle ++(4pt,4pt);
\draw[line width=.78pt,fill=changes] (2,1.053179) ++(-2pt,-2pt) rectangle ++(4pt,4pt);
\draw[line width=.78pt,fill=changes] (3,2.090159) ++(-2pt,-2pt) rectangle ++(4pt,4pt);
\draw[line width=.78pt,fill=changes] (4,3.194746) ++(-2pt,-2pt) rectangle ++(4pt,4pt);
\draw[line width=.78pt,fill=changes] (5,4.347976) ++(-2pt,-2pt) rectangle ++(4pt,4pt);
\draw[thin] (5,4.347976)--(5.26,4.167976) node[anchor=west]{$Q_1$ nodal};
\draw[line width=.85pt,dotted,very thick](0,0.953411)--(1,1.764966)--(2,2.280223)--(3,2.628782)--(4,2.887161)--(5,3.089328);
\draw[line width=.78pt,fill=white] (0,0.953411) ++(0,2.7pt)--++(2.7pt,-2.7pt)--++(-2.7pt,-2.7pt)--++(-2.7pt,2.7pt)--cycle;
\draw[line width=.78pt,fill=white] (1,1.764966) ++(0,2.7pt)--++(2.7pt,-2.7pt)--++(-2.7pt,-2.7pt)--++(-2.7pt,2.7pt)--cycle;
\draw[line width=.78pt,fill=white] (2,2.280223) ++(0,2.7pt)--++(2.7pt,-2.7pt)--++(-2.7pt,-2.7pt)--++(-2.7pt,2.7pt)--cycle;
\draw[line width=.78pt,fill=white] (3,2.628782) ++(0,2.7pt)--++(2.7pt,-2.7pt)--++(-2.7pt,-2.7pt)--++(-2.7pt,2.7pt)--cycle;
\draw[line width=.78pt,fill=white] (4,2.887161) ++(0,2.7pt)--++(2.7pt,-2.7pt)--++(-2.7pt,-2.7pt)--++(-2.7pt,2.7pt)--cycle;
\draw[line width=.78pt,fill=white] (5,3.089328) ++(0,2.7pt)--++(2.7pt,-2.7pt)--++(-2.7pt,-2.7pt)--++(-2.7pt,2.7pt)--cycle;
\draw[thin] (5,3.089328)--(5.26,3.259328) node[anchor=west]{$Q_1$ projector};
\draw[line width=.85pt,dash dot](0,0.519051)--(1,1.408513)--(2,2.020193)--(3,2.434920)--(4,2.730914)--(5,2.952257);
\draw[line width=.78pt,fill=white] (0,0.519051) ++(0,2.7pt)--++(2.5pt,-4.7pt)--++(-5pt,0)--cycle;
\draw[line width=.78pt,fill=white] (1,1.408513) ++(0,2.7pt)--++(2.5pt,-4.7pt)--++(-5pt,0)--cycle;
\draw[line width=.78pt,fill=white] (2,2.020193) ++(0,2.7pt)--++(2.5pt,-4.7pt)--++(-5pt,0)--cycle;
\draw[line width=.78pt,fill=white] (3,2.434920) ++(0,2.7pt)--++(2.5pt,-4.7pt)--++(-5pt,0)--cycle;
\draw[line width=.78pt,fill=white] (4,2.730914) ++(0,2.7pt)--++(2.5pt,-4.7pt)--++(-5pt,0)--cycle;
\draw[line width=.78pt,fill=white] (5,2.952257) ++(0,2.7pt)--++(2.5pt,-4.7pt)--++(-5pt,0)--cycle;
\draw[thin] (5,2.952257)--(5.26,2.762257) node[anchor=west]{$P_1$ nodal};
\draw[line width=.85pt,very thick](0,0.519051)--(1,0.838283)--(2,1.324539)--(3,1.647283)--(4,1.882470)--(5,2.063683);
\draw[line width=.78pt,fill=changes] (0,0.519051) circle (2.1pt);
\draw[line width=.78pt,fill=changes] (1,0.838283) circle (2.1pt);
\draw[line width=.78pt,fill=changes] (2,1.324539) circle (2.1pt);
\draw[line width=.78pt,fill=changes] (3,1.647283) circle (2.1pt);
\draw[line width=.78pt,fill=changes] (4,1.882470) circle (2.1pt);
\draw[line width=.78pt,fill=changes] (5,2.063683) circle (2.1pt);
\draw[thin] (5,2.063683)--(5.26,2.063683) node[anchor=west]{FD nodal};
\end{tikzpicture}
\caption{Spectral condition numbers of the five BPX systems in
Section~\ref{sec:7.2} at $h=1/8$. The vertical axis is logarithmic.}
\label{fig:conditioning}
\end{figure}
\FloatBarrier
Table~\ref{tab:dimcompare} gives the condition numbers before
preconditioning. As shown in Figure~\ref{fig:conditioning}, nodal
$Q_1$ gives the smallest condition number for $d=2,3$ and FD for
$d=4,5,6$. For FD, BPX improves the conditioning in every dimension
tested. The observed dependence on $d$ agrees with the uniform
linear bound in Theorem~\ref{thm:fd-bpx-dimension-explicit}.

\subsection{Comparison with other linear solvers}
\label{sec:7.3}
Next, we compare \chg{Gram-based BPX--QSVT (BPX)}, direct QSVT
(QSVT), discrete AQC with filtering (AQC) and steady-state
Schr\"odingerization. We choose the source term and Dirichlet data
so that the exact solutions are
\[
 u_1(x)=\sin(\pi x),\qquad u_2(x)=x^4-x^3,\qquad u_3(x)=xe^x.
\]
For $u_3$, we incorporate the nonzero boundary value $u_3(1)=e$
into the right-hand side.

We use 15 interior nodes with $h=1/16$ for BPX and 16 interior nodes
with $h=1/17$ for the other three methods. In Table~\ref{tab:newseven},
$D$ denotes the degree of the inverse polynomial for BPX and direct
QSVT. For discrete AQC, $[T,D_{\mathrm{filt}}]$ denotes the number of
steps and the filter degree~\cite{r12}. For Schr\"odingerization,
$(D_{\cos},D_{\sin})$ gives the degrees of the cosine and sine
polynomials.

On each grid, let $A$ be the physical finite difference matrix,
$b_\sigma=b_0+\eta$ the right-hand side supplied to the solver and
$u_{\mathrm{num}}$ the solution recovered on the physical scale.
The recovery factor may depend on the method. We use the samples
$u_{\mathrm{exact}}$ of the unperturbed solution to compute the absolute
PDE error $E$, and the supplied right-hand side to compute the
relative residual $R$. Thus for each $b_\sigma$ we have
\[
 E=\|u_{\mathrm{exact}}-u_{\mathrm{num}}\|_2,\qquad
 R=\frac{\|Au_{\mathrm{num}}-b_\sigma\|_2}{\|b_\sigma\|_2}.
\]
In all perturbed examples, we take $\|\eta\|_2/\|b_0\|_2=0.01$.
Direct QSVT and AQC use the same perturbation vector for each
problem. For BPX we match the relative perturbation on its 15-point
grid. We set $\epsilon=10^{-10}$ for BPX, direct QSVT and AQC.
Owing to the memory limit of the simulator, we use a tolerance of
$10^{-5}$ for Schr\"odingerization. We use $\epsilon$ to choose the
parameters of each solver and compute $R$ independently from the
recovered solution.

For comparison, the discretization errors without perturbations $\|u_{\mathrm{exact}}-A^{-1}b_0\|_2$ for $u_1$, $u_2$, $u_3$, respectively,
are $9.105\times10^{-3}$, $2.853\times10^{-3}$, $9.149\times10^{-4}$ on the 15-point grid and $8.311\times10^{-3}$,
$2.605\times10^{-3}$, $8.354\times10^{-4}$ on the 16-point grid.

\begin{table}[!htbp]
\centering
\caption{Absolute PDE errors $E$ and relative residuals $R$ for the original right-hand sides and
for perturbations of relative norm $1\%$. BPX uses 15 interior nodes
and the other methods use 16.}
\label{tab:newseven}
\smallskip
\setlength{\tabcolsep}{3.2pt}
\renewcommand{\arraystretch}{1.18}
\resizebox{\linewidth}{!}{%
\begin{tabular}{@{}llcrrrr@{}}
\toprule
 & & & \multicolumn{2}{c}{Unperturbed} & \multicolumn{2}{c}{Perturbed}\\
\cmidrule(lr){4-5}\cmidrule(lr){6-7}
Solution & Method & \shortstack{$(D)$, $[T,D_{\mathrm{filt}}]$\\or $(D_{\cos},D_{\sin})$}
 & \multicolumn{1}{c}{$E$} & \multicolumn{1}{c}{$R$}
 & \multicolumn{1}{c}{$E$} & \multicolumn{1}{c}{$R$}\\
\midrule
$\sin(\pi x)$ & BPX & $(491)$ & $9.104606\times10^{-3}$ & $2.530092\times10^{-12}$ & $3.480396\times10^{-3}$ & $2.531812\times10^{-12}$\\
 & QSVT & $(8045)$ & $8.311360\times10^{-3}$ & $5.224274\times10^{-12}$ & $6.215882\times10^{-3}$ & $5.875297\times10^{-12}$\\
 & AQC & $[30,3492]$ & $8.311360\times10^{-3}$ & $2.275009\times10^{-13}$ & $6.215882\times10^{-3}$ & $4.997811\times10^{-9}$\\
 & Schr\"odingerization & $(25462,25463)$ & $8.325884\times10^{-3}$ & $4.967688\times10^{-6}$ & $4.334014\times10^{-3}$ & $4.967514\times10^{-6}$\\
\midrule
$x^4-x^3$ & BPX & $(491)$ & $2.852700\times10^{-3}$ & $1.028227\times10^{-9}$ & $2.433426\times10^{-3}$ & $1.814952\times10^{-10}$\\
 & QSVT & $(8045)$ & $2.604734\times10^{-3}$ & $1.326692\times10^{-10}$ & $1.988259\times10^{-3}$ & $1.326676\times10^{-10}$\\
 & AQC & $[480,3492]$ & $2.604734\times10^{-3}$ & $1.112818\times10^{-10}$ & $1.988259\times10^{-3}$ & $1.048046\times10^{-10}$\\
 & Schr\"odingerization & $(25462,25463)$ & $2.603688\times10^{-3}$ & $1.695692\times10^{-6}$ & $1.685413\times10^{-3}$ & $1.713808\times10^{-6}$\\
\midrule
$xe^x$ & BPX & $(491)$ & $9.149360\times10^{-4}$ & $6.808199\times10^{-13}$ & $9.609030\times10^{-2}$ & $6.820853\times10^{-13}$\\
 & QSVT & $(8045)$ & $8.354340\times10^{-4}$ & $3.253185\times10^{-10}$ & $1.637320\times10^{-1}$ & $3.250415\times10^{-10}$\\
 & AQC & $[240,3492]$ & $8.354331\times10^{-4}$ & $1.855378\times10^{-10}$ & $1.637320\times10^{-1}$ & $1.708783\times10^{-10}$\\
 & Schr\"odingerization & $(25462,25463)$ & $8.521704\times10^{-4}$ & $1.894058\times10^{-6}$ & $2.190834\times10^{-1}$ & $1.893803\times10^{-6}$\\
\bottomrule
\end{tabular}}
\end{table}

For the perturbations considered here, the absolute error $E$
decreases for $u_1$ and $u_2$ and increases for $u_3$ in all four
methods.

Each QSVT algorithm uses a fixed polynomial degree in all three
examples. Combining the degrees with the gate counts for $d=1$ and $n=L=4$ in Table~\ref{tab:5}, we obtain
$491\times354=173{,}814$ elementary gates for BPX--QSVT and
$8045\times124=997{,}580$ for direct QSVT. Thus, although each BPX
query requires more gates, direct QSVT uses about $5.74$ times as
many gates for the matrix calls in one inversion sequence.

\subsection{Success probabilities for a single solve}
\label{sec:7.4}
We now compare the probabilities of obtaining the desired state in
a single execution. For BPX--QSVT we start from $\ket{b_{\mathrm B}}$
and prepare $\ket{y}$ as in Theorem~\ref{thm:5.4}. The other solvers
start from $\ket{b}$ and prepare $\ket{u_h}$.

\begin{table}[!htbp]
\centering
\caption{Success probability $p$ for one execution of the solvers in
Table~\ref{tab:newseven}. BPX returns $\ket{y}$ given $\ket{b_{\mathrm B}}$.
The other methods return $\ket{u_h}$ given $\ket{b}$.}
\label{tab:neweight}
\smallskip
\setlength{\tabcolsep}{4.5pt}
\renewcommand{\arraystretch}{1.15}
\resizebox{\linewidth}{!}{%
\begin{tabular}{@{}lrrrrrr@{}}
\toprule
 & \multicolumn{3}{c}{Unperturbed} & \multicolumn{3}{c}{$1\%$ RHS perturbation}\\
\cmidrule(lr){2-4}\cmidrule(lr){5-7}
Method & $u_1$ & $u_2$ & $u_3$ & $u_1$ & $u_2$ & $u_3$\\
\midrule
BPX--QSVT & $0.187495$ & $0.213153$ & $0.249131$ & $0.187505$ & $0.213042$ & $0.249162$\\
Direct QSVT & $0.250002$ & $0.024842$ & $9.4393\times10^{-4}$ & $0.249976$ & $0.024529$ & $9.4274\times10^{-4}$\\
Discrete AQC & $0.679863$ & $0.555084$ & $0.604715$ & $0.679874$ & $0.555074$ & $0.607340$\\
Schr\"odingerization & $0.010481$ & $0.0010415$ & $3.9573\times10^{-5}$ & $0.010480$ & $0.0010284$ & $3.9523\times10^{-5}$\\
\bottomrule
\end{tabular}}
\end{table}

For the three source terms, the success probability varies less
for BPX--QSVT than for direct QSVT, in agreement with the smaller
condition number of the preconditioned system. The probabilities
range from $0.18$ to $0.25$ for BPX--QSVT and from $0.55$ to $0.68$
for AQC. As shown in Tables~\ref{tab:3} and~\ref{tab:amplified},
the total query complexity also depends on the numbers of matrix
queries and right-hand-side preparations per execution.

\begin{remark}[State preparation and solution recovery]
\label{rem:7.1}
Table~\ref{tab:neweight} gives the probability of preparing
$\ket{y}$ given $\ket{b_{\mathrm B}}$. If we include both transfers,
Remark~\ref{thm:5.6} gives the success block $\gamma\mathcal A^{-1}/\beta^2$.
On the same grid and for the same right-hand side, scaling each ideal
inverse by half its smallest positive eigenvalue gives
\[
 \frac{p_{\mathrm{BPX}}}{p_{\mathrm{dir}}}
   =\left(\frac{\lambda_{\min}^+(\mathcal A_{\mathrm B})}
                     {\beta^2\lambda_{\min}(\mathcal A)}\right)^2 .
\]
For fixed $d$, $\beta^2\lambda_{\min}(\mathcal A)\to d\pi^2/3$, and
Theorem~\ref{thm:fd-bpx-dimension-explicit} bounds
$\lambda_{\min}^+(\mathcal A_{\mathrm B})$ above and below by positive
constants independent of $h$. The ratio is therefore $\Theta_d(1)$.
For example, the ratio is approximately 0.375 in one dimension
with 15 interior nodes. Since the two methods have comparable
amplification costs, the reduction in success probability does
not change the asymptotic advantage of BPX--QSVT in matrix queries.

For structured right-hand sides, one may be able to prepare
$\ket{b_{\mathrm B}}$ directly from $\ket{b}$ with constant success
probability. When the input transfer has a low success probability,
we may also amplify this step separately before amplifying the
full solver, thereby reducing the number of inversions.
\end{remark}

\section{Conclusion}
\label{sec:8}

We constructed explicit quantum circuits for the BPX-preconditioned
Poisson system and derived exact gate counts. The mesh-independent
bound $\kappa_+(\mathcal A_{\mathrm B})=O(d)$ is sharp for $dh^2\le1$.
Applying QSVT to the preconditioned gradient and its adjoint improves
the matrix query and gate bounds by a factor of $\sqrt{dL}$ over
Gram-based inversion. In our benchmarks, Gram-based BPX--QSVT made
fewer matrix queries than direct QSVT, reducing the gate count for
these queries by a factor of about $5.74$ per inversion sequence.

\clearpage

\FloatBarrier
\appendix
\begingroup
\setlength{\abovedisplayskip}{7pt plus 2pt minus 3pt}
\setlength{\belowdisplayskip}{7pt plus 2pt minus 3pt}
\section{Spectral bounds for the finite-difference BPX preconditioner}
\label{app:spectrum}

\begin{proof}[Proof of Theorem~\ref{thm:fd-bpx-dimension-explicit}]
We first derive the upper bound. Let
$T_n=\operatorname{tridiag}(-1,2,-1)$ be the tridiagonal matrix of order $n$.
Then $\mathcal A=h^{d-2}\sum_{i=1}^d T_{n_L-1}^{(i)}$, where the
superscript indicates the tensor coordinate on which $T_{n_L-1}$ acts.
Set $r_\ell=r_{\ell,L}=h_\ell/h$.
The entries of the one-dimensional prolongation matrix $J_\ell$ are
nonnegative. Since each row sum is at most one and each column sum
is $r_\ell$, we have $\|J_\ell\|_2\le\sqrt{r_\ell}$.
For $\ell\le m$, let $W_{\ell m}$ denote the restriction from level
$m$ to the interior nodes of level $\ell$. Since the level-$\ell$
interpolant is linear between consecutive nodes of level $\ell$,
its second difference on the finest grid vanishes in each open
interval. At the nodes of level $\ell$, this difference is
$1/r_\ell$ times the coarse-grid second difference. It follows that
\[
    J_\ell^{\mathsf T}T_{n_L-1}J_m
       =r_\ell^{-1}T_{n_\ell-1} W_{\ell m},\qquad
    \|J_\ell^{\mathsf T}T_{n_L-1} J_m\|_2\le 4/r_\ell.
\]
Using this estimate in the direction of differentiation and
$\|J_\ell^{\mathsf T}J_m\|_2\le\sqrt{r_\ell r_m}$ in the other
directions, we obtain
\[
 \|\mathcal S_\ell^{\mathsf T}\mathcal A\mathcal S_m\|_2
 \le 4d\,h^{d-2}(h_\ell h_m)^{(2-d)/2}
            r_\ell^{-1}(r_\ell r_m)^{(d-1)/2}
 =4d\sqrt{h_m/h_\ell}.
\]
By symmetry, the bound $4d\,2^{-|\ell-m|/2}$ holds for all $\ell,m$.
Each row and column sum of the matrix of block norms is bounded by
$4d(1+2\sum_{j\ge1}2^{-j/2})=4(3+2\sqrt2)d$. Applying the Schur
test gives the desired upper bound on $\|\mathcal A_{\mathrm B}\|_2$.

We next derive the lower bound. Since $\mathcal S_L$ is a nonzero
multiple of the identity, $B$ is positive definite. For any
fine-grid vector $v$, we have
\[
  v^\dagger B^{-1}v
  =\min_{\mathcal S y=v}\|y\|_2^2
  = \min_{\sum_\ell \mathcal J_{\ell\to L}z_\ell=v}
       \sum_{\ell=1}^L h_\ell^{d-2}\|z_\ell\|_2^2 .
\]
To construct such a decomposition, we introduce the discrete norm
$\|z\|_{h_\ell}^2=h_\ell^d\|z\|_2^2$ on level $\ell$.
Let $\bm k\in\mathcal I_L$, write $|\bm k|$ for its
Euclidean norm, and set
$\phi_{\bm k}(\bm x)=2^{d/2}\prod_{i=1}^d\sin(\pi k_i x_i)$.
Denote the sampled mode on level $\ell$ by $\phi_{\bm k}^\ell$.
The modes with $1\le k_i<2^\ell$ form an orthonormal basis with
respect to the corresponding discrete inner product.
Expanding $v=\sum_{\bm k} a_{\bm k}\phi_{\bm k}^L$ and using
the eigenvalues of the finite difference matrix, we obtain
\[
  v^\dagger \mathcal A v
  =\sum_{\bm k}|a_{\bm k}|^2\,4h^{-2}
          \sum_{i=1}^d\sin^2(\pi k_i h/2)
  \ge 4\sum_{\bm k}|\bm k|^2|a_{\bm k}|^2 .
\]
Here we used $\sin t\ge 2t/\pi$ on $[0,\pi/2]$.

We introduce each mode $\bm k$ at the first level $\ell$ for which
$|\bm k|<2^\ell$, or at level $L$ if no such level exists.
Denoting this level by $s(\bm k)$, we define
\[
  v_\ell=\sum_{s(\bm k)\le\ell} a_{\bm k}\phi_{\bm k}^\ell,\qquad
  z_1=v_1,\qquad
  z_\ell=v_\ell-\mathcal J_{\ell-1\to\ell}v_{\ell-1}\quad(2\le\ell\le L),
\]
where $\mathcal J_{\ell-1\to\ell}$ is one-step multilinear nodal prolongation.
The successive terms in $\sum_\ell \mathcal J_{\ell\to L}z_\ell$
cancel, leaving $v_L=v$.

At level $\ell$, the new modes satisfy $s(\bm k)=\ell$.
By orthonormality, their total contribution has squared norm
$\sum_{s(\bm k)=\ell}|a_{\bm k}|^2$.
For each mode introduced at a coarser level, $s(\bm k)<\ell$ and
$k_i<2^{\ell-1}$ in every direction. In direction $i$, linear interpolation
gives the exact sine value at even nodes and the exact value
multiplied by $\cos(\pi k_i h_\ell)$ at odd nodes. For multilinear
interpolation, the multiplier is a product of numbers in $[0,1]$. Its
difference from one is bounded by
$\sum_i(1-\cos(\pi k_i h_\ell))\le(\pi^2/2)h_\ell^2|\bm k|^2$.
In particular,
\[
  \|\phi_{\bm k}^\ell-\mathcal J_{\ell-1\to\ell}\phi_{\bm k}^{\ell-1}\|_{h_\ell}
       \le (\pi^2/2)h_\ell^2|\bm k|^2 .
\]
The interpolation errors of distinct modes from coarser levels are
orthogonal. To see this, we write the multiplier in direction $i$
as a linear combination of $1$ and $(-1)^{j_i}$ at node $j_i$.
Multiplying the sine mode $k_i$ by the latter gives the mode
$2^\ell-k_i$ up to a sign. Hence the sine expansion of the
interpolation error is supported on
$\prod_i\{k_i,2^\ell-k_i\}$. These sets are disjoint for distinct
$\bm k$ with all $k_i<2^{\ell-1}$.

We split $z_\ell$ into the sum of the new modes and the interpolation
errors of the modes from coarser levels. Using
$\|a+b\|^2\le2\|a\|^2+2\|b\|^2$, we obtain
\[
  \sum_{\ell=1}^L 4^\ell\|z_\ell\|_{h_\ell}^2
  \le \sum_{\bm k}|a_{\bm k}|^2
     \left(2\,4^{s(\bm k)}
       +\frac{\pi^4}{2}|\bm k|^4
                    \sum_{\ell=s(\bm k)+1}^L4^{-\ell}\right).
\]
By construction, $4^{s(\bm k)}\le4|\bm k|^2$. The last sum
vanishes for $s(\bm k)=L$. For $s(\bm k)<L$ it is at most
$4^{-s(\bm k)}/3$, and $|\bm k|<2^{s(\bm k)}$.
It follows that
\[
 v^\dagger B^{-1}v
  \le\sum_\ell 4^\ell\|z_\ell\|_{h_\ell}^2
  \le(8+\pi^4/6)\sum_{\bm k}|\bm k|^2|a_{\bm k}|^2
  \le(2+\pi^4/24)\,v^\dagger \mathcal A v .
\]
Applying this inequality to $v=B^{1/2}w$ gives the desired lower
bound for $B^{1/2}\mathcal A B^{1/2}$. This matrix is similar to
$B\mathcal A$ and hence has the positive spectrum of
$\mathcal A_{\mathrm B}$ by Section~\ref{subsec:review-bpx}.
\end{proof}

\Needspace{12\baselineskip}
\section{Recursive construction of the level decoder}
\label{app:decoder}

We construct the decoder $\mathcal F$ of Section~\ref{subsec:bpx-assembly}
by recursion on the number of levels, starting with $n=L$. For $n\ge2$, set
$m=\lceil n/2\rceil$, $k=\lfloor n/2\rfloor$ and write the label as
$c=2a+b$, where $0\le c<n$ and $b\in\{0,1\}$.
Recursively decoding $a$ for $m$ levels gives $g_i=[a<i]$ for
$1\le i<m$. With $g_0=0$ and $g_m=1$, the required flags are
\[
 f_{2i}=g_i\quad(1\le i<m),\qquad
 f_{2i-1}=g_i\oplus b(g_i\oplus g_{i-1})\quad(1\le i\le k).
\]
Indeed, $2a+b<2i$ is equivalent to $a<i$, whereas $2a+b<2i-1$
reduces to $a<i$ for $b=0$ and to $a<i-1$ for $b=1$.
The even flags occupy $m-1$ wires, leaving $b$ and $k-1$ clean qubits.

\medskip\noindent\textbf{Computing the odd flags.}
Put $e=[n\text{ is even}]$ and $v=b\oplus e$. If $n$ is even,
apply an $X$ gate to the low bit. With one Toffoli for each
$1\le i<k$, compute
\[
 z_i=v g_i,\qquad 1\le i<k,\qquad z_0=0,\qquad z_k=v .
\]
Here $z_k$ is the low bit itself. For even $n$, $g_k=1$.
For odd $n$, the only valid label with $a=k$ has $b=0$.
Thus $z_k=v g_k$ on every valid input. In descending order
$i=k,\ldots,1$, apply the CNOTs
\[
 z_i\ \longleftarrow\ z_i\oplus z_{i-1}\oplus g_{i-e},
\]
omitting constant zero controls. At each step $z_{i-1}$ still
contains its original value. For odd $n$, the new value of $z_i$ is
$g_i\oplus b(g_i\oplus g_{i-1})$. For even $n$, it is
\[
 g_{i-1}\oplus(1-b)(g_i\oplus g_{i-1})
 =g_i\oplus b(g_i\oplus g_{i-1}).
\]
Both cases yield $f_{2i-1}$ and leave the even flags unchanged.
Since $n=1$ needs no gates, induction proves the construction for
all $L$. Indexing the wires by their flags avoids swaps. Reversing
the gates restores the input even for unused labels.

\medskip\noindent\textbf{Gate counts.}
One step uses $k-1$ Toffoli gates, $(k-1)+(k-e)=n-2$ CNOTs
and $e$ Pauli-$X$ gates. There are $q_L$ steps. Since $k=n-m$,
the sum of $k-1$ over these steps is $L-1-q_L=r_L$.
Moreover, $m-1=\lfloor(n-1)/2\rfloor$, so the successive values
of $e$ are the binary digits of $L-1$, starting with the least
significant bit. Their sum is $\omega_L=\operatorname{popcount}(L-1)$.
Summing $n-2=2(k-1)+1-e$ gives $2r_L+q_L-\omega_L$ CNOTs before
decomposing the Toffoli gates.

\medskip\noindent\textbf{Lower bounds.}
If all $L-1$ flags must be available simultaneously on distinct
wires and only the $q_L$ level qubits can be overwritten, at least
$L-1-q_L$ additional qubits are necessary. The construction attains
this bound.

For a decoder built from $X$, CNOT and Toffoli gates with clean
ancillas, at least $r_L$ Toffoli gates are also necessary. View
the wire values as Boolean functions on $c=0,\ldots,L-1$. Together
with the constant function $1$, the input wires span a space of
dimension at most $q_L+1$ over $\mathbb F_2$. An $X$ or a CNOT
preserves this span, whereas a Toffoli can increase its dimension by
at most one. The functions $1,f_1,\ldots,f_{L-1}$ are linearly
independent, since $f_t(c-1)\oplus f_t(c)=[c=t]$ for $1\le c<L$.
The dimension at the output is therefore $L$, proving the bound.

\endgroup

\acknow{%
CM was supported by the Fundamental and
Interdisciplinary Disciplines Breakthrough Plan of the Ministry of
Education of China (JYB2025XDXM112) and by NSFC Grant No.~12501607.
CM was also partially supported by STCSM Grant No.~22DZ2229014.}

\end{document}